\documentclass[
aps,
reprint,
superscriptaddress,
longbibliography,
nofootinbib,
]{revtex4-2}

\usepackage[ruled,vlined,linesnumbered]{algorithm2e}

\usepackage[T1]{fontenc}
\usepackage[utf8]{inputenc}
\usepackage{amsmath,amssymb,amsfonts,amsthm,bm}
\usepackage{physics}
\usepackage{bbm}
\usepackage{slashed}
\usepackage{graphicx}
\usepackage[dvipsnames]{xcolor}
\usepackage{tikz}
\usepackage{tabularx}
\usepackage{multirow}
\usepackage{array}
\usepackage{diagbox}
\usepackage{multibib}

\usepackage[colorlinks=true,citecolor=blue,linkcolor=blue,urlcolor=blue,hypertexnames=false]{hyperref}

\definecolor{mycolor}{rgb}{0.8, 0.4, 0.4}

\begin{document}
	
	\title{
		Trapped-ion quantum simulation of the traversable wormhole protocol in a binary sparse SYK model with symmetry verification
	}
	
	\author{Moongul Byun}
	\email{moongulbyun@gm.gist.ac.kr}
	\affiliation{Department of Physics and Photon Science, Gwangju Institute of Science and Technology,\\123 Cheomdan-gwagiro, Gwangju 61005, Republic of Korea}
	
	\author{Hyeonsoo Lee}
	\email{leeh.soo@gm.gist.ac.kr}
	\affiliation{Department of Physics and Photon Science, Gwangju Institute of Science and Technology,\\123 Cheomdan-gwagiro, Gwangju 61005, Republic of Korea}
	
	\author{Keun-Young Kim}
	\email{fortoe@gist.ac.kr}
	\affiliation{Department of Physics and Photon Science, Gwangju Institute of Science and Technology,\\123 Cheomdan-gwagiro, Gwangju 61005, Republic of Korea}
	
	\begin{abstract}
		The traversable-wormhole (TW) protocol allows us to experimentally probe wormhole-like phenomena by simulating the Sachdev--Ye--Kitaev (SYK) model on quantum processors.
		The deep quantum circuits involved make the TW protocol highly sensitive to hardware noise, providing a benchmark for quantum many-body simulations across present-day quantum platforms.
		In this work, we realize the TW protocol on IonQ trapped-ion quantum processors using a chaotic binary sparse $N = 8$ SYK Hamiltonian.
		By combining native all-to-all qubit connectivity, circuit optimization, and error mitigation, we observe a clear sign-dependent teleportation signal quantified by mutual information despite substantial hardware noise.
		In particular, we apply symmetry-based quantum subspace expansion (S-QSE) to the TW protocol and improve both the mutual information and the accuracy of the measured state without additional quantum circuits or hardware runs.
		Furthermore, we identify the recovery of quantum coherence through S-QSE as a key mechanism underlying the enhancement of the wormhole-like teleportation signal.
		These results show that, alongside Hamiltonian sparsification, hardware architecture and post-processing symmetry verification play a central role in holographically motivated quantum simulations with limited resources.
	\end{abstract}
	
	\let\SImaketitle\maketitle
	\maketitle

	\let\SIorigaddtocontents\addtocontents
	\renewcommand{\addtocontents}[2]{}
	
%	\tableofcontents
	
	\section{\label{sec:1}Introduction and summary}
	
	The AdS/CFT correspondence, or more broadly holographic duality, relates bulk gravitational dynamics to a lower-dimensional quantum theory without gravity on the boundary~\cite{tHooft:1993dmi,10.1063/1.531249,Maldacena1999,10.4310/ATMP.1998.v2.n2.a2}.
	Since direct experimental tests of quantum gravity remain infeasible, this correspondence provides an indirect yet accessible way to explore gravity-like phenomena through their quantum duals.
	Enabled by recent progress in programmable quantum processors, this approach has developed into the ``Quantum Gravity in the Lab'' project~\cite{PRXQuantum.4.010320,PRXQuantum.4.010321}.
	Within this framework, one implements quantum many-body systems on quantum hardware to probe black-hole-like physics.
	
	A paradigmatic example in this context is the Einstein--Rosen bridge of an eternal two-sided black hole~\cite{Juan2003}.
	This geometry connects two asymptotic boundaries, yet classically the null energy condition prevents any signal from crossing between them.
	Quantum effects can nevertheless render the bridge traversable by allowing negative energy that violates the averaged null energy condition.
	Holographically, such a negative-energy perturbation can be realized, for example, by a double-trace coupling between the two boundaries with an appropriate sign~\cite{Gao2017}.
	For this sign, the bridge opens into a traversable wormhole (TW), so that a signal sent from the left boundary ($L$) emerges on the right ($R$).
	For the opposite sign, the signal instead reaches the singularity.
	
	\begin{figure*}[tb]
		\centering
		\includegraphics[width=1.0\linewidth]{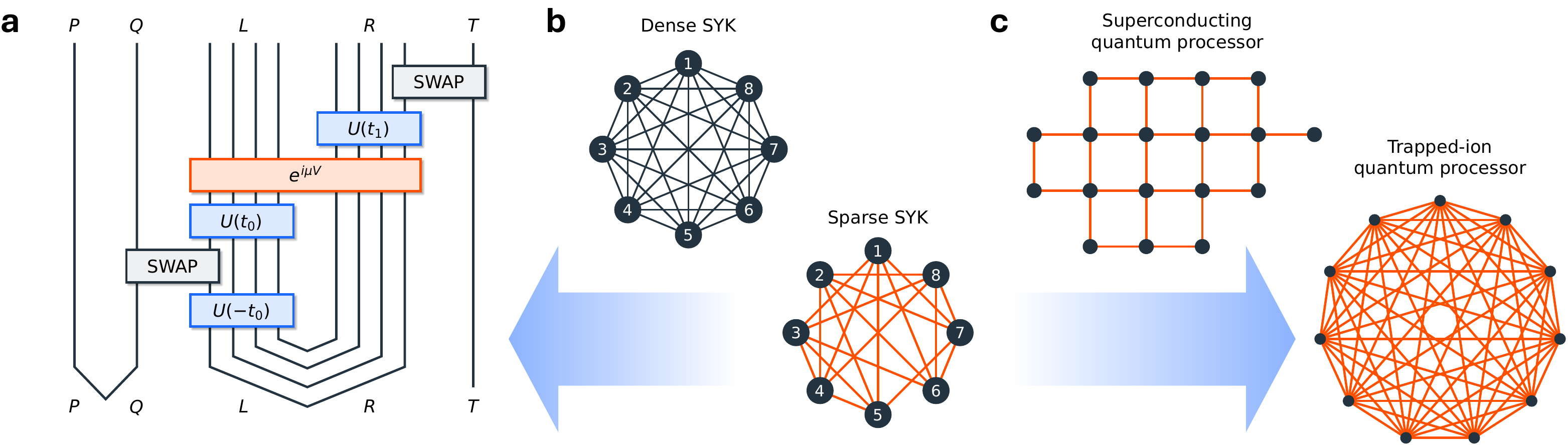}
		\caption{\label{figure1}
			\textbf{a} Quantum circuit for the traversable wormhole (TW) protocol.
			The message qubit $Q$, maximally entangled with the reference qubit $P$, is injected into the left system ($L$) at time $t = -t_{0}$, the two-sided instantaneous interaction $e^{i\mu V}$ is applied at $t = 0$, and the transmitted signal is read out from the right system ($R$) onto the target qubit $T$ at $t = t_{1}$.
			The wormhole-like teleportation is quantified by the mutual information measured between $P$ and $T$.
			\textbf{b} Schematic diagrams of the dense and sparse SYK models, where sparsification reduces the number of interaction terms in the Hamiltonian.
			\textbf{c} Schematic diagrams of qubit connectivity in superconducting and trapped-ion quantum processors, where native all-to-all connectivity allows direct two-qubit gates between arbitrary qubits and reduces the routing overhead of nonlocal interactions in the SYK model.
		}
	\end{figure*}
	
	In the dual boundary picture, this TW geometry can be described by two entangled quantum many-body systems~\cite{Maldacena2017,Gao2017}.
	A canonical example of such a boundary system is the Sachdev--Ye--Kitaev (SYK) model of $N$ strongly interacting Majorana fermions~\cite{PhysRevLett.70.3339,Kitaev2015}.
	Its effective dynamics follows the Schwarzian action in the large-$N$, low-energy limit, underlying its duality to nearly AdS$_{2}$ gravity~\cite{10.1093/ptep/ptw124,PhysRevLett.117.111601,PhysRevD.94.106002}.
	Furthermore, the SYK model shows maximal quantum chaos in this limit~\cite{PhysRevD.94.106002,PhysRevLett.126.030602} together with spectral properties consistent with random matrix theory~\cite{PhysRevD.94.126010,Cotler:2016fpe,Gharibyan2018}.
	These chaotic and spectral properties reflect characteristic features of black-hole dynamics~\cite{Shenker2014,Maldacena2016,Cotler:2016fpe,Saad:2018bqo}, making the SYK model an ideal many-body platform for studying TW-like physics~\cite{Maldacena2017,maldacena2018eternaltraversablewormhole,Gao2021}.
	
	At finite $N$, one can probe TW-like physics at the quantum-circuit level using the TW protocol, illustrated in Fig.~\ref{figure1}a~\cite{Gao2021,PRXQuantum.4.010320,PRXQuantum.4.010321,PhysRevX.12.031013,Jafferis2022,Byun:2026ewk}.
	In this protocol, transmitting a signal across the wormhole corresponds to quantum teleportation of an injected qubit between the two boundary systems.
	This teleportation is typically quantified by the mutual information between a reference qubit and a target qubit.
	Reflecting the bulk sign dependence, the mutual information is larger for the coupling sign corresponding to a negative-energy perturbation than for the opposite sign~\cite{Gao2021,Jafferis2022,Lykken:2024ypy,Byun:2026ewk}.
	
	Implementing this protocol with the dense SYK model on near-term quantum processors is demanding, because a $q$-body all-to-all Hamiltonian involves $\binom{N}{q}$ interaction terms.
	Executing the resulting circuits requires a large circuit depth, which makes the teleportation signal vulnerable to hardware noise and errors.
	A widely used approach to reduce this overhead is Hamiltonian sparsification, leading to sparse SYK models as illustrated in Fig.~\ref{figure1}b.
	In the large-$N$ limit, sparse SYK models can preserve both the chaotic and the holographic properties of the dense model with only $O(N)$ interaction terms~\cite{Xu:2020shn,PhysRevD.103.106002,Caceres2021}.
	Sparsification therefore offers a practical route to reducing the circuit resources of the TW protocol while preserving the essential features of the dense SYK model.
	
	Following this approach, the first hardware implementation of the TW protocol in the SYK model was carried out on the Google Sycamore processor using a machine-learned $N = 7$ SYK Hamiltonian with five interaction terms~\cite{Jafferis2022}.
	Although that experiment observed the sign-dependent teleportation signal, subsequent studies questioned whether such an aggressively sparsified Hamiltonian retains genuine quantum chaos~\cite{Kobrin2025,gao2024commutingsykpseudoholographicmodel,Orman2025,1k6k-xhmk}; see also Ref.~\cite{Jafferis2025}.
	To address this concern, Ref.~\cite{Byun:2026ewk} identified a binary sparse $N = 8$ SYK Hamiltonian~\cite{PhysRevB.107.L081103} whose chaotic features agree with those of the dense $N = 8$ SYK model despite having only ten interaction terms.
	The expected teleportation signal was subsequently observed on a superconducting IBM quantum processor using this chaotic Hamiltonian.
	
	One of the remaining questions is how the hardware architecture affects the present-day quantum simulations of such many-body systems.
	As illustrated in Fig.~\ref{figure1}c, superconducting quantum processors generally have limited qubit connectivity.
	Implementing interactions between distant qubits therefore often requires additional routing operations, increasing the number of two-qubit gates and the circuit depth.
	This overhead can be particularly significant for the SYK model, which requires multiple two-qubit gates even for a single interaction term~\cite{PhysRevLett.119.040501,PhysRevD.109.105002,Granet2026}.
	Trapped-ion quantum processors, by contrast, offer native all-to-all connectivity, allowing two-qubit gates between arbitrary qubit pairs without additional routing~\cite{Chen2024benchmarkingtrapped}.
	Taking advantage of this connectivity, Ref.~\cite{Granet2026} recently simulated the real-time dynamics of a sparse $N = 24$ SYK model on a trapped-ion quantum processor; see also Ref.~\cite{Hayata:2026qcz}.\footnote{Recent hardware demonstrations of the SYK model on other quantum processors can be found in Refs.~\cite{PhysRevD.109.105002,Kundu_2025,CHOWDHURY2025108526}.}
	Given the sensitivity of the TW protocol to accumulated hardware errors, an interesting question is how much all-to-all connectivity can reduce the circuit resources and how clearly trapped-ion quantum processors can resolve the teleportation signal.\footnote{See Ref.~\cite{Shapoval2023towardsquantum} for a wormhole-inspired experiment with another many-body system on a trapped-ion quantum processor.}
	
	To address this question, we implement the TW protocol using the chaotic, hardware-efficient binary sparse $N = 8$ SYK Hamiltonian of Ref.~\cite{Byun:2026ewk} on IonQ trapped-ion quantum processors.
	We jointly optimize the Majorana fermion ordering in the Jordan--Wigner transformation and the Hamiltonian term ordering in the Trotterization to minimize the two-qubit gate count of the full circuit.
	By combining these optimizations with native all-to-all connectivity, we reduce the number of two-qubit gates by up to 51\% compared with the previous superconducting implementation~\cite{Byun:2026ewk}.
	
	We execute these circuits on two IonQ trapped-ion quantum processors, \texttt{forte-1} and \texttt{forte-enterprise-1}.
	We observe a clear sign-dependent asymmetry in the mutual information at multiple probe times, although hardware noise and errors still strongly suppress the magnitude of the signal.
	
	To mitigate such errors, we combine debiasing error mitigation~\cite{Maksymov:2023ukh} with symmetry-based quantum subspace expansion (S-QSE), a post-processing form of symmetry verification~\cite{PhysRevA.95.042308,PhysRevA.98.062339}.
	In particular, S-QSE uses the global parity conserved by the TW protocol directly from the existing hardware data, without requiring additional circuits or ancilla qubits.
	Applying S-QSE enhances the mutual information and its difference, even exceeding that of the previous superconducting implementation~\cite{Byun:2026ewk} in some cases.
	Also, S-QSE improves the agreement between the noisy and noiseless quantum states, as quantified by the trace distance and fidelity.
	Comparisons with the wrong parity sector and random subsampling further confirm that these improvements originate from the projection onto the correct parity sector.
	Furthermore, enforcing only the X-state structure implied by global parity conservation does not consistently enhance the teleportation signal.
	Instead, projecting onto the correct parity sector restores the coherence between the reference and target qubits, driving the signal enhancement.
	
	The main contributions of this work are threefold.
	First, we report the first experimental realization of the TW protocol in the SYK model on trapped-ion quantum processors and of the SYK model on the IonQ platform.
	Second, with reduced circuit overhead, we demonstrate that S-QSE enhances both the teleportation signal and the accuracy of the reconstructed state without additional quantum circuits or hardware runs.
	Third, we provide the first experimental analysis of how symmetry verification restores quantum coherence in the TW protocol and quantify its contribution to the enhancement of the wormhole-like teleportation signal.
	Together, these results provide a cross-architecture benchmark for assessing how hardware connectivity and symmetry-based error mitigation facilitate holographically motivated quantum simulations on present-day quantum processors.
	
	The rest of this paper is organized as follows.
	In Secs.~\ref{sec:2} and \ref{sec:3}, we summarize the TW protocol and the SYK model, respectively.
	In Sec.~\ref{sec:4}, we implement the TW protocol on IonQ quantum processors, and compare the results with those of the ideal simulator, the noisy simulator, and the noise model.
	In Sec.~\ref{sec:5}, we apply S-QSE to the hardware data and examine its effectiveness.
	We conclude in Sec.~\ref{sec:6}.

	\section{\label{sec:2}Traversable wormhole protocol}
	
	In this section, we briefly summarize the TW protocol.
	For Pauli matrices, we use the indices $\mu, \nu, \ldots$ for $\sigma_{\mu}\in\{I, X, Y, Z\}$ and $\alpha, \beta, \ldots$ for $\sigma_{\alpha}\in\{X, Y, Z\}$.
	
	The protocol operates on five registers: a message qubit $Q$, a reference qubit $P$, two boundary systems $L$ and $R$, and a target qubit $T$.
	The qubits on $P$ and $Q$ are maximally entangled, while the thermofield double (TFD) state is defined between $L$ and $R$ at an inverse temperature $\beta$:
	\begin{align}
		\label{eq1}
		|\Phi^{+}\rangle_{PQ} = \dfrac{1}{\sqrt{2}}(\ket{00} + \ket{11})_{PQ},\\
		\label{eq2}
		\ket{\mathrm{TFD}}_{LR} = \frac{1}{\sqrt{Z_{\beta}}}\sum_{n}e^{-\beta E_{n}/2}\ket{n}_{L}\otimes\ket{n}_{R},
	\end{align}
	where $Z_{\beta}$ is the partition function and $\{E_{n}\}$ are the energies of each system.
	Throughout this paper, we set $\beta = 3$.
	The target qubit is simply initialized in $\ket{0}_{T}$.
	Together, the full initial state of the TW protocol reads
	\begin{equation}
		\label{eq3}
		\ket{\rm in} = |\Phi^{+}\rangle_{PQ}\otimes \ket{\mathrm{TFD}}_{LR}\otimes \ket{0}_{T}.
	\end{equation}
	
	The boundary systems $L$ and $R$ evolve under $q$-local SYK Hamiltonians $H_{L}$ and $H_{R}$, respectively.
	Each Hamiltonian is built from $N$ Majorana fermions $\psi_{a}^{i}$ with $a = L, R$ and $i = 1, \ldots, N$, obeying $\{\psi_{a}^{i}, \psi_{b}^{j}\} = \delta_{ab}\delta^{ij}$.
	Encoding all $2N$ Majorana operators onto $N$ qubits via a Jordan--Wigner (JW) transformation maps each operator to a $2^{N}\times 2^{N}$ Hermitian matrix; details are provided in Sec.~\ref{sec:S1} of the Supplementary Information (SI).
	
	Starting from $\ket{\rm in}$, we first evolve the system backward by $U(-t_{0})$, where $U(t) = e^{-iH_{\rm tot}t}$ and $H_{\rm tot} = H_{L} + H_{R}$, placing the message insertion at the injection time $t = -t_{0}$.\footnote{In the hardware circuits, the time evolutions by $\mp t_{0}$ evolve only $H_{L}$, and the time evolution by $t_{1}$ evolves only $H_{R}$.
	For the exact time evolution, this gives the same dynamics as the time evolution by $H_{\rm tot}$.}
	Then, $\mathrm{SWAP}_{QL}$ exchanges $Q$ with a complex Dirac fermion mode of $L$; see Sec.~\ref{sec:S1} of the SI.
	Forward evolution $U(t_{0})$ then brings the system to $t = 0$, at which an instantaneous left--right coupling $e^{i\mu V}$ acts with coupling strength $\mu$ and~\cite{Gao2021,Jafferis2022}
	\begin{equation}
		\label{eq4}
		V = \frac{1}{qN}H_{\rm int},\qquad H_{\rm int} = i\sum_{j = 1}^{N}\psi_{L}^{j}\psi_{R}^{j}.
	\end{equation}
	In our sign convention, $\mu < 0$ opens a traversable window in the holographic regime, whereas $\mu > 0$ suppresses signal transfer~\cite{Gao2017,Gao2021}; we fix $\abs{\mu} = 12$ unless otherwise stated.
	After $U(t_{1})$ subsequently evolves the state to the readout time $t_{1}$, another SWAP operation $\mathrm{SWAP}_{RT}$ exchanges the corresponding Dirac mode of $R$ with $T$.
	Therefore, as illustrated in Fig.~\ref{figure1}a, the protocol maps $\ket{\rm in}$ to the final state
	\begin{equation}
		\label{eq5}
		\ket{\rm out} = \mathrm{SWAP}_{RT}U(t_{1})e^{i\mu V}U(t_{0})\mathrm{SWAP}_{QL}U(-t_{0})\ket{\rm in}.
	\end{equation}
	In hardware execution, however, $\mathrm{SWAP}_{RT}$ can be omitted by measuring the corresponding qubit of the $LR$ register directly, which lowers the circuit depth and reduces the hardware size to $N + 2$ qubits.
	Accordingly, we drop $\ket{0}_{T}$ and $\mathrm{SWAP}_{RT}$ from $\ket{\rm in}$ and $\ket{\rm out}$ below, letting $T$ refer directly to that readout qubit in $LR$.
	
		To quantify wormhole-like teleportation from $Q$ to $T$, we evaluate the mutual information between $P$ and $T$~\cite{Gao2021,Jafferis2022,Lykken:2024ypy,Byun:2026ewk},
	\begin{equation}
		\label{eq6}
		I_{PT}(t_{0}, t_{1}) = S_{P}(t_{0}, t_{1}) + S_{T}(t_{0}, t_{1}) - S_{PT}(t_{0}, t_{1}).
	\end{equation}
	Here, $S_{X}$ for $X \in \{P, T, PT\}$ denotes the entanglement entropy of the reduced density matrix $\rho_{X}$ obtained from $\outerproduct{\rm out}{\rm out}$.
	Unless stated otherwise, we evaluate this as the von Neumann entropy $S(\rho) = -\Tr(\rho\log_{2}\rho)$.
	
	To probe the wormhole-like dynamics, we consider two representative protocols: the symmetric protocol sets $t_{0} = t_{1}$ and varies them together, whereas the fixed-injection-time protocol holds $t_{0}$ fixed and varies $t_{1}$~\cite{Jafferis2022}.
	We refer to these protocols as SYM and FIX, respectively.
	In both protocols, chaotic finite-$N$ SYK models yield larger $I_{PT}$ for $\mu < 0$ than for $\mu > 0$ near the teleportation time, as in the holographic regime~\cite{Gao2021,Jafferis2022,Byun:2026ewk}.
	Accordingly, the mutual-information difference
	\begin{equation}
		\label{eq7}
		\Delta I_{PT}(t_{0}, t_{1}) \equiv I_{PT}(t_{0}, t_{1}; \mu < 0) - I_{PT}(t_{0}, t_{1}; \mu > 0)
	\end{equation}
	quantifies the sign-dependent asymmetry expected for wormhole-like teleportation.
	When signal transfer succeeds, $\Delta I_{PT}$ becomes positive around the teleportation time.
	
	\section{\label{sec:3}SYK models}
	
	In the standard formulation of the TW protocol, the two boundary systems $L$ and $R$ are described by Gaussian dense SYK (GdSYK) Hamiltonians of size $N$,
	\begin{equation}
		\label{eq8}
		H_{a} = i^{q/2}\sum_{1 \leq j_{1} < \cdots < j_{q} \leq N}J_{j_{1}\cdots j_{q}}\psi_{a}^{j_{1}}\cdots\psi_{a}^{j_{q}}
	\end{equation}
	with $a = L, R$, where the random couplings follow a Gaussian distribution with
	\begin{equation}
		\label{eq9}
		\overline{J_{j_{1}\cdots j_{q}}} = 0,
		\qquad
		\overline{J_{j_{1}\cdots j_{q}}^{2}} = \dfrac{J^{2}(q-1)!}{N^{q-1}}.
	\end{equation}
	Following Ref.~\cite{Byun:2026ewk}, we fix $N = 8$, $q = 4$, and $J = \sqrt{2}$ throughout this work.
	
	For near-term quantum-hardware implementations, sparsifying the SYK model is essential to reduce circuit depth.
	Below, we introduce two representative sparse SYK models: the Gaussian sparse SYK (GsSYK) model and the binary sparse SYK (bsSYK) model.
	
	\subsection{\label{sec:3a}Sparse SYK models}
	
	\smallskip
	\textit{1. GsSYK model.}---
	The GsSYK model is defined by
	\begin{align}
		\label{eq10}
		H_{a} = i^{q/2}\sum_{1 \leq j_{1} < \cdots < j_{q} \leq N}\mathcal{J}_{j_{1}\cdots j_{q}}\psi_{a}^{j_{1}}\cdots\psi_{a}^{j_{q}},\\
		\label{eq11}
		\mathcal{J}_{j_{1}\cdots j_{q}} = J_{j_{1}\cdots j_{q}}x_{j_{1}\cdots j_{q}},
	\end{align}
	where $x_{j_{1}\cdots j_{q}} \in \{0, 1\}$ determines whether a given interaction term is retained~\cite{Xu:2020shn,PhysRevD.103.106002,Caceres2021}.
	The retained Gaussian couplings have zero mean and rescaled variance
	\begin{equation}
		\label{eq12}
		\overline{J_{j_{1}\cdots j_{q}}} = 0,
		\qquad
		\overline{J_{j_{1}\cdots j_{q}}^{2}} = \frac{J^{2}(q-1)!}{p_{s}N^{q-1}},
	\end{equation}
	where each term is kept with probability $p_{s}$.
	In our finite-$N$ calculations, we fix the total number of retained terms to $K = p_{s}\binom{N}{q}$, recovering the dense limit at $p_{s} = 1$.
	
	\smallskip
	\textit{2. bsSYK model.}---
	A second sparse SYK model is the bsSYK model~\cite{PhysRevB.107.L081103}, which replaces the Gaussian couplings in \eqref{eq11} by discrete binary values:
	\begin{equation}
		\label{eq13}
		\mathcal{J}_{j_{1}\cdots j_{q}} = x_{j_{1}\cdots j_{q}}\,\eta_{j_{1}\cdots j_{q}}\,\mathcal{J},
		\qquad
		\eta_{j_{1}\cdots j_{q}} \in \{+1, -1\},
	\end{equation}
	where $\mathcal{J} = J/\sqrt{K}$.
	Hence, every retained term shares the same coupling magnitude $\mathcal{J}$.
	Here, $K$ interaction terms are selected uniformly at random and each sign $\eta_{j_{1}\cdots j_{q}}$ is drawn with equal probability.
	
	Under strong sparsification, it is known that the bsSYK model typically preserves quantum chaos more robustly than the GsSYK model at finite $N$~\cite{PhysRevB.107.L081103}.
	Since this robustness allows SYK-like chaotic dynamics with smaller $K$, the bsSYK model has been adopted in recent hardware-oriented quantum simulations~\cite{Byun:2026ewk,Bang:2026eof}, and we use it here as well.
	
	\subsection{\label{sec:3b}Representative chaotic bsSYK Hamiltonian}
	
	\begin{figure*}[t]
		\centering
		\includegraphics[width=\linewidth]{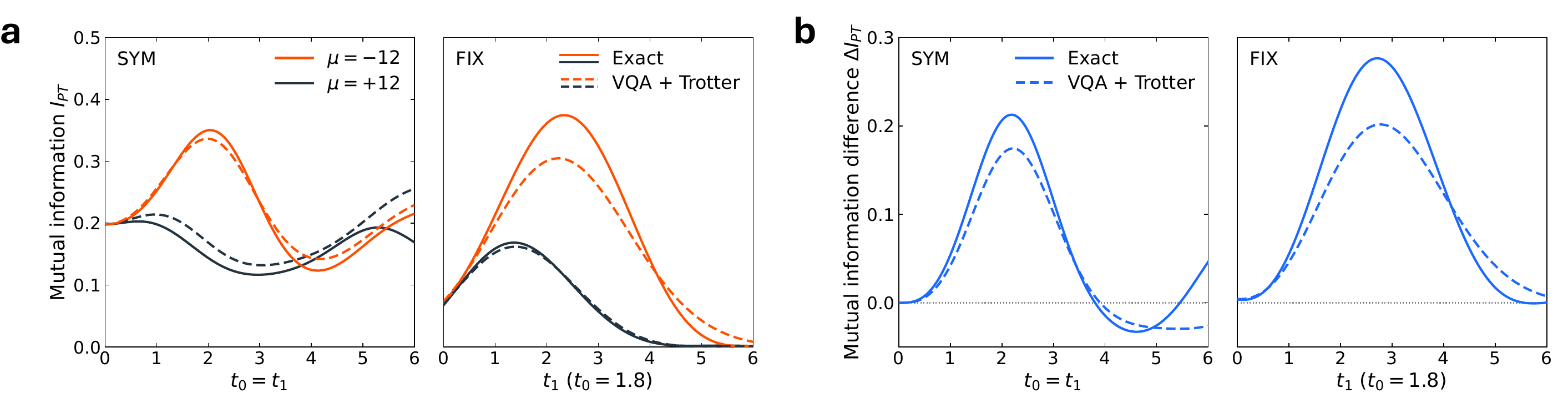}
		\caption{\label{figure2}
			Mutual information in SYM and FIX at $\beta = 3$, comparing exact dynamics with circuit approximations.
			Solid lines denote results obtained from the exact TFD state and exact time evolution, whereas dashed lines use the variationally prepared TFD state with Trotterized evolution (single-step second-order Suzuki--Trotterization for SYM and single-step first-order Lie--Trotterization for FIX).
			\textbf{a} Mutual information $I_{PT}$ in SYM (left) and FIX (right) for $\mu = -12, +12$ (orange, navy).
			\textbf{b} Mutual-information difference $\Delta I_{PT}$ in SYM (left) and FIX (right).
		}
	\end{figure*}
	
	As established in Ref.~\cite{Byun:2026ewk}, the $N = 8$ bsSYK model with $K = 10$ exhibits spectral quantum chaos, quantified by the spectral form factor and level-spacing distribution, matching those of the Gaussian orthogonal ensemble.
	It also reproduces the thermalization and scrambling behavior of the $N = 8$ GdSYK model.
	Because $N = 8$ and $K = 10$ yield shallow circuits while preserving the essential wormhole-like behavior of the dense model, we adopt this regime for our trapped-ion quantum computer experiments.
	Specifically, we use the representative chaotic $N = 8$ bsSYK Hamiltonian identified in Ref.~\cite{Byun:2026ewk},
	\begin{equation}
		\begin{aligned}
			\dfrac{H_{a}}{\mathcal{J}} =\;&
			-\Psi_{a}^{1247}
			+\Psi_{a}^{1268}
			-\Psi_{a}^{1345}
			+\Psi_{a}^{1378}
			-\Psi_{a}^{1456}\\
			&+\Psi_{a}^{1567}
			-\Psi_{a}^{2348}
			+\Psi_{a}^{2357}
			-\Psi_{a}^{2467}
			+\Psi_{a}^{3568},
		\end{aligned}
		\label{eq14}
	\end{equation}
	where $\Psi_{a}^{ijkl} \equiv \psi_{a}^{i}\psi_{a}^{j}\psi_{a}^{k}\psi_{a}^{l}$ with $\mathcal{J} = 1/\sqrt{5}$.
	In the same work, this Hamiltonian is shown to reproduce the quantum-chaos signatures of the GdSYK model, including spectral statistics and thermal two- and four-point correlators.
	It likewise exhibits the expected TW-like signatures, namely a positive peak in $\Delta I_{PT}$, causal time ordering, and size winding.
	For these reasons, we adopt this Hamiltonian for our trapped-ion quantum simulations.
	The ideal $I_{PT}$ and $\Delta I_{PT}$ of this Hamiltonian in SYM and FIX are illustrated in Fig.~\ref{figure2}.
	
	\section{\label{sec:4}Quantum simulation}
	
	The characteristic sign asymmetry of $I_{PT}$ for the $N = 8$ bsSYK Hamiltonian~\eqref{eq14} was previously observed on an IBM superconducting quantum processor, \texttt{ibm\_phoenix}~\cite{Byun:2026ewk}.
	Here, we construct the quantum circuits for the TW protocol using the same Hamiltonian.
	Then, we implement these circuits on the IonQ trapped-ion quantum processors.
	For FIX, we choose $t_{0} = 1.8$.
	
	\subsection{\label{sec:4a}Circuit optimization and transpilation}
	
	For quantum simulation, one requires three principal steps: (i) preparation of the TFD state, (ii) real-time evolution, and (iii) measurements.
	
	For (i), we variationally prepare the TFD state using a variational quantum algorithm (VQA)~\cite{Kandala2017,PhysRevLett.123.220502,doi:10.1073/pnas.2006337117,PhysRevA.104.012427,Ashfaq:2026his}.
	This is achieved by constructing a variational quantum circuit (VQC) which starts from the maximally entangled state $\ket{I}$ and gives an output state $\ket{\psi_{\rm VQA}(\bm{\theta})}$ with the variational parameters $\bm{\theta}$.
	We variationally optimize the VQC by classically maximizing the fidelity $F_{\rm VQA} = \abs{\innerproduct{\psi_{\rm VQA}(\bm{\theta})}{\mathrm{TFD}}}^{2}$.
	The detailed optimization process is described in Sec.~\ref{sec:S2} of the SI.
	We achieve $F_{\rm VQA} \simeq 0.94$ for both SYM and FIX.
	For SYM, this requires 96 single-qubit (11 GPi and 85 GPi2) and 29 two-qubit (ZZ) gates with depth 35 after transpilation to the native gate set of \texttt{forte-1} and \texttt{forte-enterprise-1}.
	For FIX, we have 92 single-qubit (10 GPi and 82 GPi2) and 29 two-qubit (ZZ) gates with depth 34.
	We denote the optimized states used in the hardware experiment as $\ket{\psi_{\rm VQA}}$.
	
	For (ii), we implement the real-time evolution using single-step first-order Lie--Trotterization for FIX and single-step second-order Suzuki--Trotterization for SYM~\cite{Seth1996,10.1063/1.529425}.
	Together with $\ket{\psi_{\rm VQA}}$, the first-order Lie--Trotterization reproduces the dynamics of $I_{PT}$ and $\Delta I_{PT}$ in FIX well, as shown in Fig.~\ref{figure2}.
	In SYM, however, $t_{0} = t_{1}$ grows simultaneously and produces larger Trotter errors, so the second-order Suzuki--Trotterization is required to reproduce $I_{PT}$ and $\Delta I_{PT}$ accurately.

	For a given Trotter step and order, we further optimize the ordering in the JW transformation and the Trotter term ordering to minimize the two-qubit gate count~\cite{Hastings:2014wyq,Chiew2023discoveringoptimal,9743179}.
	Changing the ordering in the JW transformation leaves $I_{PT}$ unchanged, whereas optimizing the Trotter term ordering lowers the gate count while preserving the dynamics of $I_{PT}$.
	For our hardware experiments, we determine both orderings separately for SYM and FIX, which are provided in Sec.~\ref{sec:S1} of the SI.
	
	For (iii), we adopt the two-qubit tomography on $P$ and $T$.
	For each value of $t_{1}$ and each sign of $\mu$, we run nine independent measurement circuits in the Pauli bases $\sigma_{\alpha}\otimes\sigma_{\beta}$ on $\mathcal{H}_{P}\otimes\mathcal{H}_{T}$.
	The $X$ and $Y$ measurements are implemented by appending single-qubit gates to the $ZZ$-measurement circuits.
	From the measurement outcomes, we estimate $\expval{\sigma_{\mu}\otimes\sigma_{\nu}}$.
	Here, we use $\expval{I\otimes I}=1$.
	In addition, $\expval{\sigma_{\alpha}\otimes I}$ and $\expval{I\otimes\sigma_{\beta}}$ are extracted from the single-qubit marginals by averaging over the repeated measurements of $\sigma_{\alpha}$ on $P$ and $\sigma_{\beta}$ on $T$, respectively.
	Thus, for simulating the TW protocol, it is sufficient to implement the nine circuits for $\sigma_{\alpha}\otimes\sigma_{\beta}$.
	Together, the two-qubit tomography gives the reconstructed density matrix using the Pauli expansion, such that~\cite{PhysRevA.64.052312, PhysRevA.93.062320}
	\begin{equation}
		\label{eq15}
		\rho_{PT} = \dfrac{1}{4}\sum_{\mu,\nu\in\{I,X,Y,Z\}}\expval{M_{\mu\nu}}M_{\mu\nu},
	\end{equation}
	where we have defined $M_{\mu\nu} \equiv \sigma_{\mu}\otimes\sigma_{\nu}$ on $\mathcal{H}_{P}\otimes\mathcal{H}_{T}$.
	The other states $\rho_{P}$ and $\rho_{T}$ are obtained from the reconstructed $\rho_{PT}$, subsequently giving the entanglement entropies and $I_{PT}$ following \eqref{eq6}.
	
	For SYM, the final transpiled ten-qubit circuit for the $ZZ$ measurement with $\mu = \pm12$ possesses 289 single-qubit gates (15 GPi and 274 GPi2) and 138 two-qubit (ZZ) gates, with depth 187.
	For FIX, the final transpiled ten-qubit circuit for the $ZZ$ measurement with $\mu = -12$ possesses 237 single-qubit gates (15 GPi and 222 GPi2) and 107 two-qubit (ZZ) gates, with depth 159.
	For $\mu = +12$, the circuit contains two more GPi2 gates.
	We also prepare the circuits for $\mu = 0$ to obtain a reference without the inter-boundary coupling, for which $I_{PT}$ vanishes in the absence of noise.
	At $\mu = 0$, $e^{i\mu V}$ is simply omitted.
	Thus, the circuit for the $ZZ$ measurement contains 273 single-qubit gates (15 GPi and 258 GPi2) and 137 two-qubit (ZZ) gates with depth 182 for SYM, and 227 single-qubit gates (15 GPi and 212 GPi2) and 106 two-qubit (ZZ) gates with depth 154 for FIX.
	
	\subsection{\label{sec:4b}Noiseless and noisy simulator}
	
	\begin{figure*}[tb]
		\centering
		\includegraphics[width=\linewidth]{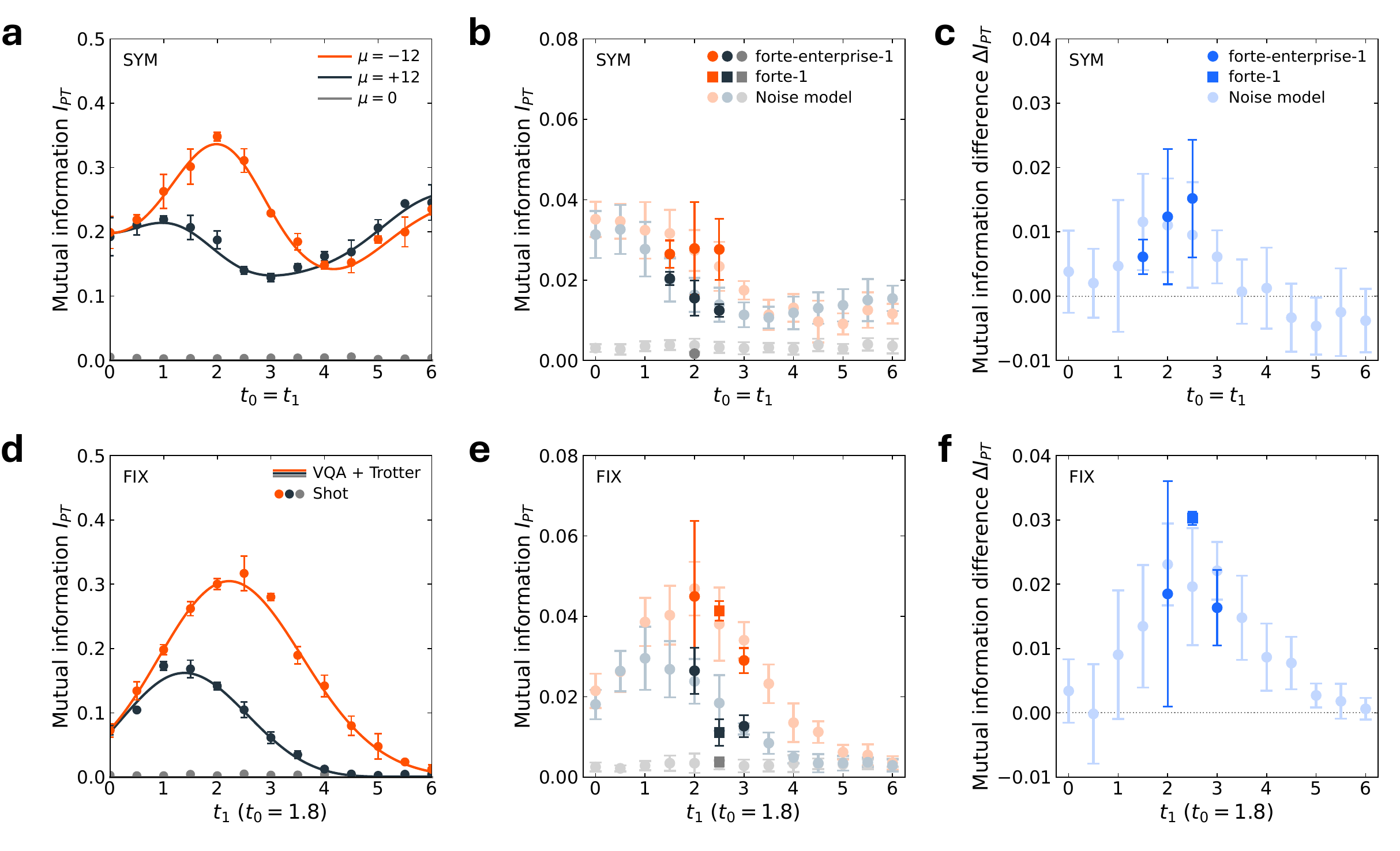}
		\caption{\label{figure3}
			Mutual information for the symmetric (SYM) and fixed-injection-time (FIX) protocols from the noiseless simulations, the hardware experiments, and the noise model.
			\textbf{a},\textbf{d} Mutual information $I_{PT}$ in SYM and FIX, respectively, for $\mu = -12, +12, 0$ (orange, navy, gray) from the noiseless statevector simulation with the hardware circuits (solid) and from the IonQ ideal simulator (circles).
			\textbf{b},\textbf{e} Mutual information $I_{PT}$ in SYM and FIX, respectively, for $\mu = \pm 12, 0$ from the IonQ backends \texttt{forte-enterprise-1} (circles) and \texttt{forte-1} (squares), and from the noise model (light circles).
			\textbf{c},\textbf{f} Mutual information difference $\Delta I_{PT}$ in SYM and FIX, respectively, from the QPUs (blue) and the noise model (light blue).
			All shot-based results use 2{,}000 shots per tomography circuit.
			The points and error bars denote the mean and standard deviation over the repetitions: three for the IonQ ideal simulator and the hardware experiments, and ten for the noise model.
			The hardware result at $\mu = 0$ is from a single repetition.
		}
	\end{figure*}

	We first examine whether the optimized circuits reproduce $I_{PT}$ and $\Delta I_{PT}$ in the noiseless simulation using the IonQ ideal simulator provided by the IonQ cloud service.
	For this, at each $t_{1}\in[0.0, 6.0]$ in steps of 0.5, we take 2{,}000 shots for each $\mu$ and each $M_{\alpha\beta}$ measurement in \eqref{eq15} with three repetitions.
	The results are shown in Figs.~\ref{figure3}a and d.
	As these figures show, the measurements with 2{,}000 shots closely reproduce the expected $I_{PT}$ in the ideal simulations.
	For $\mu = 0$, $I_{PT}$ remains close to zero over all probe times considered here.
	
	In Sec.~\ref{sec:S3} of the SI, we also examine the noisy simulation on the IonQ noisy simulator provided by the IonQ cloud service.
	As the results show, the cloud-based noisy simulation gives substantially suppressed $I_{PT}$ with inconsistent $\Delta I_{PT}$.

	\subsection{\label{sec:4c}Hardware experiment}

	We run the TW protocol on two IonQ backend devices \texttt{forte-1} and \texttt{forte-enterprise-1}.
	The probe times are chosen as $t_{0} = t_{1} = 1.5, 2.0, 2.5$ for SYM and $t_{1} = 2.0, 2.5, 3.0$ for FIX.
	These are chosen because $\Delta I_{PT}$ in the exact dynamics peaks near $t_{0} = t_{1} = 2.0$ in SYM and $t_{1} = 2.5$ in FIX, so we include one adjacent probe time on each side of these peaks.
	We mainly use \texttt{forte-enterprise-1} while \texttt{forte-1} is used at $t_{1} = 2.5$ in FIX.
	At each $t_{1}$, we take 2{,}000 shots for each $\mu = \pm 12$ and each $M_{\alpha\beta}$ measurement in \eqref{eq15}.
	We repeat the measurements three times.
	In addition, we run the protocol with $\mu = 0$ once as a reference experiment in SYM and FIX at $t_{0} = t_{1} = 2.0$ and $t_{1} = 2.5$, respectively.
	In every circuit, all ten physical qubits are measured, which provides the global parity used in Sec.~\ref{sec:5b}.
	
	For error mitigation, we adopt debiasing error mitigation provided by the IonQ cloud service without sharpening~\cite{Maksymov:2023ukh}.
	Additional symmetry-based error mitigation will be introduced in Sec.~\ref{sec:5}.
	The QPU times and calibration data of \texttt{forte-1} and \texttt{forte-enterprise-1} during the experiments are summarized in Sec.~\ref{sec:S4} of the SI.

	Figure~\ref{figure3} shows the hardware results together with the data-fitted noise model described in Sec.~\ref{sec:S3} of the SI.
	As shown in Figs.~\ref{figure3}b and e, while the hardware noise degrades the overall values of $I_{PT}$, the hardware results show larger $I_{PT}$ for $\mu = -12$ than for $\mu = +12$ at every $t_{1}$ in both SYM and FIX.
	The resulting $\Delta I_{PT}$ in Figs.~\ref{figure3}c and f is positive in all three repetitions.
	At $\mu = 0$, the hardware gives $I_{PT}$ close to zero in both SYM and FIX.
	Thus, we conclude that we observe a clear signal of asymmetry in $I_{PT}$ in both protocols.
	All $\rho_{PT}$ reconstructed from the two-qubit tomography are physical.
	We find that our hardware results are statistically significant at multiple probe times, quantified by the Student's $t$-test; see Sec.~\ref{sec:S5} of the SI.
	The results with the second R\'enyi entropy are presented in Sec.~\ref{sec:S5} of the SI.
	
	We observe that the hardware values of $I_{PT}$ for $\mu = -12$ and $\Delta I_{PT}$ are much larger than those of the IonQ noisy simulator.
	Moreover, the hardware results show a more consistent positive $\Delta I_{PT}$ across the measured probe times.
	Thus, the IonQ noisy simulator gives a much smaller signal than the hardware experiments with debiasing error mitigation.
	
	It is worthwhile to compare our circuit resources and teleportation signal with those of the previous superconducting implementation~\cite{Byun:2026ewk}.
	For the $ZZ$ measurement with $\mu = \pm 12$, the number of two-qubit gates decreases from 282 to 138 in SYM and from 150 to 107 in FIX, corresponding to reductions of 51\% and 29\%, respectively.
	The circuit depth also decreases from 580 to 187 in SYM and from 317 to 159 in FIX, corresponding to reductions of 68\% and 50\%.
	In particular, our SYM circuit on the trapped-ion processors uses fewer two-qubit gates than the FIX circuit on \texttt{ibm\_phoenix}.
	This is noteworthy because the SYM circuit employs second-order Suzuki--Trotterization, whereas the FIX circuit employs first-order Lie--Trotterization, which typically requires fewer gates.
	For the teleportation signal, the raw $I_{PT}$ and $\Delta I_{PT}$ in SYM are comparable in magnitude to those on \texttt{ibm\_phoenix}.
	In FIX, our raw $I_{PT}$ and $\Delta I_{PT}$ at $t_{1} = 2.5$ are about two to three times smaller than on \texttt{ibm\_phoenix}.
	Meanwhile, the experiment on \texttt{ibm\_phoenix} employed dynamical decoupling and measurement twirling with 10{,}000 shots and ten repetitions.
	In addition, the two-qubit gate errors on \texttt{ibm\_phoenix}~\cite{Byun:2026ewk} are lower than those on the IonQ devices reported in Sec.~\ref{sec:S4} of the SI.
	Given these differences, the consistent positive $\Delta I_{PT}$ observed here, including its comparable magnitude in SYM, is notable.
	It therefore shows that native all-to-all connectivity and circuit optimization help preserve the teleportation signal despite higher two-qubit gate errors.
	
	\section{\label{sec:5}Symmetry-based error mitigation}
	
	To further mitigate hardware errors in the measured data of Sec.~\ref{sec:4c}, we apply symmetry-based quantum subspace expansion (S-QSE), a post-processing form of symmetry verification~\cite{PhysRevA.95.042308,PhysRevA.98.062339}, using the global parity conserved by the TW protocol.
	We first identify this parity symmetry and verify that the variational state $\ket{\psi_{\rm VQA}}$ respects it.
	We then apply S-QSE directly to the existing tomography data without additional quantum circuits and verify its effect on $I_{PT}$ and $\Delta I_{PT}$.
	Finally, we assess whether S-QSE also improves the reconstructed quantum state relative to its noiseless counterpart.
	
	\subsection{\label{sec:5a}Parity symmetry}
	
	The TW protocol possesses a global $\mathbb{Z}_{2}$ parity symmetry under the parity operator
	\begin{equation}
		\label{eq16}
		\mathcal{P} = Z_{P}Z_{Q}\mathcal{P}_{LR}, \qquad \mathcal{P}_{LR} = \prod_{j\in L,R}Z_{j}.
	\end{equation}
	The reason for this is as follows.
	First, $H_{L}$, $H_{R}$, and $V$ consist of products of an even number of Majorana operators, so $[H_{\rm tot}, \mathcal{P}_{LR}] = 0$ and $[V, \mathcal{P}_{LR}] = 0$ hold in both exact and Trotterized evolutions.
	Also, all SWAP operations preserve the corresponding global parity.
	In the initial state, we have $Z_{P}Z_{Q}|\Phi^{+}\rangle_{PQ} = |\Phi^{+}\rangle_{PQ}$.
	In addition, $\mathcal{P}_{LR}\ket{I} = -\ket{I}$ under the JW transformations in Sec.~\ref{sec:S1} of the SI.
	Thus, the evolution $e^{-\beta H_{\rm tot}/4}$ in $\ket{\rm TFD}$ also preserves the parity, giving
	\begin{equation}
		\label{eq17}
		\mathcal{P}_{LR}\ket{\rm TFD} = -\ket{\rm TFD}.
	\end{equation}
	Therefore, in the absence of hardware noise and error, we have
	\begin{equation}
		\label{eq18}
		\mathcal{P}\ket{\rm in} = -\ket{\rm in},\qquad \mathcal{P}\ket{\rm out} = -\ket{\rm out}.
	\end{equation}
	Thus, the ideal TW protocol remains entirely in the parity-odd sector with eigenvalue $p = -1$.
	Meanwhile, hardware noise can transfer population outside this symmetry sector, which motivates the use of the conserved parity for error mitigation in this work.
	In our $N = 8$ case, we have $\mathcal{P} = Z^{\otimes 10}$ and $\mathcal{P}_{LR} = Z^{\otimes 8}$.
	
	While the exact TFD state belongs to the odd-parity sector, it is useful to verify whether the optimized state $\ket{\psi_{\rm VQA}}$ used in the hardware experiment also remains in this sector.
	Because $\ket{\rm TFD}$ satisfies \eqref{eq17}, we find that maximizing the fidelity suppresses the even-parity component of $\ket{\psi_{\rm VQA}}$.
	We verify numerically that $\expval{\mathcal{P}_{LR}} = -1$ within numerical precision for the optimized $\ket{\psi_{\rm VQA}}$ in both SYM and FIX.
	The decomposition of $\ket{\psi_{\rm VQA}}$ by parity and its convergence during optimization are shown in Sec.~\ref{sec:S2} of the SI.
	
	\subsection{\label{sec:5b}Symmetry-based quantum subspace expansion}

	To mitigate hardware errors that transfer population outside the physical parity sector, we apply S-QSE to the TW protocol.
	Since the target sector has parity $p=-1$, the corresponding projector is
	\begin{equation}
		\label{eq19}
		\Pi_{-} = \dfrac{I - \mathcal{P}}{2}.
	\end{equation}
	The quantity $p_{-} = \expval{\Pi_{-}}$ therefore measures the population remaining in the target odd-parity sector.
	For an observable $O$ satisfying $[O,\mathcal{P}]=0$, the symmetry-projected expectation value is~\cite{PhysRevA.98.062339}
	\begin{equation}
		\label{eq20}
		\expval{O}_{-} = \dfrac{\expval{\Pi_{-}O\Pi_{-}}}{\expval{\Pi_{-}}} = \dfrac{\expval{O}-\expval{O\mathcal{P}}}{1-\expval{\mathcal{P}}}.
	\end{equation}
	In contrast, for an observable satisfying $\{O,\mathcal{P}\}=0$, one has $\Pi_{-}O\Pi_{-}=0$ and hence $\expval{O}_{-}=0$.
	
	In our experiment, the observables required for two-qubit tomography are the Pauli operators $O = M_{\mu\nu}$.
	For each $M_{\mu\nu}$, we evaluate the corresponding symmetry-projected expectation value according to its commutation relation with $\mathcal{P}$.
	That is, among the 16 possible $M_{\mu\nu}$, eight operators $II$, $IZ$, $ZI$, $ZZ$, $XX$, $XY$, $YX$, and $YY$ commute with $\mathcal{P}$, while the other eight operators anticommute with $\mathcal{P}$, so that $\expval{M_{\mu\nu}}_{-} = 0$.
	The mitigated reduced density matrix is then reconstructed as
	\begin{equation}
		\label{eq21}
		\rho_{PT}^{-} = \frac{1}{4}\sum_{\mu,\nu\in\{I,X,Y,Z\}}\expval{M_{\mu\nu}}_{-}M_{\mu\nu}.
	\end{equation}
	We subsequently obtain the mitigated mutual information from $\rho_{PT}^{-}$.

	We apply the S-QSE procedure to the raw hardware results and the noise model in Sec.~\ref{sec:4}.
	In \eqref{eq20}, $\expval{O}$ is given by the raw $\expval{M_{\mu\nu}}$ in \eqref{eq15}.
	Because every tomography circuit measures all ten qubits, $\expval{\mathcal{P}}$ is obtained directly from the $ZZ$ measurement.
	For the same reason, every $\expval{O\mathcal{P}}$ with $[O, \mathcal{P}] = 0$ in \eqref{eq20} can also be extracted from the raw data with no extra circuits.
	Specifically, basis rotations act only on $P$ and $T$ while the remaining eight qubits are always measured in the $Z$ basis, so each commuting $O\mathcal{P}$ maps onto operators already measured within the nine tomography settings.
	With $Z_{\rm rest} = \prod_{i\neq P,T}Z_{i}$, this reads
	\begin{equation}
		\label{eq22}
		M_{\mu\nu}\mathcal{P} = (\sigma_{\mu}Z)_{P}\otimes(\sigma_{\nu}Z)_{T}\otimes Z_{\rm rest}.
	\end{equation}
	For example, we have $X_{P}X_{T}\mathcal{P} = -Y_{P}Y_{T}Z_{\rm rest}$, so $\expval{XX\mathcal{P}}$ in \eqref{eq20} is obtained directly from the $YY$ measurement.
	Another equivalent representation of \eqref{eq21} and its verification are described in Sec.~\ref{sec:S6} of the SI.
	
	\begin{figure*}[tb]
		\centering
		\includegraphics[width=\linewidth]{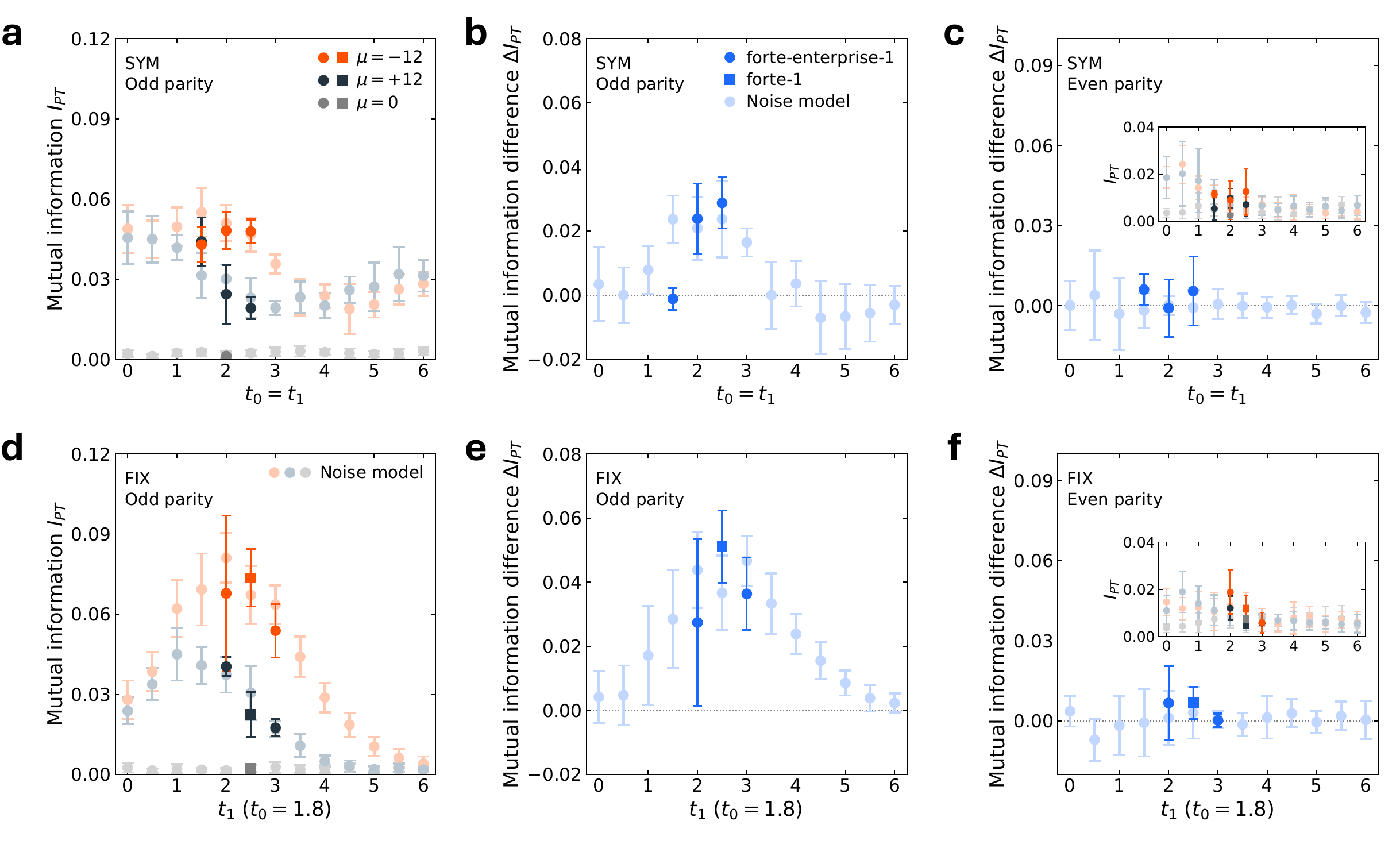}
		\caption{\label{figure4}
			Mutual information after S-QSE for the symmetric (SYM) and fixed-injection-time (FIX) protocols from the hardware experiments and the noise model in Fig.~\ref{figure3}.
			\textbf{a},\textbf{d} Mutual information $I_{PT}$ with the odd-parity-based S-QSE in SYM and FIX, respectively, for $\mu = \pm 12, 0$.
			\textbf{b},\textbf{e} Mutual information difference $\Delta I_{PT}$ with the odd-parity-based S-QSE in SYM and FIX, respectively.
			\textbf{c},\textbf{f} Mutual information difference $\Delta I_{PT}$ with the even-parity-based S-QSE in SYM and FIX, respectively.
			The insets show the mutual information $I_{PT}$ for $\mu = \pm 12, 0$.
		}
	\end{figure*}
	
	Figure~\ref{figure4} shows the mutual information after applying S-QSE.
	On the hardware, the parity expectation value $\expval{\mathcal{P}}$ is negative in both SYM and FIX, so that 57--61\% and 62--68\% of the shots remain in the odd-parity sector, respectively.
	As shown in Figs.~\ref{figure4}a, b, d, and e, the odd-parity-based S-QSE increases $I_{PT}$ for $\mu = \pm 12$ on the hardware compared with the raw data in Fig.~\ref{figure3}.
	Simultaneously, this enhancement also applies to $\Delta I_{PT}$ at most probe times.
	The noise model shows the same enhancement of $\Delta I_{PT}$.
	At $\mu = 0$, $I_{PT}$ remains close to zero after S-QSE, so that the projection does not create a spurious signal without the inter-boundary coupling.
	All the mitigated density matrices $\rho_{PT}^{-}$ on the hardware turn out to be physical.
	
	To verify the performance of S-QSE, we compare it with the even-parity-based S-QSE and random subsampling.
	For the former case, we replace $\Pi_{-}$ with $\Pi_{+} = (I + \mathcal{P})/2$ in \eqref{eq20} and denote the resulting density matrix as $\rho_{PT}^{+}$.
	For the latter case, we test whether reducing the number of shots alone can enhance $I_{PT}$ or $\Delta I_{PT}$.
	In each tomography circuit, we randomly select a fraction $p_{-}$ of the shots to reconstruct $\rho_{PT}^{\rm rand}$ without parity projection, as detailed in Sec.~\ref{sec:S6} of the SI.
	Because $I_{PT}$ is a nonlinear function of $\rho_{PT}$, shot noise from a finite number of shots can introduce a positive bias in $I_{PT}$.
	In Sec.~\ref{sec:S6} of the SI, we evaluate this bias directly from the measured counts using a nonparametric bootstrap~\cite{10.1214/aos/1176344552}.
	This analysis confirms that the bias from shot noise is smaller under S-QSE than in the raw data or in the random subsampling.
	Hence, shot noise does not account for the enhancement of $I_{PT}$ or $\Delta I_{PT}$ under S-QSE.
	As shown in Figs.~\ref{figure4}c and f, the even-parity sector substantially degrades $I_{PT}$ compared to the raw and odd-parity-based S-QSE data.
	As a result, the sign asymmetry almost disappears in this sector.
	Also, as shown in Sec.~\ref{sec:S6} of the SI, the random subsampling does not meaningfully enhance either $I_{PT}$ or $\Delta I_{PT}$ compared to the raw data.
	These results indicate that S-QSE enhances the teleportation signal through projection onto the physically correct parity sector, acting as genuine error mitigation.
	In contrast, the projection onto the wrong parity sector suppresses the teleportation signal.
	
	Here, we comment on the S-QSE results in comparison with the previous superconducting implementation in Ref.~\cite{Byun:2026ewk}.
	We find that S-QSE yields $I_{PT}$ and $\Delta I_{PT}$ comparable in magnitude to the error-mitigated results in that work for both protocols.
	Moreover, after S-QSE, we observe larger $\max\Delta I_{PT}$ in SYM than that in Ref.~\cite{Byun:2026ewk}, while $\max\Delta I_{PT}$ in FIX is smaller than that in the same work.
	Together with the raw-data comparison in Sec.~\ref{sec:4}, these observations suggest that S-QSE can be as effective as the error-mitigation techniques used in the superconducting implementation for the TW protocol.
	
	\subsection{\label{sec:5c}Reconstructed state after S-QSE}

	To examine whether S-QSE improves the reconstructed quantum state itself beyond the enhancement of $I_{PT}$, we compare $\rho_{PT}$ and $\rho_{PT}^{-}$ with the noiseless counterpart $\rho_{PT}^{(0)}$.
	Here $\rho_{PT}^{(0)}$ is obtained from the noiseless statevector simulation of the circuit used in the hardware experiment, i.e., $\ket{\psi_{\rm VQA}}$ followed by the Trotterization.\footnote{This choice separates the hardware noise from the approximations of the variational TFD state and the Trotterization.}
	We also compare the two controls in Sec.~\ref{sec:5}: the even-parity-based S-QSE and the random subsampling.
	We quantify the deviation from $\rho_{PT}^{(0)}$ by the trace distance
	\begin{equation}
		\label{eq23}
		D(\rho,\sigma) = \frac{1}{2}\norm{\rho-\sigma}_{1},
	\end{equation}
	where $\norm{O}_{1} = \Tr\sqrt{O^{\dagger}O}$, and the fidelity
	\begin{equation}
		\label{eq24}
		F(\rho,\sigma) = \left(\Tr\sqrt{\sqrt{\rho}\,\sigma\sqrt{\rho}}\right)^{2}.
	\end{equation}
	We also evaluate $D$ and $F$ between $I/4$ and $\rho_{PT}^{(0)}$ as a reference.
	
	\begin{figure*}[tb]
		\centering
		\includegraphics[width=\linewidth]{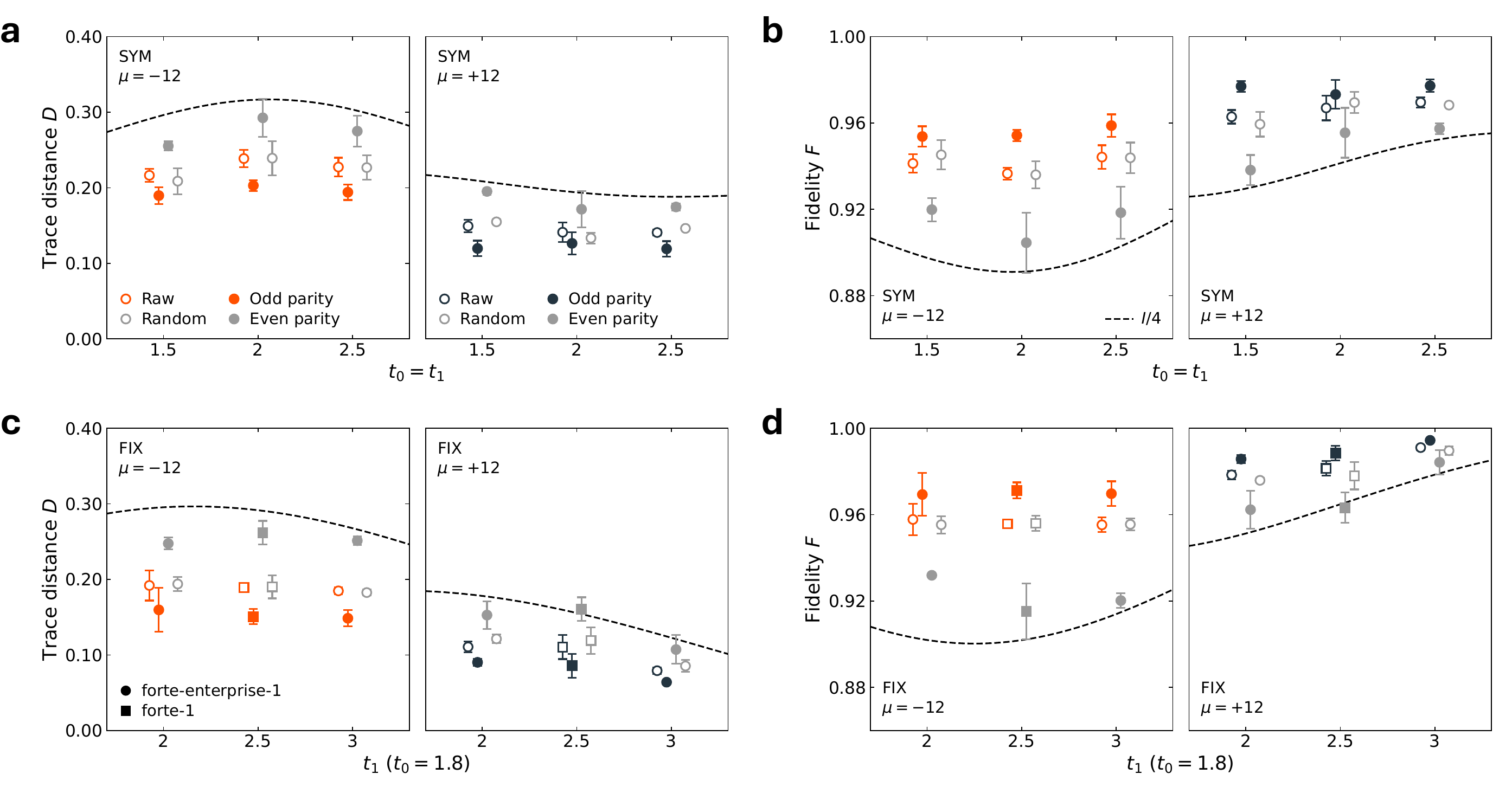}
		\caption{\label{figure5}
			Trace distance and fidelity between the states reconstructed from the hardware experiments and the noiseless state $\rho_{PT}^{(0)}$ for the symmetric (SYM) and fixed-injection-time (FIX) protocols.
			\textbf{a},\textbf{c} Trace distance $D$ to $\rho_{PT}^{(0)}$ in SYM and FIX, respectively, for $\mu = -12$ (left) and $\mu = +12$ (right).
			\textbf{b},\textbf{d} Fidelity $F$ to $\rho_{PT}^{(0)}$ in SYM and FIX, respectively, for $\mu = -12$ (left) and $\mu = +12$ (right).
			The states are the raw data $\rho_{PT}$ (open orange and navy), the odd-parity-based S-QSE $\rho_{PT}^{-}$ (filled orange and navy), the even-parity-based S-QSE $\rho_{PT}^{+}$ (filled gray), and the random subsampling $\rho_{PT}^{\rm rand}$ (open gray), from the IonQ backends \texttt{forte-enterprise-1} (circles) and \texttt{forte-1} (squares).
			The dashed lines denote the values of the maximally mixed state $I/4$.
			The points and error bars denote the mean and standard deviation over three repetitions, and the points at the same time are shifted horizontally for visibility.
		}
	\end{figure*}
	
	The comparisons are summarized in Fig.~\ref{figure5}.
	For both signs of $\mu$, S-QSE reduces $D$ and increases $F$.
	This behavior is observed in all three repetitions for both signs of $\mu$.
	In contrast, the even-parity-based S-QSE increases $D$ and decreases $F$ compared with $\rho_{PT}$ in all three repetitions for both signs of $\mu$.
	For the random subsampling, $D$ and $F$ remain comparable to those of $\rho_{PT}$ almost within the standard deviations.
	Therefore, on average at every probe time, $\rho_{PT}^{-}$ is the closest to $\rho_{PT}^{(0)}$ among $\rho_{PT}$, $\rho_{PT}^{\pm}$, and $\rho_{PT}^{\rm rand}$ for both signs of $\mu$.
	This improvement is consistent with the enhancement of $I_{PT}$ and $\Delta I_{PT}$ in Sec.~\ref{sec:5b}.
	These results indicate that the projection onto the correct parity sector improves not only the teleportation signal but also the agreement between the reconstructed state and its noiseless counterpart.
	A similar analysis using the Hilbert--Schmidt projection is described in Sec.~\ref{sec:S6} of the SI.
	
	To understand why S-QSE enhances both the mutual information and the reconstructed state, we examine the symmetry structure of $\rho_{PT}$.
	Because the ideal TW protocol conserves the global parity $\mathcal{P} = M_{ZZ}\otimes Z_{\rm rest}$, any parity-invariant ten-qubit state $\rho$ satisfying $\mathcal{P}\rho\mathcal{P} = \rho$ yields $[\rho_{PT}, M_{ZZ}] = 0$.
	In the computational basis of $P$ and $T$, this commutation relation constrains $\rho_{PT}$ to an X-state form~\cite{2011832.2011835},
	\begin{equation}
		\label{eq25}
		\rho_{PT}^{X} = 
		\begin{pmatrix}
			\rho_{00, 00} & 0 & 0 & \rho_{00, 11}\\
			0 & \rho_{01, 01} & \rho_{01, 10} & 0\\
			0 & \rho_{01, 10}^{*} & \rho_{10, 10} & 0\\
			\rho_{00, 11}^{*} & 0 & 0 & \rho_{11, 11}\\
		\end{pmatrix},
	\end{equation}
	matching the theoretical structure of the TW protocol~\cite{Gao2021}.
	Its two independent off-diagonal entries are denoted by $w \equiv \rho_{00,11}$ and $z \equiv \rho_{01,10}$.
	To isolate the effect of restoring this symmetry structure alone, we define the X-state projection~\cite{Rau_2009}
	\begin{equation}
		\label{eq26}
		\rho_{PT}^{X} = \frac{1}{2}\left(\rho_{PT} + M_{ZZ}\rho_{PT}M_{ZZ}\right),
	\end{equation}
	which maps $\rho_{PT}\mapsto\rho_{PT}^{X}$.
	This projection removes only the eight Pauli components that anticommute with $\mathcal{P}$, leaving all diagonal and anti-diagonal entries of $\rho_{PT}$ unchanged.
	Using $\Pi_{\pm} = (I \pm \mathcal{P})/2$, we decompose $\rho_{PT}^{X}$ into the two global parity sectors as
	\begin{equation}
		\label{eq27}
		\rho_{PT}^{X} = p_{-}\rho_{PT}^{-} + p_{+}\rho_{PT}^{+},
	\end{equation}
	where $p_{+} = 1 - p_{-}$.
	
	As detailed in Sec.~\ref{sec:S7} of the SI, applying the X-state projection alone does not consistently enhance the teleportation signal on the hardware.
	Instead, $\rho_{PT}^{X}$ slightly lowers $I_{PT}$ at every probe time by removing shot noise in the symmetry-forbidden components, and it leaves $\Delta I_{PT}$ nearly unchanged at most of the probe times.
	Likewise, $\rho_{PT}^{X}$ yields only a negligible improvement in $D$ and $F$ relative to $\rho_{PT}$, roughly an order of magnitude smaller than that of $\rho_{PT}^{-}$.
	Thus, preserving the X-state structure alone does not protect the teleportation signal when hardware noise transfers population into the even-parity sector.
	
	These results show that the enhancement under S-QSE arises from selecting the physical odd-parity sector $\rho_{PT}^{-}$ rather than merely enforcing the X-state form.
	The X-state structure further allows us to identify which correlations contribute to the enhancement of the teleportation signal.
	To do this, we exactly decompose the mutual information $I_{PT}^{X}$ of $\rho_{PT}^{X}$ as
	\begin{equation}
		\label{eq28}
		I_{PT}^{X} = I_{\rm diag} + I_{w} + I_{z},
	\end{equation}
	where $I_{\rm diag}$ is the classical mutual information in the computational basis, and $I_{w}$ and $I_{z}$ quantify the contributions of the two coherences $w$ and $z$, respectively.
	The detailed derivation is provided in Sec.~\ref{sec:S7} of the SI.
	In our hardware data, across all 12 experimental conditions with $\mu = \pm 12$, the off-diagonal coherence accounts for $56.5\text{--}96.4\%$ of the enhancement in $I_{PT}$.
	Also, the coherence gain upon odd-parity projection relative to $\rho_{PT}^{X}$ arises almost entirely from $I_{w}$.
	In particular, $w$ quantifies the transfer of the coherence associated with the initial Bell state $\ket{\Phi^{+}}_{PQ}$, as can be seen from the Choi representation of the TW protocol; see Sec.~\ref{sec:S7} of the SI.

	We refer to $w$ as the Bell coherence and denote it by $w^{\rm raw}$ and $w^{\pm}$ for $\rho_{PT}$ and $\rho_{PT}^{\pm}$, respectively. 
	On the hardware, we find $|w^{-}| > |w^{\rm raw}|$ in all 12 experimental conditions. 
	This increase in $|w|$ can be understood directly from \eqref{eq27}.
	Since the X-state projection preserves $w$, we have
	\begin{equation}
		\label{eq29}
		w^{\rm raw} = p_{-}w^{-} + p_{+}w^{+}.
	\end{equation}
	Suppose that the Bell coherence remains larger in the odd-parity sector than in the even-parity sector, i.e., $|w^{-}| > |w^{+}|$.
	It then follows from the triangle inequality that
	\begin{equation}
		\label{eq30}
		|w^{\rm raw}| \leq p_-|w^-|+p_+|w^+| \leq |w^-|.
	\end{equation}
	The second inequality is strict whenever $p_{+} > 0$.
	Thus, population in the even-parity sector suppresses the Bell coherence irrespective of the relative phase between $w^{-}$ and $w^{+}$.
	Indeed, on the hardware, we find that $0.19 \lesssim |w^{+}|/|w^{-}| \lesssim 0.49$ across the 12 experimental conditions.
	Selecting the odd-parity sector therefore removes this suppression and partially recovers the Bell coherence.

	To connect this recovery to the sign-dependent signal, we first note that $I_{w}$ increases with $|w|$ for fixed diagonal entries, as shown in Sec.~\ref{sec:S7} of the SI. 
	On the hardware, selecting the odd-parity sector indeed increases $I_{w}$ for both signs of $\mu$ at all six probe times. 
	Since $\Delta I_{PT}$ is the difference in $I_{PT}$ between the two signs of $\mu$, we compare this increase in $I_{w}$ between $\mu = -12$ and $\mu = +12$. 
	To do this, we define $\Delta I_{j} \equiv I_{j}(\mu = -12) - I_{j}(\mu = +12)$ with $j = {\rm diag}, w, z$. 
	Since \eqref{eq28} holds for both $\rho_{PT}^{X}$ and $\rho_{PT}^{-}$, the change in $\Delta I_{PT}$ from $\rho_{PT}^{X}$ to $\rho_{PT}^{-}$ is the sum of the changes in $\Delta I_{\rm diag}$, $\Delta I_{w}$, and $\Delta I_{z}$.
	Thus, when $I_{w}$ increases more for $\mu = -12$ than for $\mu = +12$, the recovery of the Bell coherence increases $\Delta I_{w}$ and contributes to the enhancement of $\Delta I_{PT}$.
	Remarkably, the mean changes in $\Delta I_{w}$ and $\Delta I_{PT}$ upon selecting the odd-parity sector relative to the X-state projection have the same sign at all six probe times.
	Also, the change in $\Delta I_{w}$ largely contributes to that in $\Delta I_{PT}$ at most of these probe times.
	In particular, at $t_{0} = t_{1} = 1.5$ in SYM, the decrease in $\Delta I_{w}$ outweighs the positive diagonal contribution, accounting for the only observed reduction in $\Delta I_{PT}$.
	Thus, the recovery of the Bell coherence $w$ determines whether selecting the odd-parity sector enhances or suppresses $\Delta I_{PT}$.
	By partially restoring this coherence between $P$ and $T$, S-QSE drives the observed enhancement of $I_{PT}$ and $\Delta I_{PT}$.
	
	\section{\label{sec:6}Discussion}
	
	In this work, we experimentally implemented the TW protocol on the IonQ trapped-ion quantum processors \texttt{forte-1} and \texttt{forte-enterprise-1} using the chaotic binary sparse $N = 8$ SYK Hamiltonian of Ref.~\cite{Byun:2026ewk}.
	Applying post-processing symmetry verification, we observed an enhanced signature of wormhole-like teleportation despite substantial hardware noise.
	In particular, we identified how S-QSE partially restored the quantum coherence underlying this teleportation, enhancing its signature without additional quantum hardware runs.
	
	By exploiting native all-to-all connectivity and optimizing the quantum circuits, we reduced the number of two-qubit gates by 51\% in SYM and 29\% in FIX for the $ZZ$ measurement compared with the previous superconducting implementation~\cite{Byun:2026ewk}.
	The corresponding circuit depths decreased by 68\% and 50\%, respectively.
	The reduction was more pronounced in SYM: it required even fewer two-qubit gates than the FIX circuit on the superconducting processor.
	
	Despite the reduction in circuit complexity, hardware noise substantially suppressed the mutual information $I_{PT}$ and $\Delta I_{PT}$ compared with the noiseless simulations.
	Nevertheless, the expected sign-dependent asymmetry $\Delta I_{PT}$ was positive in all three independent repetitions at every measured probe time in both SYM and FIX, and statistically significant at multiple probe times.
	We also found that the IonQ noisy simulator gave much smaller $I_{PT}$ for $\mu=-12$ and $\Delta I_{PT}$ than the hardware runs with debiasing error mitigation.
	
	To mitigate hardware errors, we applied S-QSE using the global parity symmetry conserved by the TW protocol.
	Projection onto the odd-parity sector enhanced $I_{PT}$ for both signs of $\mu$ and increased $\Delta I_{PT}$ at most probe times, while $I_{PT}$ remained close to zero for $\mu=0$.
	Furthermore, the peak in SYM was observed to be larger than that in the superconducting implementation in Ref.~\cite{Byun:2026ewk}.
	Indeed, S-QSE reduced the trace distance and increased the fidelity with respect to the noiseless state in all three repetitions for both signs of $\mu$.
	In contrast, projection onto the even-parity sector suppressed the asymmetry and degraded the reconstructed state.
	Also, the random subsampling matching $p_{-}$ obtained from the $ZZ$ measurement yielded results comparable to the raw data without meaningful enhancement.
	These comparisons confirm that the improvement originated from projection onto the correct parity sector rather than from reducing the number of shots.
	Moreover, enforcing only the X-state structure of $\rho_{PT}$ slightly reduced $I_{PT}$ for both signs of $\mu$ and yielded no consistent enhancement in $\Delta I_{PT}$.
	It also led to only minor improvements in $D$ and $F$.
	Instead, global parity leakage suppressed the coherence $w$ associated with the initial Bell state, and selecting the odd-parity sector partially restored it.
	This recovery drove most of the enhancement in $I_{PT}$ and matched the sign of the change in $\Delta I_{PT}$ at all six probe times.
	We achieved these improvements using only the existing two-qubit tomography circuits, without additional quantum resources or implementations.
	
	Our results suggest that the native all-to-all connectivity of trapped-ion quantum processors, combined with circuit optimization, can be particularly beneficial for implementing SYK models with fewer quantum gates.
	Furthermore, error mitigation techniques, including symmetry-based approaches, can facilitate the observation of the teleportation signal even in the presence of substantial two-qubit gate errors.
	The combination of these factors may therefore provide a promising route toward large-scale quantum simulations of holographic many-body systems.
	
	The present study has several limitations, which we leave for future work.
	First, due to the experimental cost, we restricted the hardware measurements to three probe times around the expected peak of $\Delta I_{PT}$ for each protocol.
	Consequently, the full time dependence of the teleportation signal remains experimentally unexplored on these processors.
	Second, the measured mutual information remained substantially below the noiseless predictions despite the application of S-QSE.
	This is partly because S-QSE cannot detect errors that preserve the global parity symmetry.
	Finally, although the trapped-ion implementation required fewer two-qubit gates, differences in native gate sets, gate fidelities, and circuit compilation limit a direct quantitative comparison of hardware performance between the two architectures.
	
	Looking forward, we could extend the measurements over a wider range of probe times to investigate the full dynamics of wormhole-like teleportation on trapped-ion quantum processors.
	Another important direction is to extend the TW protocol to larger $N$, which will require further reductions in circuit complexity and more effective error mitigation schemes.
	In this regard, the $d$-commuting SYK model~\cite{1k6k-xhmk,Gao:2026psn} may offer further algorithmic simplifications, while the parity-based error mitigation employed here remains applicable as long as the global parity symmetry is preserved.
	Finally, it would be interesting to apply S-QSE to experiments on neutral-atom quantum processors or to other black-hole-inspired quantum simulations.
	
	\section*{Acknowledgements}
	
	This work was supported by quantum computing cloud resources provided by the Korea Institute of Science and Technology Information (KISTI) through the National Research Foundation of Korea (NRF) grant funded by the Korea government (MSIT) (No. RS-2025-24534879). 
	This work was also supported by the National Research Foundation of Korea(NRF) grant funded by the Korea government(MSIT)(RS-2026-25477372, RS-2025-02311201, RS-2025-02307394, RS-2024-00445164), and by the Creation of the Quantum Information Science R\&D Ecosystem (Grant No. 2022M3H3A106307411, RS-2023-NR068116).
	This work was also supported by GIST research fund (Future leading Specialized Research Project, 2026) and the ANCHOR program through the Gwangju ANCHOR Center, funded by the Ministry of Education(MOE) and the Jeonnam-Gwangju Special Metropolitan City, Republic of Korea (2026-ANCHOR-05-001).
	
	\section*{Author contributions}
	
	M.B. and H.L. performed the analytic and numerical calculations, including quantum-computer simulations.
	M.B. took the lead in writing the manuscript, with contributions from H.L. and K.-Y.K.
	K.-Y.K. conceived and supervised the project, and should be identified as the corresponding author.
	All authors contributed to the analysis, interpretation, and discussion of the results.
	
	\section*{Competing interests}
	The authors declare no competing interests.
	
	\section*{Data availability}
	
	The data supporting the findings of this study are available from the corresponding author upon reasonable request.

	\bibliographystyle{jhep} % use this if jhep.bst is available locally
	\bibliography{ref}

	\onecolumngrid  % balances the two reference columns of the last main-text page
	\clearpage

	% ================= Supplementary Information =================

	\twocolumngrid

	\setcounter{section}{0}
	\setcounter{subsection}{0}
	\counterwithout{equation}{section}
	\setcounter{equation}{0}
	\setcounter{figure}{0}
	\setcounter{table}{0}
	\setcounter{footnote}{0}

	\renewcommand{\thesection}{S\arabic{section}}
	\renewcommand{\thesubsection}{S\arabic{section}.\arabic{subsection}}
	\makeatletter
	\renewcommand{\p@subsection}{}
	\makeatother
	\renewcommand{\theequation}{S\arabic{equation}}
	\renewcommand{\thefigure}{S\arabic{figure}}
	\renewcommand{\thetable}{S\arabic{table}}

	\renewcommand{\theHsection}{S\arabic{section}}
	\renewcommand{\theHsubsection}{S\arabic{section}.\arabic{subsection}}
	\renewcommand{\theHequation}{S\arabic{equation}}
	\renewcommand{\theHfigure}{S\arabic{figure}}
	\renewcommand{\theHtable}{S\arabic{table}}
	\renewcommand{\theHfootnote}{S\arabic{footnote}}

	\setcounter{page}{1}

	\providecommand{\SImaketitle}{\maketitle}

	\title{Supplementary information for ``Trapped-ion quantum simulation of the traversable wormhole protocol in a binary sparse SYK model with symmetry verification''}
	\SImaketitle

	\makeatletter
	\let\SI@stop\relax \let\SI@stopB\relax
	\def\SI@tocsec#1\SI@stop#2{\SI@tocsecB#1\SI@stopB{#2}}
	\def\SI@tocsecB\numberline#1#2\SI@stopB#3{\if\relax\detokenize{#1}\relax\else
		\par\noindent #1.\ #2\dotfill #3\par\vspace{3pt}\fi}
	\def\SI@tocsubsec#1\SI@stop#2{\SI@tocsubsecB#1\SI@stopB{#2}}
	\def\SI@tocsubsecB\numberline#1#2\SI@stopB#3{\if\relax\detokenize{#1}\relax\else
		\par\noindent\hspace*{1.5em}#1\ #2\dotfill #3\par\vspace{3pt}\fi}
	\newcommand{\SItableofcontents}{%
		\begin{center}\textbf{Contents}\end{center}%
		\begingroup
		\let\appendix\relax
		\hypersetup{linktoc=page}%
		\renewcommand*{\l@section}[2]{\SI@tocsec##1\SI@stop{##2}}%
		\renewcommand*{\l@subsection}[2]{\SI@tocsubsec##1\SI@stop{##2}}%
		\@starttoc{toc}%
		\endgroup}
	\makeatother

	\onecolumngrid
%	\twocolumngrid
	\vspace{-10pt}
	\ifdefined\SIorigaddtocontents \let\addtocontents\SIorigaddtocontents \fi
	\SItableofcontents
	\vspace{12pt}
	
	\onecolumngrid
%	\twocolumngrid

	\makeatletter
	\let\set@footnotewidth\set@footnotewidth@one
	\let\compose@footnotes\compose@footnotes@one
	\expandafter\let\csname combine@insert@1\endcsname\combine@insert@@ne
	\makeatother

	\section{\label{sec:S1}Details of the traversable-wormhole protocol}
	
	In this section, we describe the details of the traversable-wormhole (TW) protocol used in the hardware experiment.
	Specifically, we present the Jordan--Wigner (JW) transformation, SWAP gates, and Trotterization.
	
	\subsection{\label{sec:S1.1}Jordan--Wigner transformations}
	
	The JW transformation used in the hardware experiment is given by
	\begin{equation}
		\label{eqS1}
		\begin{aligned}
			\psi_{L}^{1} &= \frac{1}{\sqrt{2}}Z_{0}X_{1}, &\quad
			\psi_{L}^{2} &= \frac{1}{\sqrt{2}}Z_{0}Y_{1}, &\quad
			\psi_{L}^{i} &= \frac{1}{\sqrt{2}}Z_{0}\cdots Z_{j_{i}-1}X_{j_{i}},\\
			\psi_{R}^{1} &= \frac{1}{\sqrt{2}}X_{0}, &\quad
			\psi_{R}^{2} &= \frac{1}{\sqrt{2}}Y_{0}, &\quad
			\psi_{R}^{i} &= \frac{1}{\sqrt{2}}Z_{0}\cdots Z_{j_{i}-1}Y_{j_{i}},
		\end{aligned}
	\end{equation}
	where $j_{i}$ denotes the qubit index for $i = 3, \ldots, N$.
	Here, we label the qubits in the $LR$ register by $q_{0}, q_{1}, \ldots, q_{N - 1}$, and $X_{k}$, $Y_{k}$, and $Z_{k}$ denote the Pauli matrices acting on $q_{k}$.
	In this JW transformation, we have the freedom to choose $(j_{3}, \ldots, j_{N})$ from the permutations of $(2, \ldots, N-1)$.
	Among these, we choose
	\begin{equation}
		\label{eqS2}
		(j_{3}, j_{4}, j_{5}, j_{6}, j_{7}, j_{8})_{\rm SYM} = (2, 7, 6, 3, 5, 4),\qquad (j_{3}, j_{4}, j_{5}, j_{6}, j_{7}, j_{8})_{\rm FIX} = (3, 6, 4, 2, 7, 5)
	\end{equation}
	for the symmetric protocol (SYM) and the fixed-injection-time protocol (FIX), respectively.
	
	\subsection{\label{sec:S1.2}SWAP gates}
	
	To implement the message injection and readout in the TW protocol under \eqref{eqS1}, we express the two SWAP operators in terms of complex Dirac fermions~\cite{Gao2021_2}.
	For the message injection on $\mathcal{H}_{Q}\otimes\mathcal{H}_{L}$, we pair $\psi_{L}^{1}$ and $\psi_{L}^{2}$ into the Dirac modes $\psi_{L}^{\pm} = \frac{1}{\sqrt{2}}(\psi_{L}^{1} \mp i\psi_{L}^{2})$, which obey $\{\psi_{L}^{-}, \psi_{L}^{+}\} = 1$.
	In the qubit representation of \eqref{eqS1}, $\psi_{L}^{+}$ and $\psi_{L}^{-}$ raise and lower the state of $q_{1}$ in the $LR$ register, respectively, up to the factor $Z_{0}$ in the computational basis.
	The injection operator $\mathrm{SWAP}_{QL}$ therefore takes the form
	\begin{equation}
		\label{eqS3}
		\mathrm{SWAP}_{QL} = \outerproduct{0}{0}_{Q}\otimes\psi_{L}^{-}\psi_{L}^{+} + \outerproduct{0}{1}_{Q}\otimes\psi_{L}^{+}
		+ \outerproduct{1}{0}_{Q}\otimes\psi_{L}^{-} + \outerproduct{1}{1}_{Q}\otimes\psi_{L}^{+}\psi_{L}^{-}.
	\end{equation}
	Consequently, $\mathrm{SWAP}_{QL}$ exchanges the qubit on $Q$ and $q_{1}$, which encodes the left injection mode.
	
	For the readout, we similarly form $\psi_{R}^{\pm} = \frac{1}{\sqrt{2}}(\psi_{R}^{1} \mp i\psi_{R}^{2})$, which raise and lower the state of $q_{0}$.
	The readout operator $\mathrm{SWAP}_{RT}$ is then written as
	\begin{equation}
		\label{eqS4}
		\mathrm{SWAP}_{RT} = \psi_{R}^{-}\psi_{R}^{+}\otimes\outerproduct{0}{0}_{T} + \psi_{R}^{+}\otimes\outerproduct{0}{1}_{T}
		+ \psi_{R}^{-}\otimes\outerproduct{1}{0}_{T} + \psi_{R}^{+}\psi_{R}^{-}\otimes\outerproduct{1}{1}_{T}.
	\end{equation}
	Thus, $\mathrm{SWAP}_{RT}$ exchanges $q_{0}$ and the qubit on $T$.
	In our hardware circuits, however, we omit $\mathrm{SWAP}_{RT}$ and measure $q_{0}$ directly after $U_{R}(t_{1})$.
	This produces the identical $\rho_{PT}$ while reducing the circuit resources.
	
	\subsection{\label{sec:S1.3}Trotterization and term ordering}
	
	To implement the real-time evolution $U_{a}(t) = e^{-iH_{a}t}$ with
	\begin{equation}
		\label{eqS5}
		H_{a} = \sum_{m=1}^{K=10} h_{a}^{(m)}
	\end{equation}
	for $a = L, R$, we use the single-step first-order Lie--Trotterization for FIX,
	\begin{equation}
		\label{eqS6}
		U_{a}(t) \approx e^{-i h_{a}^{(10)} t}\cdots e^{-i h_{a}^{(1)} t},
	\end{equation}
	and the single-step second-order Suzuki--Trotterization for SYM,
	\begin{equation}
		\label{eqS7}
		U_{a}(t) \approx e^{-i h_{a}^{(1)} t/2}\cdots e^{-i h_{a}^{(10)} t/2}e^{-i h_{a}^{(10)} t/2}\cdots e^{-i h_{a}^{(1)} t/2}.
	\end{equation}
	Here, each $h_{a}^{(m)}$ denotes the $m$th interaction term in \eqref{eq14} of the main text, represented as a single Pauli string with its coupling coefficient under the JW transformations.
	In this convention, $h_{a}^{(1)}$ acts first on the state in the forward evolution.
	
	Because each $h_{a}^{(m)}$ maps to a Pauli string under the JW transformations, the order in which the exponentials are applied controls gate cancellations between adjacent terms during transpilation.
	For each protocol, we choose the ordering of $h_{a}^{(m)}$ together with the JW transformation to minimize the number of native two-qubit (ZZ) gates in the full circuit.
	For each protocol, we denote the Trotter term ordering by $(s_1,\ldots,s_{10})$ for our $N = 8$ bsSYK Hamiltonian, where $s_{m}=ijkl$ indicates that $\Psi_{a}^{ijkl} \equiv \psi_{a}^{i}\psi_{a}^{j}\psi_{a}^{k}\psi_{a}^{l}$ constitutes the $m$th term $h_{a}^{(m)}$ in \eqref{eqS6} and \eqref{eqS7}.
	We choose
	\begin{equation}
		\label{eqS8}
		\begin{aligned}
			(s_1,\ldots,s_{10})_{\rm SYM} &=(1567,1345,2467,1247,2357,1456,3568,1268,1378,2348),\\
			(s_1,\ldots,s_{10})_{\rm FIX} &=(1268,2467,1567,2348,3568,1378,1247,2357,1345,1456)
		\end{aligned}
	\end{equation}
	for our hardware experiment in SYM and FIX, respectively.
	Because SYM and FIX use different Trotterizations and JW transformations, the optimization yields distinct Trotter term orderings for the two protocols.
	In each protocol, the same Trotter term ordering is applied to both $H_{L}$ and $H_{R}$.
	For the backward time evolution $U_{L}(-t_{0})$, we flip the sign of $t_{0}$ while keeping the same Trotter term ordering as in the forward time evolution $U_{L}(t_{0})$.
	
	\section{\label{sec:S2}Variational preparation of TFD state}
	
	In this section, we describe the variational preparation of the thermofield double (TFD) state in Sec.~\ref{sec:4a} of the main text.
	We first present the target TFD state and the variational quantum algorithm (VQA) used to approximate it.
	We then verify that the optimized state lies in the odd-parity sector required for symmetry-based quantum subspace expansion (S-QSE)~\cite{PhysRevA.95.042308_2,PhysRevA.98.062339_2}.
	
	\subsection{\label{sec:S2.1}Details of the VQA}
	
	The target TFD state with a given SYK Hamiltonian at an inverse temperature $\beta$ is prepared from a normalized maximally entangled state $\ket{I}$ by imaginary-time evolution,
	\begin{equation}
		\label{eqS9}
		\ket{\mathrm{TFD}} = \dfrac{2^{N/2}}{\sqrt{Z_{\beta}}} \, e^{-\beta H_{\rm tot}/4}\ket{I},
	\end{equation}
	where $Z_{\beta} = \Tr e^{-\beta H_{L}} = \Tr e^{-\beta H_{R}}$ in the JW transformation used here. 
	The maximally entangled state $\ket{I}$ satisfies $(\psi_{L}^{j} + i\psi_{R}^{j})\ket{I} = 0 \, \forall j$ and is the ground state of $H_{\rm int}$.
	This is also equivalent to the infinite-temperature ($\beta=0$) limit of \eqref{eqS9}, and imaginary-time evolution under $H_{L} + H_{R}$ lowers the temperature to the target value.
	We use \eqref{eqS9} as the variational target state throughout this work.
	
	Because directly realizing the imaginary-time evolution on quantum hardware is difficult, we prepare an approximate TFD state via a VQA~\cite{Kandala2017_2,PhysRevLett.123.220502_2,PhysRevA.104.012427_2,Ashfaq:2026his_2}.
	Using \eqref{eqS9} at $\beta = 3$, we first compute the exact $\ket{\rm TFD}$ classically for the $N = 8$ bsSYK Hamiltonian in \eqref{eq14} of the main text.
	Our variational circuit is initialized with $\ket{I}$, which requires one ZZ gate.
	We then apply an ansatz $U_{\rm VQA}(\bm{\theta})$ built from alternating layers of single-qubit rotations $R_{z}(\theta_{z}^{ij})R_{x}(\theta_{x}^{ij})$ on the $i$th qubit in the $j$th layer and linear entangling layers of CNOT gates.
	This circuit prepares the parameterized state
	\begin{equation}
		\label{eqS10}
		\ket{\psi_{\rm VQA}(\bm{\theta})} = U_{\mathrm{VQA}}(\bm{\theta}) \ket{I},\qquad
		\bm{\theta} = \left\{ \theta_x^{ij},\theta_z^{ij} \mid i=1,\ldots,N, \; j=1,\ldots,d\right\}.
	\end{equation}
	With $d = 5$ and four entangling layers, the ansatz contains 80 variational parameters and 28 CNOT gates prior to transpilation.
	
	To determine $\bm{\theta}$, we maximize the fidelity with the exact target state in \eqref{eqS9},
	\begin{equation}
		\label{eqS11}
		F(\bm{\theta}) = \abs{\braket{\psi_{\rm VQA}(\bm{\theta})}{\mathrm{TFD}}}^{2},
	\end{equation}
	or equivalently minimize the infidelity $\mathcal{L}(\bm{\theta}) = 1 - F(\bm{\theta})$.
	Because SYM and FIX employ different JW transformations, we optimize $\bm{\theta}$ separately for each protocol.
	As summarized in Sec.~\ref{sec:4a} of the main text, the resulting $\ket{\psi_{\rm VQA}}$ attains $F_{\rm VQA} \simeq 0.941$ and 0.939 for SYM and FIX, respectively.
		
	\subsection{\label{sec:S2.2}VQA in S-QSE}
	
	We examine whether the variationally prepared TFD state has the same parity $\expval{\mathcal{P}_{LR}} = \expval{Z^{\otimes8}}$ as $\ket{\rm TFD}$.
	To see this, it is convenient to decompose the variational state as
	\begin{equation}
		\label{eqS12}
		\ket{\psi_{\rm VQA}(\bm{\theta})} = \ket{+;\bm{\theta}} + \ket{-;\bm{\theta}},
	\end{equation}
	where
	\begin{equation}
		\label{eqS13}
		\ket{\pm;\bm{\theta}} = \Pi_{\pm}^{LR}\ket{\psi_{\rm VQA}(\bm{\theta})},
		\qquad
		\Pi_{\pm}^{LR} = \frac{I\pm\mathcal{P}_{LR}}{2}.
	\end{equation}
	Because $\ket{\rm TFD}$ satisfies \eqref{eq17} of the main text, the fidelity reduces to
	\begin{equation}
		\label{eqS14}
		F(\bm{\theta}) = \abs{\langle{\rm TFD}|\Pi_{-}^{LR}|\psi_{\rm VQA}(\bm{\theta})\rangle}^{2}.
	\end{equation}
	A high fidelity therefore requires a large weight in the odd-parity sector, so the optimization naturally drives
	\begin{equation}
		\label{eqS15}
		\ket{\psi_{\rm VQA}(\bm{\theta})} \simeq \ket{-;\bm{\theta}}.
	\end{equation}
	
	To verify this numerically, we restrict the analysis in this section to FIX.
	For SYM, the variational parameters are optimized in a similar manner, and the optimized state also gives $\expval{\mathcal{P}_{LR}} = -1$ within numerical precision.
	We perform the optimization with the L-BFGS-B algorithm using the exact gradient of $\mathcal{L}(\bm{\theta})$ evaluated from the statevector.
	We combine random initializations with basin hopping.
	We first optimize from 1{,}000 random initial parameters, each drawn uniformly from $[-a, a]$ with $a \in \{0.1, 0.5, 1.5, \pi\}$.
	In each subsequent round, we perturb the optimized parameters of the best solutions in the previous round by Gaussian noise with the standard deviations $0.05$, $0.2$, and $0.5$, and optimize them again.
	In the second round, the solutions from an additional 1{,}000 random initializations are also included.
	We repeat this procedure until the best fidelity improves by less than $10^{-6}$, which occurs at the fourth round.
	
	\begin{figure*}[tb]
		\centering
		\includegraphics[width=\linewidth]{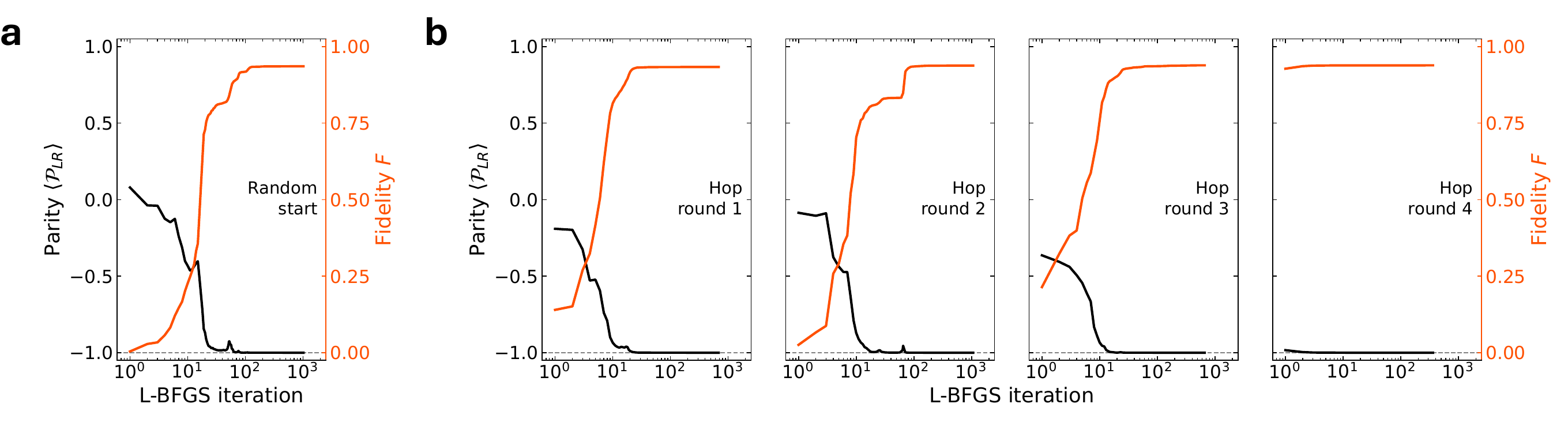}
		\caption{\label{figureS1}
			Parity $\expval{\mathcal{P}_{LR}}$ (black, left axis) and fidelity $F(\bm{\theta})$ (orange, right axis) of $\ket{\psi_{\rm VQA}(\bm{\theta})}$ in FIX as functions of the L-BFGS-B iteration along the sequence of optimizations that leads to the final variational parameters: \textbf{a} the optimization from a random initialization and \textbf{b} the subsequent four rounds of basin hopping.
			Each optimization in \textbf{b} starts from the parameters obtained in the previous one, perturbed by Gaussian noise.
			The dashed lines denote $\expval{\mathcal{P}_{LR}} = -1$.
		}
	\end{figure*}
	
	Figure~\ref{figureS1} shows the parity $\expval{\mathcal{P}_{LR}}$ of $\ket{\psi_{\rm VQA}(\bm{\theta})}$ during the optimizations that lead to the final $\bm{\theta}$ used in the hardware experiment for FIX.
	In Fig.~\ref{figureS1}a and the first three rounds in Fig.~\ref{figureS1}b, the optimization starts from a state with $\expval{\mathcal{P}_{LR}}$ far from $-1$ and reaches $\abs{\expval{\mathcal{P}_{LR}} + 1} < 10^{-2}$ within the first $10^{2}$ iterations.
	Also, $F(\bm{\theta})$ increases during similar stages.
	The state at the end of Fig.~\ref{figureS1}b is $\ket{\psi_{\rm VQA}}$ used in the hardware experiment for FIX, which gives $\expval{\mathcal{P}_{LR}} = -1$ within numerical precision.
	Therefore, the VQA drives the variational TFD state into the odd-parity sector as the fidelity converges, consistent with the parity of the exact TFD state.
	
	\section{\label{sec:S3}Noisy simulation}
	
	In this section, we present two noisy simulations of the TW protocol for comparison with the hardware experiments in Sec.~\ref{sec:4} of the main text.
	We first examine the cloud-based noisy simulator provided by IonQ, and then construct a noise model fitted to the hardware results on \texttt{forte-enterprise-1}.
	
	\subsection{\label{sec:S3.1}IonQ noisy simulator}
	
	\begin{figure*}[tb]
		\centering
		\includegraphics[width=\linewidth]{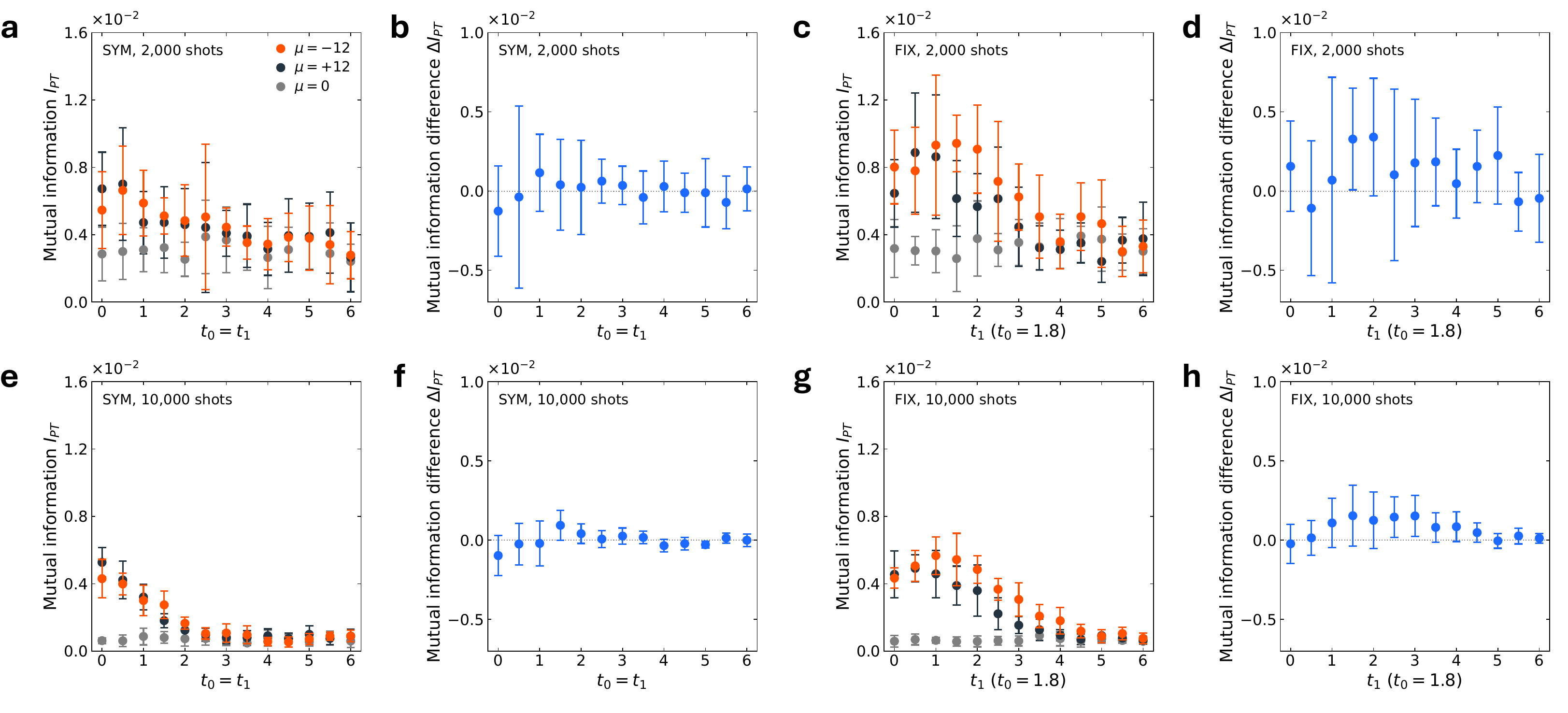}
		\caption{\label{figureS2}
			Mutual information for the symmetric (SYM) and fixed-injection-time (FIX) protocols from the IonQ noisy simulator with the \texttt{forte-enterprise-1} noise model.
			\textbf{a},\textbf{c} Mutual information $I_{PT}$ in SYM and FIX, respectively, for $\mu = -12$ (orange), $\mu = +12$ (navy), and $\mu = 0$ (gray).
			\textbf{b},\textbf{d} Mutual information difference $\Delta I_{PT}$ in SYM and FIX, respectively.
			The results in \textbf{a}--\textbf{d} use 2{,}000 shots per tomography circuit.
			\textbf{e}--\textbf{h} Same as \textbf{a}--\textbf{d}, respectively, but with 10{,}000 shots per tomography circuit.
			The points and error bars denote the mean and standard deviation over ten repetitions.
		}
	\end{figure*}
	
	We execute the IonQ noisy simulator provided by the IonQ cloud service with the \texttt{forte-enterprise-1} noise model, using the same native circuits as the hardware experiment.
	We take 2{,}000 shots per tomography circuit, as in the hardware experiment, with ten independent repetitions for each $\mu = \pm 12, 0$.
	To separate shot noise from the noise of the simulator, we also run the same circuits with 10{,}000 shots.
	The probe times are taken as $t_{1} \in [0.0, \, 6.0]$ with the time interval 0.5.
	
	The results with 2{,}000 and 10{,}000 shots are shown in Figs.~\ref{figureS2}a--d and \ref{figureS2}e--h, respectively.
	Increasing the number of shots to 10{,}000 reduces the standard deviations and lowers $I_{PT}$ at $\mu = 0$ closer to zero, as expected from reduced shot noise.
	Even with 10{,}000 shots, however, $\Delta I_{PT}$ in SYM remains close to zero over all probe times, and the largest $\Delta I_{PT}$ in FIX remains comparable to the standard deviation.
	At the six probe times measured on the hardware, $I_{PT}$ for $\mu = -12$ from the IonQ noisy simulator with 2{,}000 shots is about 5--6 times smaller than the raw hardware results presented in Fig.~\ref{figure3} of the main text.
	Compared with the hardware results after S-QSE in Fig.~\ref{figure4} of the main text, it is about 7--10 times smaller, and this gap widens further with 10{,}000 shots as shot noise decreases.
	These results confirm that the strong suppression of $I_{PT}$ and $\Delta I_{PT}$ in the IonQ noisy simulator is not due to limited shots, and that it yields a much smaller signal than the hardware experiments with debiasing error mitigation~\cite{Maksymov:2023ukh_2}.
	
	\subsection{\label{sec:S3.2}Noise model}
	
	We construct a noise model of \texttt{forte-enterprise-1} in Sec.~\ref{sec:4} of the main text.
	In this model, a depolarizing channel is applied after every native gate.
	In addition, since the native gates are executed sequentially, all ten qubits undergo the energy relaxation and dephasing during each gate.
	Consider a native gate $G$ acting on $n$ qubits, with $n = 1$ for the GPi and GPi2 gates and $n = 2$ for the ZZ gate.
	Under this gate, the ten-qubit density matrix $\rho$ evolves as
	\begin{equation}
		\label{eqS16}
		\rho \mapsto \bigotimes_{j=1}^{10}\mathcal{R}^{(j)}_{\tau_{n}}\left(\mathcal{D}_{n}\left(G\rho G^{\dagger}\right)\right),
	\end{equation}
	where $\mathcal{D}_{n}$ is the depolarizing channel on the $n$ qubits of the gate, $\mathcal{R}^{(j)}_{\tau_{n}}$ is the energy-relaxation and dephasing channel on the $j$th qubit, and $\tau_{n}$ is the duration of the gate.
	The depolarizing channel is given by
	\begin{equation}
		\label{eqS17}
		\mathcal{D}_{n}(\rho) = (1-\lambda_{n})\rho + \lambda_{n}\frac{I}{2^{n}}\otimes\Tr_{n}\rho,
	\end{equation}
	where $\lambda_{n}$ is the depolarizing parameter and $\Tr_{n}$ denotes the partial trace over the $n$ qubits.
	The channel $\mathcal{R}^{(j)}_{\tau_{n}}$ describes the energy relaxation and dephasing of the $j$th qubit during the gate, and it acts on the density matrix of the $j$th qubit as
	\begin{equation}
		\label{eqS18}
		\mathcal{R}^{(j)}_{\tau_{n}}
		\begin{pmatrix}
			\rho_{00} & \rho_{01}\\
			\rho_{10} & \rho_{11}
		\end{pmatrix}
		=
		\begin{pmatrix}
			\rho_{00} + (1-\eta_{1})\rho_{11} & \eta_{2}\rho_{01}\\
			\eta_{2}\rho_{10} & \eta_{1}\rho_{11}
		\end{pmatrix},
	\end{equation}
	where $\eta_{i} = e^{-\tau_{n}/T_{i}}$ for $i = 1, 2$ with the energy-relaxation time $T_{1}$ and the dephasing time $T_{2}$.
	
	The parameter $\lambda_{n}$ is determined by the gate error $\varepsilon_{n}$, which we take as the entanglement infidelity of the noisy gate.
	Here, $\varepsilon_{1}$ and $\varepsilon_{2}$ represent the single- and two-qubit gate errors, respectively.
	Since $\varepsilon_{n}$ already contains the relaxation and dephasing of the $n$ qubits during the gate, we choose $\lambda_{n}$ such that $\mathcal{D}_{n}$ followed by $\mathcal{R}^{(j)}_{\tau_{n}}$ on these qubits gives the total error $\varepsilon_{n}$.
	This leads to
	\begin{equation}
		\label{eqS19}
		\lambda_{n} = \frac{F_{n}-(1-\varepsilon_{n})}{F_{n}-4^{-n}},\qquad
		F_{n} = \left(\frac{1+2\eta_{2}+\eta_{1}}{4}\right)^{n},
	\end{equation}
	where $F_{n}$ is the entanglement fidelity of the relaxation and dephasing on the $n$ qubits.

	The values of $\varepsilon_{1}$, $T_{1}$, $T_{2}$, and $\tau_{n}$ are taken from the calibration data in Table~\ref{tableS1} in Sec.~\ref{sec:S4}.
	On the other hand, $\varepsilon_{2}$ is fitted to the hardware results on \texttt{forte-enterprise-1} for SYM and FIX separately.
	This is achieved by minimizing
	\begin{equation}
		\label{eqS20}
		\chi^{2}(\varepsilon_{2}) = \sum_{r}\sum_{O}\frac{N_{O}(\expval{O}_{{\rm n}, r}-\expval{O}_{r})^{2}}{1-\expval{O}_{{\rm n}, r}^{2}},
	\end{equation}
	where $\expval{O}_{{\rm n}, r}$ and $\expval{O}_{r}$ are the expectation values of the observable $O$ in the noise model and in the hardware experiment for the $r$th data set, respectively.
	Here, $N_{O}$ is the number of shots used to estimate $\expval{O}_{r}$, and each data set corresponds to a given $t_{1}$, $\mu$, and repetition.
	The data sets are taken for $\mu = \pm 12$ with three repetitions at the probe times $t_{0} = t_{1} = 1.5, 2.0, 2.5$ in SYM and $t_{1} = 2.0, 3.0$ in FIX, and for $\mu = 0$ with a single repetition at $t_{0} = t_{1} = 2.0$ in SYM, which gives 19 and 12 data sets for SYM and FIX, respectively.
	We choose three types of observables for $O$ in \eqref{eqS20}: $M_{\alpha\beta}$ with $\alpha, \beta \in \{X, Y, Z\}$, $Z_{\rm rest} = \prod_{i\neq P,T}Z_{i}$, and $M_{\alpha\beta}\otimes Z_{\rm rest}$.
	The fit gives $\varepsilon_{2} = (8.9 \pm 0.1)\times 10^{-3}$ and $(8.7 \pm 0.2)\times 10^{-3}$ for SYM and FIX, respectively.
	Both values agree within their uncertainties despite the different circuits of SYM and FIX.
	They also lie within the range of the calibrated two-qubit gate errors of \texttt{forte-enterprise-1} in Table~\ref{tableS1}.
	Since the state-preparation-and-measurement (SPAM) error and the debiasing error mitigation are not included in the model explicitly, the fitted $\varepsilon_{2}$ effectively includes their effects.
	From the resulting outcome probabilities, we sample 2{,}000 shots per tomography circuit, as in the hardware experiment, with ten repetitions.
	
	The hardware results and the noise model are shown in Figs.~\ref{figure3} and \ref{figure4} of the main text.
	At the measured probe times, the noise model agrees well with the raw $I_{PT}$ and $\Delta I_{PT}$ from the hardware.
	It also captures their overall behavior after S-QSE.
	In the noise model, the sign asymmetry of $I_{PT}$ is retained, such that $\Delta I_{PT}$ is positive at all the probe times of the hardware experiment in both SYM and FIX.
	When evaluated directly from the noisy density matrix, $\Delta I_{PT}$ in the noise model is largest at $t_{0} = t_{1} = 2.0$ and $t_{1} = 2.5$ in SYM and FIX, respectively, as in the exact dynamics.
	Within each protocol, the circuit structure and the number of native gates do not change with $t_{1}$.
	We therefore expect the hardware results at other probe times to closely follow the behavior of the noise model.
	
	\section{\label{sec:S4}Calibration data}
	
	\begin{table*}[tb]
		\centering
		\renewcommand{\arraystretch}{1.0}
		\setlength{\tabcolsep}{5.6pt}
		\begin{tabular*}{\linewidth}{@{\extracolsep{\fill}} c c | c c | c c c | c c c c}
			\hline\hline
			& & \multicolumn{2}{c|}{Coherence (s)}
			& \multicolumn{3}{c|}{Error}
			& \multicolumn{4}{c}{Duration ($\mu$s)} \\
			Protocol & Device
			& \makebox[2.6em]{$T_{1}$} & \makebox[2.6em]{$T_{2}$}
			& $1q$ ($10^{-4}$) & $2q$ ($10^{-3}$) & SPAM ($10^{-3}$)
			& $1q$ & $2q$ & Readout & Reset \\
			\hline
			\multirow{2}{*}{SYM} & \multirow{2}{*}{\texttt{forte-enterprise-1}} & \multirow{2}{*}{188} & \multirow{2}{*}{0.95} & $2.0 \pm 0.0$ & $10.5 \pm 2.3$ & $4.0 \pm 0.2$ & \multirow{2}{*}{63} & \multirow{2}{*}{650} & \multirow{2}{*}{250} & \multirow{2}{*}{150} \\
			& & & & $2.0 \pm 0.0$ & $15.0 \pm 4.7$ & $4.0 \pm 0.2$ & & & & \\
			\hline
			\multirow{2}{*}{FIX} & \multirow{2}{*}{\texttt{forte-enterprise-1}} & \multirow{2}{*}{188} & \multirow{2}{*}{0.95} & $2.0 \pm 0.0$ & $7.5 \pm 1.4$ & $3.9 \pm 0.0$ & \multirow{2}{*}{63} & \multirow{2}{*}{650} & \multirow{2}{*}{250} & \multirow{2}{*}{150} \\
			& & & & $2.0 \pm 0.0$ & $11.5 \pm 0.3$ & $3.9 \pm 0.0$ & & & & \\
			\hline
			\multirow{2}{*}{FIX} & \multirow{2}{*}{\texttt{forte-1}} & \multirow{2}{*}{100} & \multirow{2}{*}{1} & $1.3 \pm 0.6$ & $4.9 \pm 0.4$ & $5.5 \pm 3.1$ & \multirow{2}{*}{130} & \multirow{2}{*}{970} & \multirow{2}{*}{150} & \multirow{2}{*}{50} \\
			& & & & $1.0 \pm 0.0$ & $8.4 \pm 2.6$ & $7.5 \pm 6.3$ & & & & \\
			\hline\hline
		\end{tabular*}
		\caption{\label{tableS1}
			Calibration data of the IonQ trapped-ion quantum processors \texttt{forte-enterprise-1} and \texttt{forte-1} for the hardware experiments in SYM and FIX.
			We show the device-averaged energy-relaxation time $T_{1}$ and dephasing time $T_{2}$, the single-qubit ($1q$), two-qubit ZZ gate ($2q$), and state-preparation-and-measurement (SPAM) errors, and the native gate, readout, and reset durations.
			Each error is $1-F$ for the reported median (upper) and mean (lower) fidelities $F$, averaged over the calibrations during the experiment, and the uncertainties denote the standard deviations.
		}
	\end{table*}
	
	In Table~\ref{tableS1}, we list the calibration data of \texttt{forte-enterprise-1} and \texttt{forte-1} for the hardware experiments in the TW protocol.
	In particular, the calibrated two-qubit gate error is higher during the runs in SYM than in FIX.
	
	In SYM, the QPU time on \texttt{forte-enterprise-1} is approximately $6.0$~min per tomography circuit, so a single probe time with the two signs of $\mu$ (18 circuits) takes approximately 1~h 49~min, and the three repetitions take approximately 5~h 26~min in total.
	In FIX, the corresponding times are approximately $6.2$~min, 1~h 52~min, and 5~h 36~min on \texttt{forte-1}, and $4.9$~min, 1~h 28~min, and 4~h 23~min on \texttt{forte-enterprise-1}.
	
	\section{\label{sec:S5}Measured data}
	
	In this section, we present additional analyses of the hardware data in Secs.~\ref{sec:4} and \ref{sec:5} of the main text.
	We first evaluate the statistical significance of $\Delta I_{PT}$ across the three runs using a Student's $t$-test.
	We then combine the measurement counts of the three runs via shot pooling and also compute the mutual information with the second R\'enyi entropy.
	
	\subsection{\label{sec:S5.1}Statistical significance}
	
	Here we assess whether the positive $\Delta I_{PT}$ measured across the $N_{\rm run} = 3$ hardware runs at each probe time in SYM and FIX is statistically distinguishable from zero.
	Because both signs of $\mu$ are collected together in each repetition, we pair them within the same run to form one sample of $\Delta I_{PT}$ per run.
	
	\begin{figure*}[t]
		\centering
		\includegraphics[width=\linewidth]{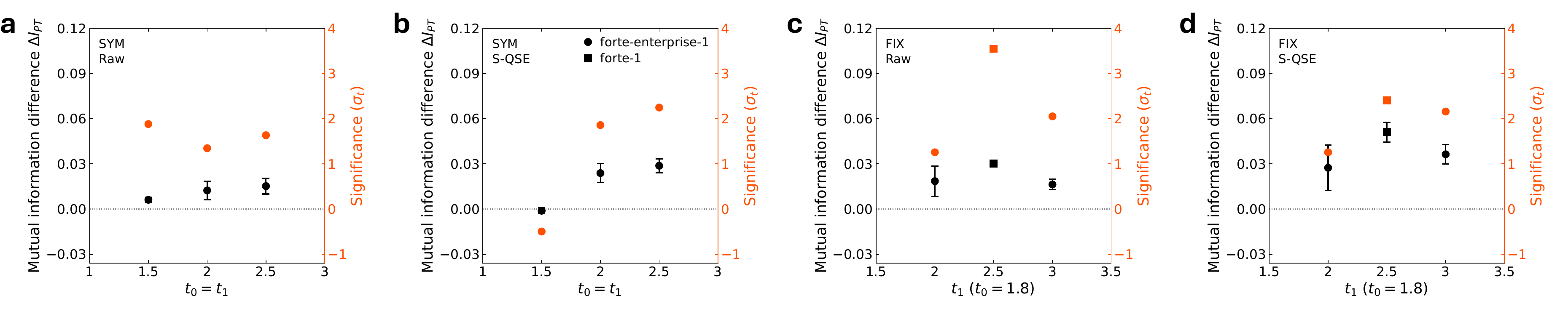}
		\caption{\label{figureS3}
			Statistical significance of the mutual-information difference $\Delta I_{PT}$ from the hardware experiments for the symmetric (SYM) and fixed-injection-time (FIX) protocols.
			\textbf{a},\textbf{b} SYM with the raw and S-QSE-mitigated data, respectively.
			\textbf{c},\textbf{d} FIX ($t_{0} = 1.8$) with the raw and S-QSE-mitigated data, respectively.
			We illustrate the mean and standard error of $\Delta I_{PT}$ over three runs (black, left axis), and the significance of the Student's $t$-test in units of $\sigma_{t}$ (orange, right axis).
			The circles and squares denote the results from \texttt{forte-enterprise-1} and \texttt{forte-1}, respectively.
		}
	\end{figure*}
	
	First, we compare the sample mean $\overline{\Delta I_{PT}}$ of $\Delta I_{PT}$ at each probe time against its standard deviation (SD) $\sigma$ across the three runs.
	As shown in Fig.~\ref{figure3} of the main text, the asymmetry at several probe times is larger than the variation among the runs.
	This also holds for the results after S-QSE on the odd-parity sector in Fig.~\ref{figure4} of the main text.
	
	Following Refs.~\cite{Byun:2026ewk_2,Jafferis2022_2}, we next apply a Student's $t$-test to evaluate how meaningfully $\overline{\Delta I_{PT}}$ departs from zero.
	For reference, the measurement at $\mu = 0$, where the ideal $I_{PT}$ vanishes, stays at the $10^{-3}$ level in both protocols, well below the values measured for $\mu = \pm 12$.
	Assuming that the values of $\Delta I_{PT}$ across repetitions are approximately Gaussian, we compute the $t$-statistic at each probe time, such that
	\begin{equation}
		\label{eqS21}
		t = \frac{\overline{\Delta I_{PT}}}{\sigma/\sqrt{N_{\rm run}}},
	\end{equation}
	where $\sigma/\sqrt{N_{\rm run}}$ denotes the standard error of the mean, with $\nu = N_{\rm run} - 1 = 2$ degrees of freedom.
	To relate this statistic to standard Gaussian significance levels, we match the two-sided tail probability of the standard normal distribution at $k$ standard deviations,
	\begin{equation}
		\label{eqS22}
		\alpha_{k} = 2\left[1 - \Phi(k)\right],
	\end{equation}
	to the corresponding critical value of the Student's $t$-distribution with $\nu$ degrees of freedom,
	\begin{equation}
		\label{eqS23}
		c_{k} = F_{t_{\nu}}^{-1}(1 - \alpha_{k}/2).
	\end{equation}
	Here $\Phi(x)$ and $F_{t_{\nu}}(x)$ are the cumulative distribution functions of the standard normal distribution and the Student's $t$-distribution with $\nu$ degrees of freedom, respectively.
	With $\nu = 2$, this mapping yields $c_{1} = 1.321$, $c_{2} = 4.527$, $c_{3} = 19.207$, and $c_{4} = 125.641$.
	
	In Fig.~\ref{figureS3}, we show $\overline{\Delta I_{PT}}$ with its standard error, together with the significance determined by the threshold $c_{k}\sigma/\sqrt{N_{\rm run}}$, denoted by $k\sigma_{t}$.
	Thus, exceeding $k\sigma_{t}$ means that $\overline{\Delta I_{PT}}$ passes the Student's $t$-test at the significance level $\alpha_{k}$.
	As shown in Fig.~\ref{figureS3}a, $\overline{\Delta I_{PT}}$ for the raw data in SYM exceeds $1\sigma_{t}$ at all probe times.
	As shown in Fig.~\ref{figureS3}b, S-QSE increases the significance at $t_{0} = t_{1} = 2.0$ and $2.5$, so that $\overline{\Delta I_{PT}}$ exceeds $2\sigma_{t}$ at $t_{0} = t_{1} = 2.5$, where $\overline{\Delta I_{PT}}$ is largest.
	At $t_{0} = t_{1} = 1.5$, $\overline{\Delta I_{PT}}$ after S-QSE is close to zero, so the significance is also small.
	As shown in Figs.~\ref{figureS3}c and d, $\overline{\Delta I_{PT}}$ in FIX exceeds $3\sigma_{t}$ and $2\sigma_{t}$ for the raw and S-QSE-mitigated data, respectively, at $t_{1} = 2.5$, where $\overline{\Delta I_{PT}}$ is largest.
	It also exceeds $2\sigma_{t}$ at $t_{1} = 3.0$ for both the raw and S-QSE-mitigated data.
	These results demonstrate that the chosen $N = 8$ bsSYK Hamiltonian exhibits a statistically significant nonzero $\Delta I_{PT}$ at multiple probe times in the trapped-ion hardware experiment.
	
	We now consider the significance expected with a larger number of runs.
	As discussed in Sec.~\ref{sec:S3}, the noise model agrees well with the hardware results at the measured probe times.
	We therefore apply the same Student's $t$-test to the noise model with $N_{\rm run} = 10$, as in the previous superconducting experiment~\cite{Byun:2026ewk_2}.
	With $\nu = 9$, the critical values become $c_{1} = 1.059$, $c_{2} = 2.320$, $c_{3} = 4.094$, and $c_{4} = 6.999$, which are smaller than those for $\nu = 2$.
	The standard error $\sigma/\sqrt{N_{\rm run}}$ also decreases as $N_{\rm run}$ increases.
	Thus, for the same $\overline{\Delta I_{PT}}$ and $\sigma$, the significance increases with the number of runs.
	
	\begin{figure*}[t]
		\centering
		\includegraphics[width=\linewidth]{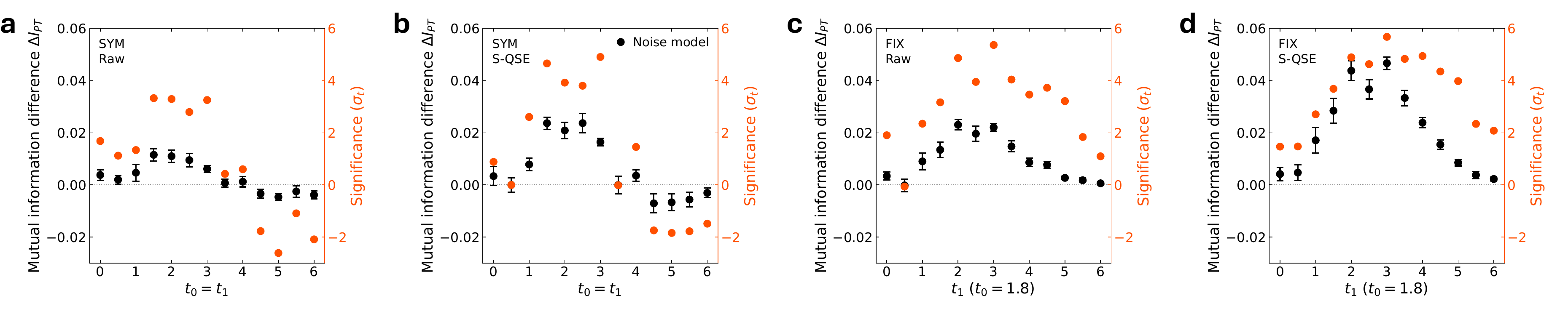}
		\caption{\label{figureS4}
			Statistical significance of the mutual-information difference $\Delta I_{PT}$ from the noise model for the symmetric (SYM) and fixed-injection-time (FIX) protocols.
			\textbf{a},\textbf{b} SYM with the raw and S-QSE-mitigated data, respectively.
			\textbf{c},\textbf{d} FIX ($t_{0} = 1.8$) with the raw and S-QSE-mitigated data, respectively.
			We illustrate the mean and standard error of $\Delta I_{PT}$ over ten repetitions (black, left axis), and the significance of the Student's $t$-test in units of $\sigma_{t}$ (orange, right axis).
		}
	\end{figure*}
	
	In Fig.~\ref{figureS4}, we show $\overline{\Delta I_{PT}}$ of the noise model with its standard error, together with the significance.
	As shown in Figs.~\ref{figureS4}a and c, $\overline{\Delta I_{PT}}$ for the raw data exceeds $2\sigma_{t}$ at all the probe times of the hardware experiment in both SYM and FIX.
	As shown in Figs.~\ref{figureS4}b and d, S-QSE further increases the significance, so that $\overline{\Delta I_{PT}}$ exceeds $3\sigma_{t}$ at all these probe times.
	For both the raw and S-QSE-mitigated data, the significance at these probe times is larger than that of the hardware results with three runs in Fig.~\ref{figureS3}.
	Therefore, we expect that the significance of the hardware results increases substantially with ten runs, and that S-QSE increases it further.
	
	\subsection{\label{sec:S5.2}Shot pooling}
	
	We also evaluate $\Delta I_{PT}$ with shot pooling, in which the measurement outcomes of the three independent runs are combined before the tomography.
	In the analysis above, $I_{PT}$ is obtained from 2{,}000 shots per tomography circuit in each run and then averaged over the runs.
	However, the shot noise yields small spurious correlations between $P$ and $T$ in the reconstructed $\rho_{PT}$, which increase $I_{PT}$ on average.
	To reduce this effect, we add the measurement counts of the three runs for each $t_{1}$, each sign of $\mu$, and each $M_{\alpha\beta}$ in \eqref{eq15} of the main text.
	We then reconstruct a single $\rho_{PT}$ from the resulting 6{,}000 shots per tomography circuit and evaluate $I_{PT}$ and $\Delta I_{PT}$.
	The S-QSE is applied to the same pooled counts, and three of the ten repetitions of the noise model in Sec.~\ref{sec:S3} are pooled in the same manner, which gives the same number of shots as in the hardware experiment.
	
	\begin{figure*}[tb]
		\centering
		\includegraphics[width=\linewidth]{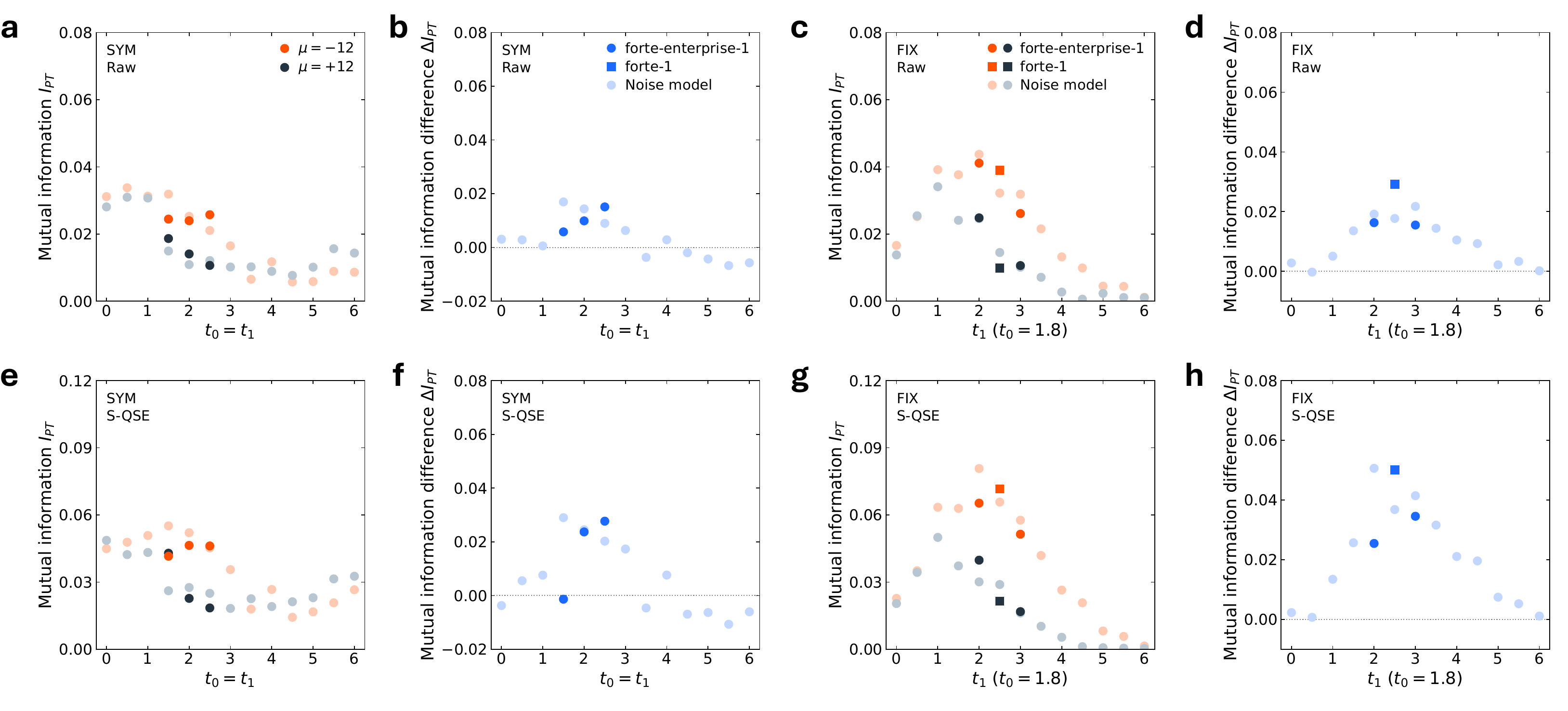}
		\caption{\label{figureS5}
			Mutual information for the symmetric (SYM) and fixed-injection-time (FIX) protocols from the hardware experiments and the noise model, where the measurement outcomes of three repetitions are pooled.
			\textbf{a},\textbf{c} Mutual information $I_{PT}$ of the raw data in SYM and FIX, respectively, for $\mu = -12, +12$ (orange, navy) from the IonQ backends \texttt{forte-enterprise-1} (circles) and \texttt{forte-1} (squares), and from the noise model (light circles).
			\textbf{b},\textbf{d} Mutual information difference $\Delta I_{PT}$ of the raw data in SYM and FIX, respectively, from the QPUs (blue) and the noise model (light blue).
			\textbf{e}--\textbf{h} The same as in \textbf{a}--\textbf{d} for the S-QSE-mitigated data.
			Each point is obtained from 6{,}000 shots per tomography circuit.
		}
	\end{figure*}
	
	Figure~\ref{figureS5} shows the pooled results.
	For both signs of $\mu$, the pooled $I_{PT}$ is slightly smaller than the average over the three runs in Figs.~\ref{figure3} and \ref{figure4} of the main text, as expected from the reduced shot noise.
	In contrast, since the effect of the shot noise is nearly the same for the two signs of $\mu$, it largely cancels in $\Delta I_{PT}$, which remains close to the average over the runs.
	As shown in Figs.~\ref{figureS5}b and d, the pooled $\Delta I_{PT}$ of the raw data is positive at all the measured probe times in both SYM and FIX.
	As shown in Figs.~\ref{figureS5}f and h, S-QSE further increases $\Delta I_{PT}$ except at $t_{0} = t_{1} = 1.5$ in SYM, where $\Delta I_{PT}$ is close to zero.
	Therefore, the sign asymmetry of $I_{PT}$ is still retained when the three runs are combined into a single data set with a larger number of shots.
	This further supports the teleportation signal obtained from the average over the independent runs with fewer shots.
	
	\subsection{\label{sec:S5.3}Second R\'enyi entropy}
	
	We present the mutual information evaluated with the second R\'enyi entropy $S^{(2)}(\rho) = -\ln\Tr\rho^{2}$.
	We denote the corresponding mutual information and mutual-information difference by $I^{(2)}_{PT}$ and $\Delta I^{(2)}_{PT}$.
	Both quantities are evaluated from the same reconstructed states of the hardware experiments and the noise model as in Figs.~\ref{figure3} and \ref{figure4} of the main text.
	
	\begin{figure*}[tb]
		\centering
		\includegraphics[width=\linewidth]{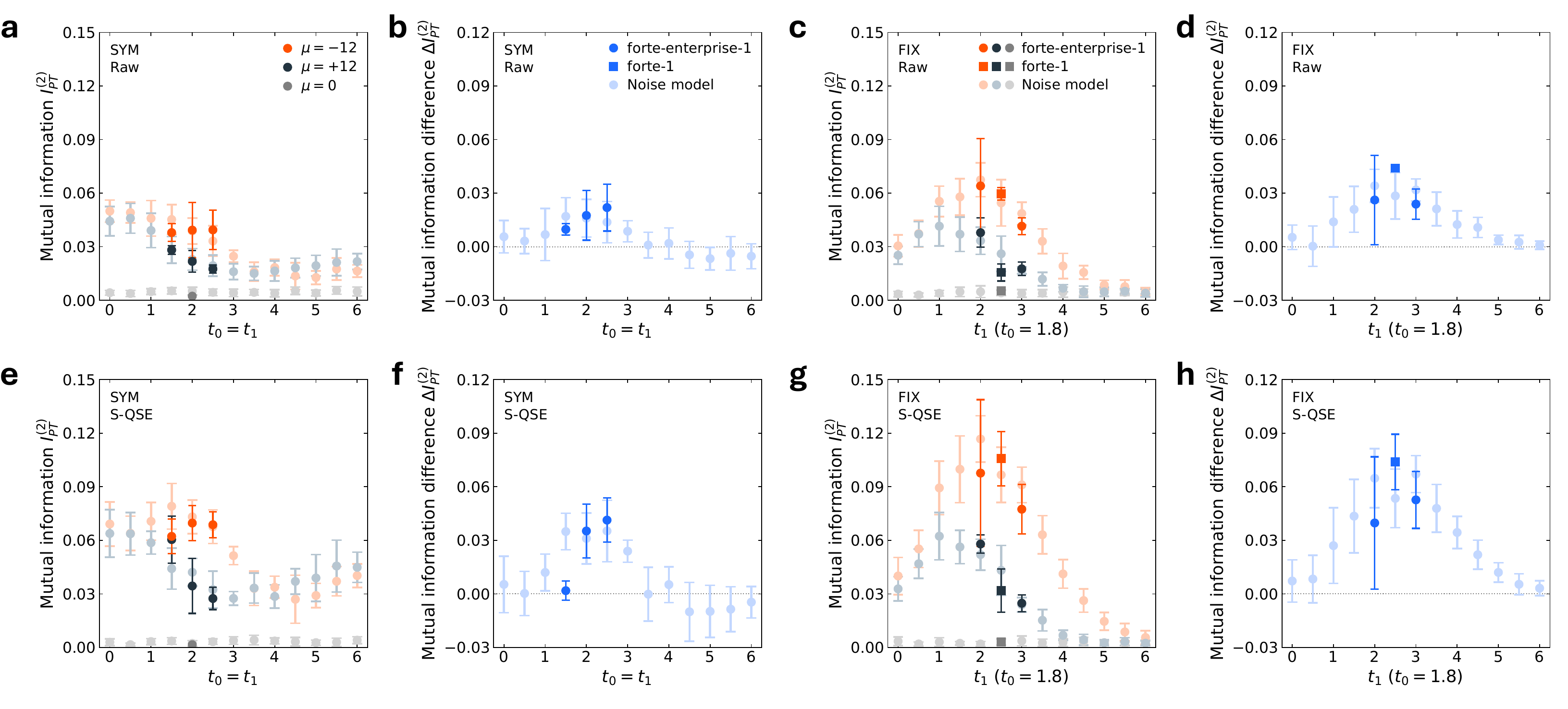}
		\caption{\label{figureS6}
			Mutual information with the second R\'enyi entropy for the symmetric (SYM) and fixed-injection-time (FIX) protocols from the hardware experiments and the noise model, with the same data as in Figs.~\ref{figure3} and \ref{figure4} of the main text.
			\textbf{a},\textbf{c} Mutual information $I^{(2)}_{PT}$ in SYM and FIX, respectively, for $\mu = -12, +12, 0$ (orange, navy, gray) from the IonQ backends \texttt{forte-enterprise-1} (circles) and \texttt{forte-1} (squares), and from the noise model (light circles).
			\textbf{b},\textbf{d} Mutual information difference $\Delta I^{(2)}_{PT}$ in SYM and FIX, respectively, from the QPUs (blue) and the noise model (light blue).
			\textbf{e}--\textbf{h} The same as in \textbf{a}--\textbf{d} for the S-QSE-mitigated data.
			The points and error bars denote the mean and standard deviation over the repetitions: three for the hardware experiments and ten for the noise model.
			The hardware result at $\mu = 0$ uses a single repetition.
		}
	\end{figure*}
	
	As shown in Figs.~\ref{figureS6}a--d, $I^{(2)}_{PT}$ shows the same sign asymmetry in both SYM and FIX, with $\Delta I^{(2)}_{PT} > 0$ at all measured probe times.
	The same behavior holds after S-QSE, which enhances $\Delta I^{(2)}_{PT}$ at most probe times, as shown in Figs.~\ref{figureS6}e--h.
	Therefore, the results with the second R\'enyi entropy are consistent with those with the von Neumann entropy in the main text.
	
	\section{\label{sec:S6}S-QSE with the tomography data}
	
	Here, we provide details of the S-QSE procedure and its validation for Secs.~\ref{sec:5b} and \ref{sec:5c} of the main text.
	We first derive the matrix representation of S-QSE from the tomography data and verify it against post-selection in each rotated basis.
	We then examine the odd-parity fraction across coupling signs and evaluate the bias from shot noise using a nonparametric bootstrap.
	Finally, we use the Hilbert--Schmidt projection to examine whether S-QSE recovers the signal predicted by $\rho_{PT}^{(0)}$.
	
	\subsection{\label{sec:S6.1}Matrix representation and verification}
	
	Here, we describe how S-QSE in Sec.~\ref{sec:5b} of the main text can also be implemented directly in matrix form from the tomography data and how the implementation is verified.
	In each tomography setting, only $P$ and $T$ are rotated before the final measurement, while the other eight qubits are measured in the $Z$ basis.
	Thus, each setting of our hardware circuits directly gives $\expval{M_{\alpha\beta}\otimes Z_{\rm rest}}$.
	In this way, we construct the matrix
	\begin{equation}
		\label{eqS24}
		M = \Tr_{\rm rest}\left[Z_{\rm rest}\,\rho\right] = \dfrac{1}{4}\sum_{\mu,\nu}\expval{M_{\mu\nu}\otimes Z_{\rm rest}}M_{\mu\nu},
	\end{equation}
	where $\rho$ is the ten-qubit state, and the single-qubit and identity components of $M$ are averaged over the settings that share the same measurement basis, as for $\rho_{PT}$ in \eqref{eq15} of the main text.
	Using the fact that $\mathcal{P} = M_{ZZ}\otimes Z_{\rm rest}$ and $\Pi_{-} = (I - \mathcal{P})/2$, the projection onto the odd-parity sector gives
	\begin{equation}
		\label{eqS25}
		\rho_{PT}^{-}
		= \frac{\Tr_{\rm rest}\left[\Pi_{-}\rho\,\Pi_{-}\right]}{\Tr\left[\Pi_{-}\rho\right]}
		= \frac{\rho_{PT} + M_{ZZ}\rho_{PT}M_{ZZ} - \{M_{ZZ}, M\}}{2\left(1 - \expval{\mathcal{P}}\right)},
	\end{equation}
	where $\expval{\mathcal{P}}$ is obtained from the $ZZ$ measurement.
	The projection onto the even-parity sector, $\rho_{PT}^{+}$, follows by replacing the minus signs in the numerator and denominator with plus signs.
	One can easily check that \eqref{eqS25} reproduces \eqref{eq20} of the main text for $\expval{M_{\mu\nu}}_{-}$.
	
	We note that the S-QSE projection in \eqref{eqS25} cannot be replaced by simply post-selecting the bitstrings with odd parity in each rotated tomography setting, because rotating $P$ and $T$ changes the measured bitstring parity from $\mathcal{P}$ to $M_{\alpha\beta}\otimes Z_{\rm rest}$.
	To illustrate this difference, we consider a ten-qubit state in which $P$ and $T$ form $|\Phi^{+}\rangle$ while the other eight qubits are in a random pure state with odd parity.
	We mix this state with two states obtained by applying $X$ on $P$ with probability $0.25$ and $Y$ on one of the other eight qubits with probability $0.15$, both of which flip the parity.
	Using the exact measurement probabilities of the nine tomography settings, raw tomography gives $I_{PT} = 1.188722$, while the exact odd-parity projection gives $I_{PT} = 2$.
	Our implementation reproduces $I_{PT} = 2$.
	By contrast, post-selection using the bitstring parity in each rotated setting yields negative eigenvalues and gives $I_{PT} = 1.021548$ after truncating them to zero and renormalizing.

	\subsection{\label{sec:S6.2}Odd-parity fraction}
	
	Because the denominator $1 - \expval{\mathcal{P}}$ in \eqref{eq20} of the main text rescales every Pauli component in $\rho_{PT}^{-}$, we next examine the odd-parity fraction,
	\begin{equation}
		\label{eqS26}
		p_{-} = \dfrac{1 - \expval{\mathcal{P}}}{2},
	\end{equation}
	across the hardware runs.
	If $p_{-}$ differed significantly between $\mu = -12$ and $\mu = +12$, this rescaling could bias the mitigated mutual-information difference $\Delta I_{PT}$.
	Table~\ref{tableS2} summarizes $p_{-}$ for all probe times and coupling signs in SYM and FIX.
	Across all experimental conditions, we find $57.80\% \lesssim p_{-} \lesssim 67.45\%$.
	Within each protocol, $p_{-}$ remains nearly identical for $\mu = -12$, $\mu = +12$, and $\mu = 0$, with differences between $\mu = -12$ and $\mu = +12$ within two percentage points.
	In addition, $p_{-}$ is consistently higher in FIX than in SYM, presumably due to the smaller number of two-qubit gates and their lower error rates in FIX.
	At five of the six probe times, $p_{-}$ is slightly larger for $\mu = -12$ than for $\mu = +12$, so dividing by $1 - \expval{\mathcal{P}} = 2p_{-}$ does not artificially inflate $I_{PT}$ for $\mu = -12$ relative to $\mu = +12$.
	These results confirm that the parity projection acts uniformly across the coupling signs and that the enhanced $\Delta I_{PT}$ after S-QSE does not arise from a denominator bias.
	
	\begin{table*}[t]
		\centering
		\begin{tabular*}{\linewidth}{@{\extracolsep{\fill}} c c c c c c}
			\hline\hline
			& & & \multicolumn{3}{c}{Odd-parity fraction $p_{-}$ (\%)} \\
			\cline{4-6}
			Protocol & Device & $t_{1}$ & $\mu = -12$ & $\mu = +12$ & $\mu = 0$ \\
			\hline
			\multirow{3}{*}{SYM} & \multirow{3}{*}{\texttt{forte-enterprise-1}} & $1.5$ & $59.69 \pm 0.67$ & $57.80 \pm 0.64$ & -- \\
			& & $2.0$ & $60.45 \pm 0.70$ & $59.44 \pm 0.34$ & $59.62$ \\
			& & $2.5$ & $59.10 \pm 1.01$ & $59.22 \pm 0.22$ & -- \\
			\hline
			\multirow{3}{*}{FIX} & \texttt{forte-enterprise-1} & $2.0$ & $64.33 \pm 0.85$ & $63.73 \pm 1.17$ & -- \\
			& \texttt{forte-1} & $2.5$ & $66.22 \pm 2.00$ & $64.89 \pm 1.20$ & $67.45$ \\
			& \texttt{forte-enterprise-1} & $3.0$ & $65.25 \pm 0.48$ & $64.82 \pm 0.97$ & -- \\
			\hline\hline
		\end{tabular*}
		\caption{\label{tableS2}
			Odd-parity fraction $p_{-} = (1 - \expval{\mathcal{P}})/2$ obtained from the $ZZ$ measurement for the hardware experiments in SYM and FIX.
			For $\mu = \pm 12$, the values denote the mean and standard deviation over three repetitions.
			For $\mu = 0$, the values are from a single repetition.
		}
	\end{table*}
	
	\subsection{\label{sec:S6.3}Bootstrap analysis of bias from shot noise}
	
	\begin{figure*}[t]
		\centering
		\includegraphics[width=\linewidth]{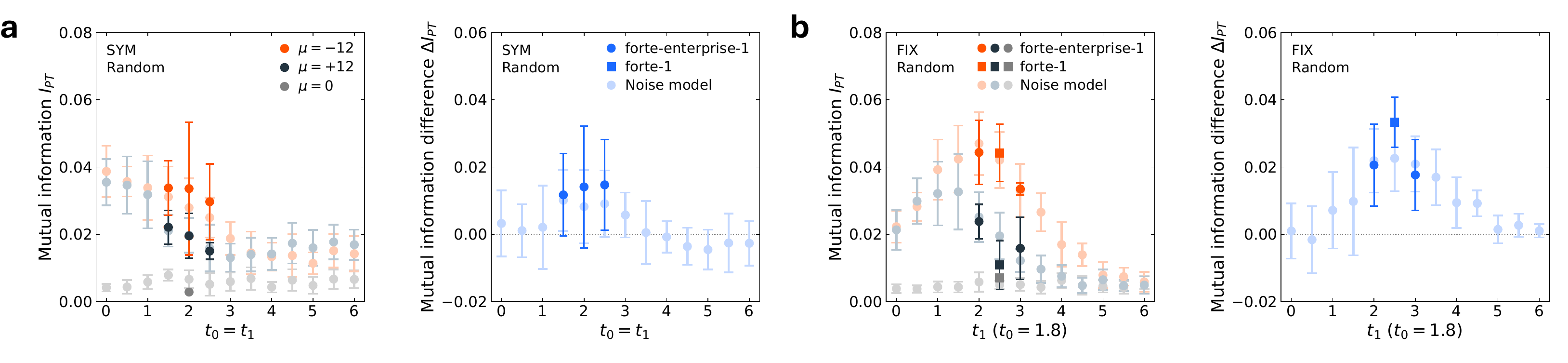}
		\caption{\label{figureS7}
			Mutual information for the random subsampling in the symmetric (SYM) and fixed-injection-time (FIX) protocols from the hardware experiments and the noise model.
			\textbf{a},\textbf{b} Mutual information $I_{PT}$ for $\mu = -12, +12, 0$ (left; orange, navy, gray) and mutual-information difference $\Delta I_{PT}$ (right; blue) in SYM and FIX, respectively, from the IonQ backends \texttt{forte-enterprise-1} (circles) and \texttt{forte-1} (squares), and from the noise model (light circles).
			The points and error bars denote the mean and standard deviation over the repetitions: three for the hardware experiments and ten for the noise model.
			The hardware result at $\mu = 0$ uses a single repetition.
		}
	\end{figure*}
	
	To construct the random subsampling, we use the odd-parity fraction $p_{-}$ obtained from the $ZZ$ measurement.
	In each of the nine tomography circuits for $M_{\alpha\beta}$ with $N_{\alpha\beta}$ recorded shots, we randomly select $\mathrm{round}\!\left(p_{-}\,N_{\alpha\beta}\right)$ shots without replacement and reconstruct $\rho_{PT}^{\rm rand}$ via \eqref{eq15} of the main text without parity projection.
	As shown in Fig.~\ref{figureS7}, the random subsampling does not meaningfully enhance $I_{PT}$ or $\Delta I_{PT}$ compared to the raw data.
	
	We evaluate the bias from shot noise in $I_{PT}$ and $\Delta I_{PT}$ for the raw data, S-QSE, and the random subsampling.
	Because $I_{PT}$ is a nonnegative nonlinear function of $\rho_{PT}$, fewer shots increase shot noise and raise $I_{PT}$ on average, as observed in Sec.~\ref{sec:S5}.
	Since S-QSE projects onto the odd-parity sector with population $p_{-}$, it effectively uses fewer shots and could increase this bias.
	We therefore check whether this effective reduction in shots contributes to the enhancement of $I_{PT}$ and $\Delta I_{PT}$ under S-QSE.
	To test this directly, we estimate the bias from shot noise using a nonparametric bootstrap on the measurement counts from the hardware experiments.
	
	For each hardware run, we take the recorded measurement counts in each of the nine tomography circuits for $M_{\alpha\beta}$, which contain $N_{\alpha\beta}$ shots.
	In each circuit, we draw $N_{\alpha\beta}$ shots with replacement from the measured outcome probabilities to form one resampled data set.
	From this resampled data set, we compute $I_{PT}$ for the raw data, S-QSE, and the random subsampling.
	For the $b$th resample, we denote these values by $I_{PT}^{{\rm raw},(b)}$, $I_{PT}^{-,(b)}$, and $I_{PT}^{{\rm rand},(b)}$, respectively.
	For the random subsampling, we obtain $p_{-}^{(b)}$ from the resampled $ZZ$ measurement and select $\mathrm{round}(p_{-}^{(b)} N_{\alpha\beta})$ shots without replacement in each circuit.
	Repeating this procedure $B = 10{,}000$ times, we compute the bootstrap estimates of the bias as
	\begin{equation}
		\label{eqS27}
		\begin{aligned}
			\widehat{\mathrm{Bias}}(I_{PT}^{\rm raw}) = \frac{1}{B}\sum_{b=1}^{B} I_{PT}^{{\rm raw},(b)} - I_{PT}^{\rm raw},\qquad
			\widehat{\mathrm{Bias}}(I_{PT}^{-}) = \frac{1}{B}\sum_{b=1}^{B} I_{PT}^{-,(b)} - I_{PT}^{-},\qquad
			\widehat{\mathrm{Bias}}(I_{PT}^{\rm rand}) = \frac{1}{B}\sum_{b=1}^{B} I_{PT}^{{\rm rand},(b)} - I_{PT}^{\rm raw},
		\end{aligned}
	\end{equation}
	where $I_{PT}^{\rm raw}$ and $I_{PT}^{-}$ are computed from the original measurement counts.
	This gives a numerical approximation of the bias based on the measured outcome probabilities.
	For $\widehat{\mathrm{Bias}}(I_{PT}^{\rm rand})$, we subtract $I_{PT}^{\rm raw}$ because each resampled circuit is drawn from the full raw counts.
	We compute the biases of $\Delta I_{PT}^{\rm raw}$, $\Delta I_{PT}^{-}$, and $\Delta I_{PT}^{\rm rand}$ in the same way by pairing the resamples of $\mu = -12$ and $\mu = +12$ in each run.
	Because each resample passes through the full reconstruction, it captures the nonlinearity of $I_{PT}$, correlations among Pauli components, and fluctuations of the denominator in \eqref{eq20} of the main text.
	
	\begin{table*}[t]
		\centering
		\begin{tabular*}{\linewidth}{@{\extracolsep{\fill}} c c c c c c c c}
			\hline\hline
			& & & & & \multicolumn{3}{c}{Bootstrap estimate of the bias ($10^{-3}$)} \\
			\cline{6-8}
			\rule{0pt}{12pt}Protocol & Device & $t_{1}$ & $\mu$ & $I_{PT}^{-} - I_{PT}^{\rm raw}$ ($10^{-3}$) & $\widehat{\mathrm{Bias}}(I_{PT}^{\rm raw})$ & $\widehat{\mathrm{Bias}}(I_{PT}^{-})$ & $\widehat{\mathrm{Bias}}(I_{PT}^{\rm rand})$ \\
			\hline
			\multirow{7}{*}{SYM} & \multirow{7}{*}{\texttt{forte-enterprise-1}} & \multirow{2}{*}{$1.5$} & $-12$ & $+16.4$ & $+3.3$ & $+2.4$ & $+5.6$ \\
			& & & $+12$ & $+23.7$ & $+3.3$ & $+2.6$ & $+5.8$ \\
			& & \multirow{3}{*}{$2.0$} & $-12$ & $+20.3$ & $+3.4$ & $+2.5$ & $+5.6$ \\
			& & & $+12$ & $+8.8$ & $+3.3$ & $+2.4$ & $+5.6$ \\
			& & & $0$ & $-0.5$ & $+3.2$ & $+2.3$ & $+5.4$ \\
			& & \multirow{2}{*}{$2.5$} & $-12$ & $+20.2$ & $+3.3$ & $+2.5$ & $+5.6$ \\
			& & & $+12$ & $+6.7$ & $+3.3$ & $+2.5$ & $+5.6$ \\
			\hline
			\multirow{7}{*}{FIX} & \multirow{2}{*}{\texttt{forte-enterprise-1}} & \multirow{2}{*}{$2.0$} & $-12$ & $+22.8$ & $+3.4$ & $+2.3$ & $+5.3$ \\
			& & & $+12$ & $+13.9$ & $+3.4$ & $+2.2$ & $+5.4$ \\
			& \multirow{3}{*}{\texttt{forte-1}} & \multirow{3}{*}{$2.5$} & $-12$ & $+32.2$ & $+3.4$ & $+2.0$ & $+5.1$ \\
			& & & $+12$ & $+11.4$ & $+3.3$ & $+2.0$ & $+5.1$ \\
			& & & $0$ & $-1.6$ & $+3.3$ & $+1.9$ & $+4.9$ \\
			& \multirow{2}{*}{\texttt{forte-enterprise-1}} & \multirow{2}{*}{$3.0$} & $-12$ & $+24.8$ & $+3.4$ & $+2.1$ & $+5.3$ \\
			& & & $+12$ & $+4.8$ & $+3.3$ & $+2.0$ & $+5.1$ \\
			\hline\hline
			\rule{0pt}{12pt}& & & & $\Delta I_{PT}^{-} - \Delta I_{PT}^{\rm raw}$ ($10^{-3}$) & $\widehat{\mathrm{Bias}}(\Delta I_{PT}^{\rm raw})$ & $\widehat{\mathrm{Bias}}(\Delta I_{PT}^{-})$ & $\widehat{\mathrm{Bias}}(\Delta I_{PT}^{\rm rand})$ \\
			\hline
			\multirow{3}{*}{SYM} & \multirow{3}{*}{\texttt{forte-enterprise-1}} & $1.5$ & -- & $-7.3$ & $0.0$ & $-0.2$ & $-0.2$ \\
			& & $2.0$ & -- & $+11.5$ & $+0.2$ & $+0.1$ & $0.0$ \\
			& & $2.5$ & -- & $+13.6$ & $0.0$ & $0.0$ & $0.0$ \\
			\hline
			\multirow{3}{*}{FIX} & \texttt{forte-enterprise-1} & $2.0$ & -- & $+8.9$ & $0.0$ & $0.0$ & $-0.1$ \\
			& \texttt{forte-1} & $2.5$ & -- & $+20.8$ & $+0.1$ & $0.0$ & $0.0$ \\
			& \texttt{forte-enterprise-1} & $3.0$ & -- & $+20.0$ & $+0.1$ & $+0.1$ & $+0.2$ \\
			\hline\hline
		\end{tabular*}
		\caption{\label{tableS3}
			Bootstrap estimates of the bias from shot noise in $I_{PT}$ and $\Delta I_{PT}$ for the hardware experiments in SYM and FIX, compared with the observed changes under the odd-parity-based S-QSE.
			The upper and lower parts list the results for $I_{PT}$ and $\Delta I_{PT}$, respectively, in units of $10^{-3}$.
			Each bias is evaluated from $B = 10{,}000$ resamples of the recorded measurement counts.
			For $\mu = \pm 12$ and $\Delta I_{PT}$, the values denote the mean over three repetitions.
			For $\mu = 0$, the values are from a single repetition.
		}
	\end{table*}
	
	Table~\ref{tableS3} summarizes the results across all probe times in SYM and FIX.
	It turns out that all reconstructed density matrices across all $B = 10{,}000$ resamples remain physical.
	In every individual hardware run, including $\mu = 0$, the estimated biases of $I_{PT}$ satisfy
	\begin{equation}
		\label{eqS28}
		\widehat{\mathrm{Bias}}(I_{PT}^{-}) < \widehat{\mathrm{Bias}}(I_{PT}^{\rm raw}) < \widehat{\mathrm{Bias}}(I_{PT}^{\rm rand}).
	\end{equation}
	Physically, S-QSE reduces the bias from shot noise relative to the raw data because it sets $\expval{M_{\mu\nu}}_{-} = 0$ identically for the eight $M_{\mu\nu}$ satisfying $\{M_{\mu\nu}, \mathcal{P}\} = 0$, removing their statistical fluctuations.
	Consequently, the change in bias $\widehat{\mathrm{Bias}}(I_{PT}^{-}) - \widehat{\mathrm{Bias}}(I_{PT}^{\rm raw})$ is negative in every run, ranging from $-1.5\times10^{-3}$ to $-0.7\times10^{-3}$ on average.
	This has the opposite sign to the positive enhancement $I_{PT}^{-} - I_{PT}^{\rm raw}$ observed for $\mu = \pm 12$.
	
	For $\Delta I_{PT}$, the biases for $\mu = \pm12$ are nearly equal and cancel in the difference, leaving $|\widehat{\mathrm{Bias}}(\Delta I_{PT})| \leq 2.4\times10^{-4}$ for all three methods.
	At the five probe times where S-QSE increases $\Delta I_{PT}$, the change in bias $|\widehat{\mathrm{Bias}}(\Delta I_{PT}^{-}) - \widehat{\mathrm{Bias}}(\Delta I_{PT}^{\rm raw})|$ is at most $10^{-4}$.
	This change is about two orders of magnitude smaller than the observed enhancement $\Delta I_{PT}^{-} - \Delta I_{PT}^{\rm raw}$, so bias from shot noise does not account for the increased asymmetry.
	Moreover, $\widehat{\mathrm{Bias}}(I_{PT}^{\rm rand}) > 2 \, \widehat{\mathrm{Bias}}(I_{PT}^{-})$ at every probe time.
	The random subsampling therefore experiences a stronger bias from shot noise than S-QSE and serves as a conservative control.
	Even this stronger bias yields no meaningful enhancement in $I_{PT}$, $\Delta I_{PT}$, $D$, or $F$, as shown in Fig.~\ref{figureS7} and Fig.~\ref{figure5} of the main text.
	
	Together, these results confirm that the improvement under S-QSE arises from projection onto the physical odd-parity sector rather than from shot noise.
	
	\subsection{Hilbert--Schmidt projection}
	
	To check whether the improvement in $D$ and $F$ under S-QSE arises from recovering the signal predicted by the noiseless state $\rho_{PT}^{(0)}$, we define the signal as the deviation of $\rho_{PT}$ from the maximally mixed state $I/4$.
	Let $\Delta = \rho_{PT} - I/4$ and $\Delta^{(0)} = \rho_{PT}^{(0)} - I/4$. 
	Then, using the Hilbert--Schmidt inner product, we can decompose $\Delta$ into components parallel and orthogonal to $\Delta^{(0)}$, which represent the contributions aligned and unaligned with the predicted signal, respectively.
	The decomposition is given by
	\begin{equation}
		\label{eqS29}
		\Delta = \alpha_{\mathrm{HS}} \Delta^{(0)} + \delta \rho_\perp,
		\quad
		\Tr(\delta \rho_\perp \Delta^{(0)}) = 0.
	\end{equation}
	The projection coefficient and the orthogonal residual norm are given by
	\begin{equation}
		\label{eqS30}
		\alpha_{\mathrm{HS}} =
		\frac{\Tr(\Delta \Delta^{(0)})}
		{\Tr((\Delta^{(0)})^2)},
		\quad
		R_{\perp} = \left\| \delta \rho_{\perp} \right\|_{2}
		= \sqrt{\Tr(\delta \rho_{\perp}^{\dagger} \delta \rho_{\perp})}.
	\end{equation}
	Since $\alpha_{\mathrm{HS}}$ measures the component parallel to $\Delta^{(0)}$, it is related to the amplitude of the signal along the predicted direction relative to its noiseless value, while $R_\perp$ measures the magnitude of the orthogonal component, which does not contribute to the projection onto the predicted signal.
	
	\begin{figure*}[t]
		\centering
		\includegraphics[width=\linewidth]{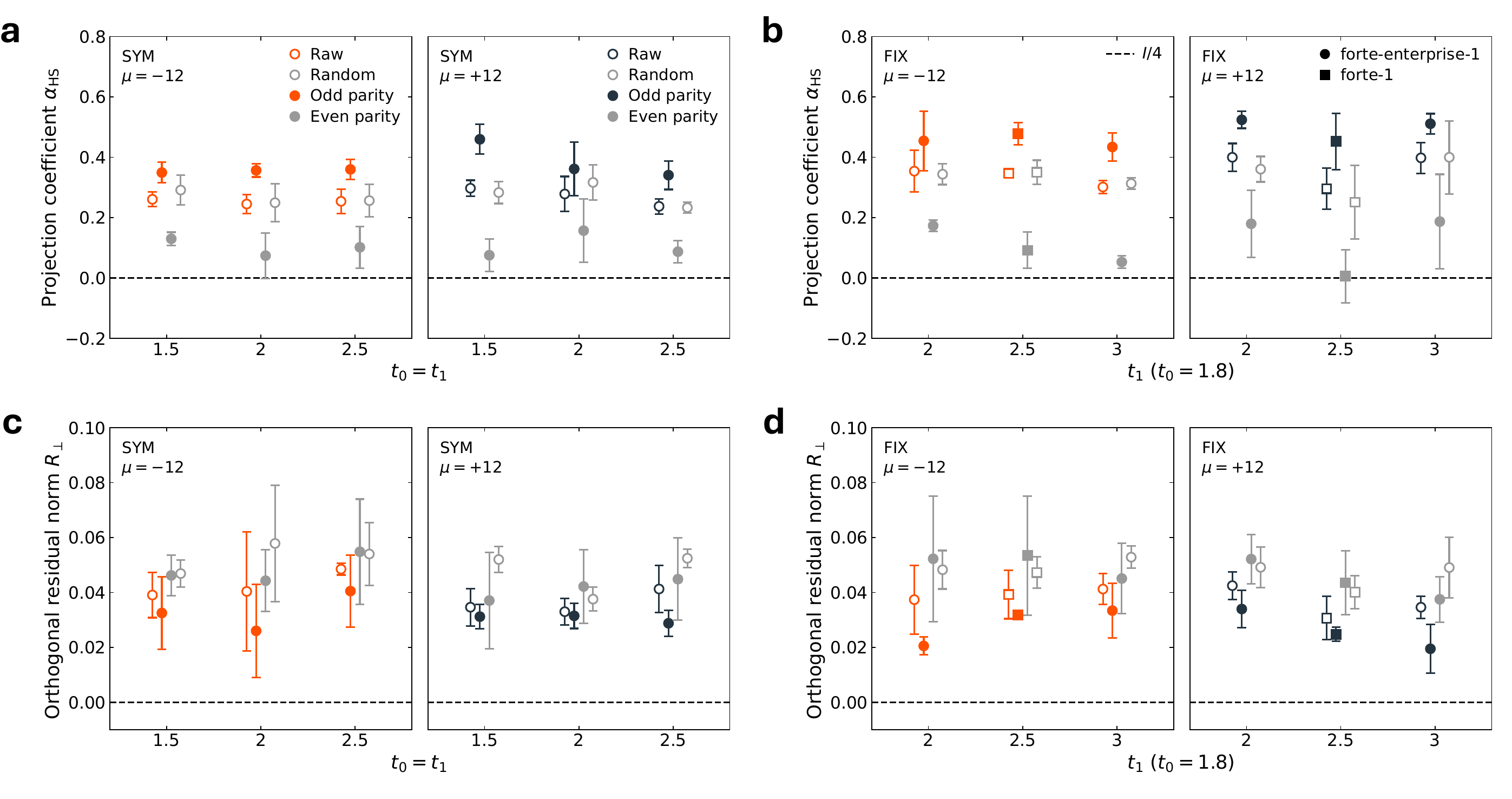}
		\caption{\label{figureS8}
			Projection coefficient and orthogonal residual norm of the states reconstructed from the hardware experiments with respect to the noiseless state $\rho_{PT}^{(0)}$ for the symmetric (SYM) and fixed-injection-time (FIX) protocols.
			\textbf{a},\textbf{b} Projection coefficient $\alpha_{\rm HS}$ in SYM and FIX, respectively, for $\mu = -12$ (left) and $\mu = +12$ (right).
			\textbf{c},\textbf{d} Orthogonal residual norm $R_{\perp}$ in SYM and FIX, respectively, for $\mu = -12$ (left) and $\mu = +12$ (right).
			The states are the raw data $\rho_{PT}$ (open orange and navy), the odd-parity-based S-QSE $\rho_{PT}^{-}$ (filled orange and navy), the even-parity-based S-QSE $\rho_{PT}^{+}$ (filled gray), and the random subsampling $\rho_{PT}^{\rm rand}$ (open gray), from the IonQ backends \texttt{forte-enterprise-1} (circles) and \texttt{forte-1} (squares).
			The dashed lines denote the values of the maximally mixed state $I/4$.
			The points and error bars denote the mean and standard deviation over three repetitions, and the points at the same time are shifted horizontally for visibility.
		}
	\end{figure*}
	
	As shown in Fig.~\ref{figureS8}, among the four compared states, the odd-parity S-QSE states exhibit the highest $\alpha_{\mathrm{HS}}$ and the lowest $R_\perp$ in all 12 experimental conditions.
	On average, $\alpha_{\mathrm{HS}}$ increases from $0.306$ for the raw states to $0.424$ for the odd-parity S-QSE states, while $R_\perp$ decreases from $0.0385$ to $0.0295$.
	In contrast, compared to the raw states, the random subsampling $\rho_{PT}^{\rm rand}$ exhibits an almost unchanged $\alpha_{\rm HS}$ of 0.304 and an increased $R_\perp$ of 0.0490, while the even-parity S-QSE states exhibit a decreased $\alpha_{\mathrm{HS}}$ of $0.110$ and an increased $R_\perp$ of $0.0461$.
	
	Meanwhile, the increase in $\alpha_{\mathrm{HS}}$ and the decrease in $R_\perp$ have distinct origins.
	Because the noiseless state $\rho_{PT}^{(0)}$ is an X state, the eight Pauli components in the set
	\begin{equation}
		\label{eqS31}
		\mathcal{A}=\{M_{XI},M_{YI},M_{IX},M_{IY},M_{XZ},M_{YZ},M_{ZX},M_{ZY}\},
	\end{equation} 
	which satisfy $\lbrace M,\mathcal{P}\rbrace=0$ for all $M\in\mathcal{A}$, are orthogonal to $\Delta^{(0)}$ under the Hilbert--Schmidt inner product.
	Applying the X-state projection $\rho_{PT}^{X}$ in \eqref{eq26} of the main text, analyzed in Sec.~\ref{sec:S7}, removes these eight components without selecting a parity sector.
	This projection leaves the mean $\alpha_{\mathrm{HS}}$ unchanged at $0.306$ while lowering the mean $R_\perp$ from $0.0385$ to $0.0276$, yielding a smaller $R_\perp$ than $\rho_{PT}^{-}$ in 10 of the 12 experimental conditions.
	Therefore, the enhancement of $\alpha_{\mathrm{HS}}$ along the predicted direction originates from selecting the odd-parity sector, whereas the reduction in $R_\perp$ relative to the raw states arises from eliminating the eight symmetry-forbidden Pauli components.
	As shown in Sec.~\ref{sec:S7}, the X-state projection improves $D$ and $F$ only slightly. 
	Thus, the improvement in $D$ and $F$ under S-QSE mainly arises from the increase in $\alpha_{\rm HS}$, i.e., from recovering the signal predicted by $\rho_{PT}^{(0)}$.
	
	\section{\label{sec:S7}X-state projection and coherence decomposition}
	
	Here, we provide details of the X-state projection and the coherences $w$ and $z$ in Sec.~\ref{sec:5c} of the main text.
	We first examine whether the X-state projection alone can enhance the teleportation signal.
	We then decompose the mutual information of an X state into the contributions of the diagonal components, $w$, and $z$, and examine which of them increases under S-QSE.
	Finally, we relate $w$ to the initial Bell state and examine how the increase in $\abs{w}$ under S-QSE changes $\Delta I_{PT}$.
	
	\subsection{X-state projection}
	
	We first derive the X-state form of $\rho_{PT}$ from global parity conservation.
	Consider a ten-qubit state $\rho$ satisfying $\mathcal{P}\rho\mathcal{P}=\rho$ with $\mathcal{P}=M_{ZZ}\otimes Z_{\rm rest}$.
	Then, taking the partial trace over the eight qubits other than $P$ and $T$ gives $M_{ZZ}\rho_{PT}M_{ZZ}=\rho_{PT}$, so that
	\begin{equation}
		\label{eqS32}
		[\rho_{PT},M_{ZZ}]=0.
	\end{equation}
	In the computational basis of $P$ and $T$, one can find that $\rho_{PT}$ takes the X-state form in \eqref{eq25} of the main text, as in the holographic TW protocol~\cite{Gao2021_2}.
	
	However, the X-state form does not imply that the ten-qubit state remains in the correct parity sector.
	This is because both $\rho_{PT}^{-}$ and $\rho_{PT}^{+}$ satisfy \eqref{eqS32}.
	Thus, even when incoherent parity-flip errors transfer population into the even-parity sector, $\rho_{PT}$ can remain an X state, as can be seen from \eqref{eq27} of the main text.
	In our hardware experiments, the population $p_{+}$ in the even-parity sector reaches $33\text{--}42\%$, as shown in Sec.~\ref{sec:S6.2}.
	We therefore examine whether the raw $\rho_{PT}$ remains close to an X state despite this population.
	
	To do this, we compute the difference between $\rho_{PT}$ and $\rho_{PT}^{X}$.
	Since the X-state projection removes the eight $M_{\mu\nu}\in\mathcal{A}$ in \eqref{eqS31}, this difference is determined by $\mathcal{A}$, such that
	\begin{equation}
		\label{eqS33}
		\rho_{PT}-\rho_{PT}^{X}
		=\frac{1}{4}\sum_{M\in\mathcal{A}}\widehat{\expval{M}}\,M,
		\qquad
		\widehat{\expval{M}}=\frac{1}{N_M}\sum_{i=1}^{N_M}m_i,
	\end{equation}
	where $\widehat{\expval{M}}$ is the sample mean of the measurement outcomes $m_i\in\{-1,+1\}$ obtained from $N_M$ shots.
	If the state prepared on the hardware is an X state, we have $\expval{M}=0$ for all $M\in\mathcal{A}$.
	In this case, $\widehat{\expval{M}}$ is nonzero only because of shot noise, and independent sampling gives $\mathbb{E}[\widehat{\expval{M}}{}^2]=1/N_M$.
	Therefore, the squared Frobenius norm of the difference expected from shot noise is
	\begin{equation}
		\label{eqS34}
		\mathbb{E}\left[\norm{\rho_{PT}-\rho_{PT}^{X}}_F^2\right]
		=\frac{1}{4}\sum_{M\in\mathcal{A}}
		\mathbb{E}\left[\widehat{\expval{M}}{}^{2}\right]
		=\frac{1}{4}\sum_{M\in\mathcal{A}}\frac{1}{N_M}.
	\end{equation}
	In our two-qubit tomography with $2{,}000$ shots per circuit, the four two-qubit operators in $\mathcal{A}$ have $N_M = 2{,}000$.
	For each of the four single-qubit operators in $\mathcal{A}$, $\widehat{\expval{M}}$ is extracted from the single-qubit marginals of three tomography circuits, so we have $N_M = 6{,}000$.
	
	We now compare this expected value with that obtained from the 38 states reconstructed from the hardware experiments, consisting of 36 states at $\mu = \pm12$ and two states at $\mu = 0$ in SYM and FIX.
	Taking the square root of \eqref{eqS34} and computing the root-mean-square (RMS) Frobenius norm over the 38 states, we obtain
	\begin{equation}
		\label{eqS35}
		\mathrm{RMS}^{(\rm shot)} \simeq 0.0258,\qquad
		\mathrm{RMS}^{(\rm raw)} \simeq 0.0263,
	\end{equation}
	where the superscripts $(\rm shot)$ and $(\rm raw)$ denote the values expected from shot noise and those from the hardware, respectively.
	To compare the single- and two-qubit operators separately, we define $\mathcal{A}_{1\mathrm{q}}=\{M_{XI},M_{YI},M_{IX},M_{IY}\}$ and $\mathcal{A}_{2\mathrm{q}}=\{M_{XZ},M_{YZ},M_{ZX},M_{ZY}\}$.
	Restricting the sum over $\mathcal{A}$ to each set, we find
	\begin{equation}
		\label{eqS36}
		\begin{aligned}
			\mathrm{RMS}_{1\mathrm{q}}^{(\rm shot)} &\simeq0.0129,\qquad&
			\mathrm{RMS}_{1\mathrm{q}}^{(\rm raw)} &\simeq0.0134,\\
			\mathrm{RMS}_{2\mathrm{q}}^{(\rm shot)} &\simeq0.0224,\qquad&
			\mathrm{RMS}_{2\mathrm{q}}^{(\rm raw)} &\simeq0.0227.
		\end{aligned}
	\end{equation}
	In both cases, the hardware values are close to those expected from shot noise.
	Thus, the raw $\rho_{PT}$ remains an X state up to shot noise, despite the substantial population in the even-parity sector.
	
	\begin{figure*}[tb]
		\centering
		\includegraphics[width=\linewidth]{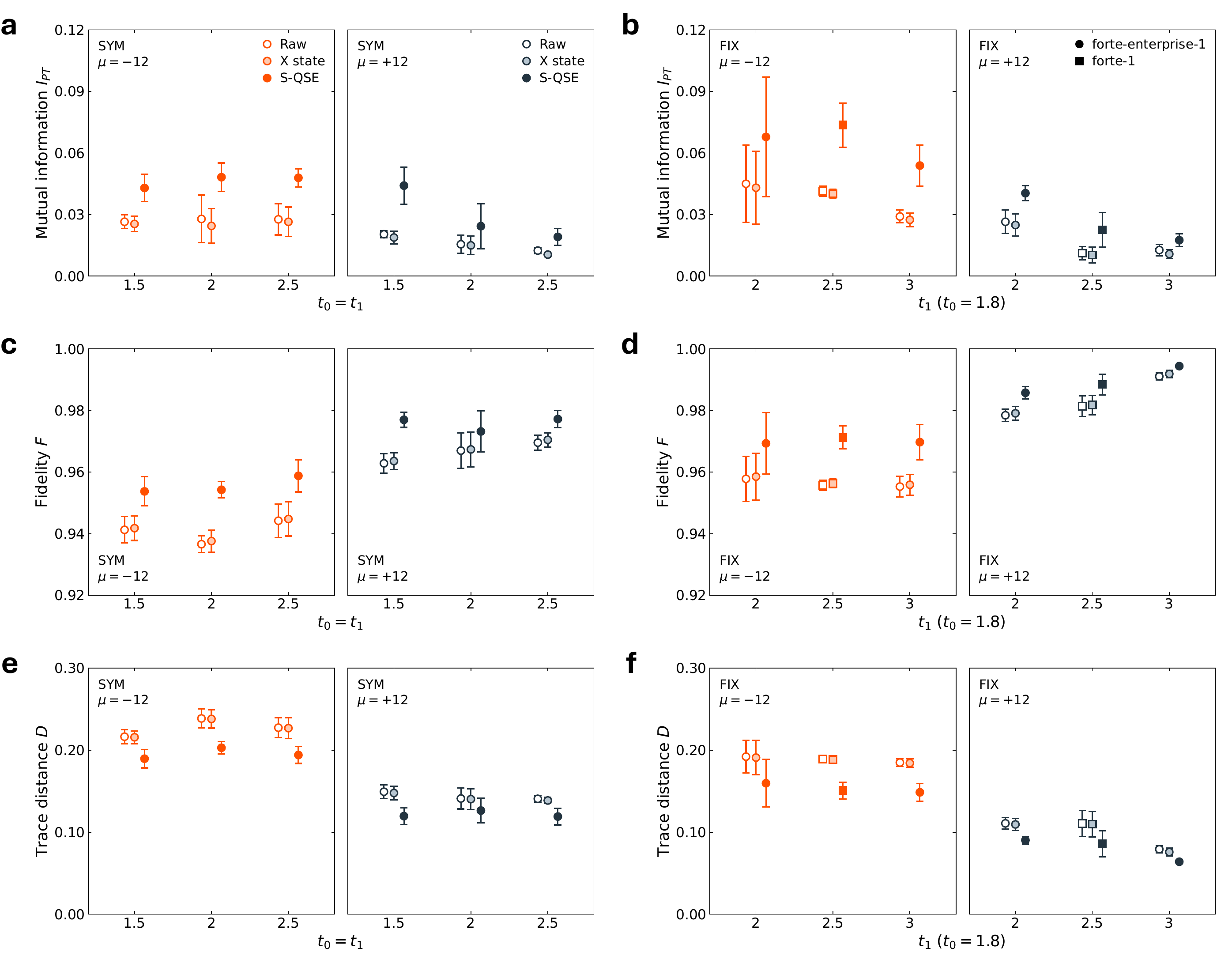}
		\caption{\label{figureS9}
			Mutual information, fidelity, and trace distance of the states reconstructed from the hardware experiments for the symmetric (SYM) and fixed-injection-time (FIX) protocols.
			\textbf{a},\textbf{b} Mutual information $I_{PT}$ in SYM and FIX, respectively, for $\mu = -12$ (left) and $\mu = +12$ (right).
			\textbf{c},\textbf{d} Fidelity $F$ to the noiseless state $\rho_{PT}^{(0)}$ in SYM and FIX, respectively, for $\mu = -12$ (left) and $\mu = +12$ (right).
			\textbf{e},\textbf{f} Trace distance $D$ to $\rho_{PT}^{(0)}$ in SYM and FIX, respectively, for $\mu = -12$ (left) and $\mu = +12$ (right).
			The states are the raw data $\rho_{PT}$ (open), the X-state projection $\rho_{PT}^{X}$ (light), and the odd-parity-based S-QSE $\rho_{PT}^{-}$ (filled), from the IonQ backends \texttt{forte-enterprise-1} (circles) and \texttt{forte-1} (squares).
			The points and error bars denote the mean and standard deviation over three repetitions, and the points at the same time are shifted horizontally for visibility.
		}
	\end{figure*}
	
	Since $\rho_{PT}$ is already close to $\rho_{PT}^{X}$, the X-state projection alone is expected to have little effect on the teleportation signal and the accuracy of the reconstructed state.
	To examine this, we compare $I_{PT}$, $F$, and $D$ of $\rho_{PT}$, $\rho_{PT}^{X}$, and $\rho_{PT}^{-}$ in Fig.~\ref{figureS9}.
	Throughout this section, we define $I_{PT}^{X}\equiv I_{PT}(\rho_{PT}^{X})$, $I_{PT}^{-}\equiv I_{PT}(\rho_{PT}^{-})$, and $I_{PT}^{(0)}\equiv I_{PT}(\rho_{PT}^{(0)})$, while $I_{PT}$ denotes the value of the raw $\rho_{PT}$.
	Likewise, $\Delta I_{PT}^{X}$ denotes $\Delta I_{PT}$ computed from $I_{PT}^{X}$.
	As shown in Figs.~\ref{figureS9}a and b, $I_{PT}^{X}$ is slightly smaller than $I_{PT}$ at every probe time for both signs of $\mu$.
	The average change over the 36 states at $\mu = \pm12$ is $I_{PT}^{X}-I_{PT}\simeq-1.6\times10^{-3}$.
	
	To understand this decrease, we consider an $n$-qubit density matrix near the maximally mixed state, $\rho = I/2^{n} + \delta\rho$, where $\Tr(\delta\rho) = 0$.
	For small $\delta \rho$, we expand
	\begin{equation}
		\label{eqS37}
		S(\rho) = n - \dfrac{2^{n}}{2\ln2}\Tr(\delta\rho^2)
		+\mathcal{O}(\delta\rho^3).
	\end{equation}
	Applying this expansion to $\rho_{P}$, $\rho_{T}$, and $\rho_{PT}$, we obtain
	\begin{equation}
		\label{eqS38}
		I_{PT}\approx\frac{1}{2\ln2}
		\sum_{\alpha,\beta\in\{X,Y,Z\}}\expval{M_{\alpha\beta}}^2.
	\end{equation}
	Among the nine $M_{\alpha\beta}$, the X-state projection removes the four in $\mathcal{A}_{2\mathrm{q}}$ and leaves the other five unchanged.
	Hence, applying \eqref{eqS38} to both $\rho_{PT}$ and $\rho_{PT}^{X}$ gives
	\begin{equation}
		\label{eqS39}
		I_{PT}^{X}-I_{PT}
		\approx-\frac{1}{2\ln2}
		\sum_{M\in\mathcal{A}_{2\mathrm{q}}}\widehat{\expval{M}}^2.
	\end{equation}
	Since the right-hand side cannot be positive, the X-state projection lowers $I_{PT}$ at leading order in $\delta\rho$.
	If $\widehat{\expval{M}}$ for $M\in\mathcal{A}_{2\mathrm{q}}$ arises only from shot noise, we have $\mathbb{E}[\widehat{\expval{M}}{}^2]=1/N_M$ with $N_M=2{,}000$, such that
	\begin{equation}
		\label{eqS40}
		\mathbb{E}[I_{PT}^{X}-I_{PT}]
		\approx-\frac{1}{2\ln2}
		\sum_{M\in\mathcal{A}_{2\mathrm{q}}}\frac{1}{N_M}\simeq-1.44\times10^{-3}.
	\end{equation}
	This is close to the average change of $-1.6\times10^{-3}$ on the hardware.
	Therefore, the decrease in $I_{PT}$ can mainly be described by the shot noise in $\widehat{\expval{M}}$ for $M\in\mathcal{A}_{2\mathrm{q}}$.
	Since the expected decrease does not depend on the sign of $\mu$, it cancels on average in $\Delta I_{PT}$.
	Indeed, the measured $\Delta I_{PT}^{X}$ remains close to $\Delta I_{PT}$ at most of the probe times.
	
	We next examine the effect of the X-state projection on the accuracy of the reconstructed state.
	The X-state projection is a completely positive and trace-preserving (CPTP) map that leaves the noiseless X state $\rho_{PT}^{(0)}$ invariant.
	Since $D$ cannot increase and $F$ cannot decrease under a CPTP map, we have~\cite{PhysRevA.71.062310_2}
	\begin{equation}
		\label{eqS41}
		\begin{aligned}
			D(\rho_{PT}^{X},\rho_{PT}^{(0)})
			&\leq D(\rho_{PT},\rho_{PT}^{(0)}),\qquad
			F(\rho_{PT}^{X},\rho_{PT}^{(0)})
			\geq F(\rho_{PT},\rho_{PT}^{(0)}),
		\end{aligned}
	\end{equation}
	which we observe in all 36 hardware runs with $\mu=\pm12$.
	However, as shown in Figs.~\ref{figureS9}c--f, these improvements are much smaller than those of $\rho_{PT}^{-}$.
	Across the 12 experimental conditions, the X-state projection decreases $D$ by at most $3.4\times10^{-3}$, whereas S-QSE decreases $D$ by at least $1.4\times10^{-2}$.
	Likewise, the X-state projection increases $F$ by at most $1.1\times10^{-3}$, whereas S-QSE increases $F$ by at least $3.3\times10^{-3}$.
	
	These results show that the X-state projection alone does not consistently enhance the teleportation signal and only slightly improves the reconstructed state.
	Since $\rho_{PT}^{X}$ and $\rho_{PT}^{-}$ are both X states, the difference between them in the above comparison comes from selecting the odd-parity sector.
	Therefore, the improvement under S-QSE arises from this selection rather than from the X-state form itself.
	
	\subsection{\label{sec:S7.2}Mutual information decomposition}
	
	We now examine which entries of $\rho_{PT}$ contribute to the increase in $I_{PT}$ under S-QSE.
	To do this, we separate $I_{PT}$ into the contributions of the diagonal and off-diagonal entries.
	For any two-qubit state $\sigma$, we define~\cite{Giorgi2018hallmarkingquantum_2}
	\begin{equation}
		\label{eqS42}
		I_{\rm diag}(\sigma)\equiv I_{PT}(\mathcal{D}(\sigma)),\qquad
		I_{\rm coh}(\sigma)\equiv I_{PT}(\sigma)-I_{\rm diag}(\sigma),
	\end{equation}
	where $\mathcal{D}(\sigma)$ is the diagonal part of $\sigma$ in the computational basis.
	Here, $I_{\rm diag}$ is the classical mutual information between $P$ and $T$ in the $Z$ basis, and $I_{\rm coh}$ is the contribution of the off-diagonal entries.
	Defining $I_{j} \equiv I_{j}(\rho_{PT})$ and $I_{j}^{-} \equiv I_{j}(\rho_{PT}^{-})$ with $j\in\{{\rm diag}, {\rm coh}\}$, we obtain
	\begin{equation}
		\label{eqS43}
		I_{PT}^{-} - I_{PT} = (I_{\rm diag}^{-} - I_{\rm diag}) + (I_{\rm coh}^{-} - I_{\rm coh}).
	\end{equation}
	In our hardware experiments, we average each term over the three repetitions.
	Across all 12 experimental conditions with $\mu=\pm12$, the fraction of the second term is
	\begin{equation}
		\label{eqS44}
		\dfrac{I_{\rm coh}^{-}-I_{\rm coh}}{I_{PT}^{-}-I_{PT}} = 56.5\text{--}96.4\%.
	\end{equation}
	Thus, more than half of the increase in $I_{PT}$ under S-QSE comes from the off-diagonal entries.
	
	To find which off-diagonal entry is responsible for this increase, we use the X-state form in \eqref{eq25} of the main text.
	An X state has two independent off-diagonal entries $w$ and $z$, which are given by
	\begin{equation}
		\label{eqS45}
		\begin{aligned}
			w =\rho_{00,11}
			&=\frac{1}{4}\left[\expval{M_{XX}}-\expval{M_{YY}} - i\left(\expval{M_{XY}}+\expval{M_{YX}}\right)\right],\\
			z = \rho_{01,10}
			&=\frac{1}{4}\left[\expval{M_{XX}}+\expval{M_{YY}} + i\left(\expval{M_{XY}}-\expval{M_{YX}}\right)\right].
		\end{aligned}
	\end{equation}
	In the reordered basis $\{\ket{00},\ket{11},\ket{01},\ket{10}\}$, $\rho_{PT}^{X}$ becomes block diagonal,
	\begin{equation}
		\label{eqS46}
		\rho_{PT}^{X}=B_w\oplus B_z,\qquad
		B_w=\begin{pmatrix}a&w\\w^*&d\end{pmatrix},\qquad
		B_z=\begin{pmatrix}b&z\\z^*&c\end{pmatrix},
	\end{equation}
	where $(a,b,c,d)=(\rho_{00,00},\rho_{01,01},\rho_{10,10},\rho_{11,11})$.
	Thus, $w$ and $z$ belong to different blocks, which allows us to separate their contributions to $I_{\rm coh}^{X} \equiv I_{\rm coh}(\rho_{PT}^{X})$.
	
	To separate them, we first note that the reduced states of an X state on $\mathcal{H}_{P}\otimes\mathcal{H}_{T}$ are diagonal, such that $\rho_{P}^{X} = \mathrm{diag}(a + b, c + d)$ and $\rho_{T}^{X} = \mathrm{diag}(a + c, b + d)$.
	Hence, $\rho_{PT}^{X}$ and $\mathcal{D}(\rho_{PT}^{X})$ have the same reduced states, and the entropies $S(\rho_{P}^{X})$ and $S(\rho_{T}^{X})$ cancel in $I_{\rm coh}^{X}$.
	Therefore, we have
	\begin{equation}
		\label{eqS47}
		I_{\rm coh}^{X} = S(\mathcal{D}(\rho_{PT}^{X})) - S(\rho_{PT}^{X}),
	\end{equation}
	which is the relative entropy of coherence in the computational basis~\cite{PhysRevLett.113.140401_2}.
	Using \eqref{eqS46}, the two entropies become
	\begin{equation}
		\label{eqS48}
		S(\rho_{PT}^{X}) = s(B_{w}) + s(B_{z}),\qquad
		S(\mathcal{D}(\rho_{PT}^{X})) = s\!\left(\mathrm{diag}(a, d)\right) + s\!\left(\mathrm{diag}(b, c)\right),
	\end{equation}
	where $s(B) \equiv -\Tr(B\log_{2} B)$ for each unnormalized block $B$.
	Defining
	\begin{equation}
		\label{eqS49}
		I_{w}^{X} \equiv s\!\left(\mathrm{diag}(a, d)\right) - s(B_{w}),\qquad
		I_{z}^{X} \equiv s\!\left(\mathrm{diag}(b, c)\right) - s(B_{z}),
	\end{equation}
	we obtain $I_{\rm coh}^{X} = I_{w}^{X} + I_{z}^{X}$.
	Substituting this into \eqref{eqS42} with $I_{\rm diag}^{X} \equiv I_{\rm diag}(\rho_{PT}^{X})$, we find
	\begin{equation}
		\label{eqS50}
		I_{PT}^{X} = I_{\rm diag}^{X} + I_{w}^{X} + I_{z}^{X},
	\end{equation}
	which is \eqref{eq28} of the main text.
	Unlike the expansion in \eqref{eqS38}, this decomposition is exact for any X state.
	Thus, it also applies to $\rho_{PT}^{-}$ and $\rho_{PT}^{(0)}$, for which we denote the corresponding terms by $I_{j}^{-}$ and $I_{j}^{(0)}$ with $j \in \{{\rm diag}, {\rm coh}, w, z\}$.
	
	However, \eqref{eqS50} is not exact for the raw $\rho_{PT}$, which is an X state only up to shot noise.
	We therefore separate the effect of the X-state projection from that of selecting the odd-parity sector, such that
	\begin{align}
		\label{eqS51}
		I_{PT}^{-}-I_{PT}
		&=(I_{PT}^{X}-I_{PT})+(I_{PT}^{-}-I_{PT}^{X}),\\
		\label{eqS52}
		I_{PT}^{-}-I_{PT}^{X}
		&=(I_{\rm diag}^{-}-I_{\rm diag}^{X})
		+(I_w^{-}-I_w^{X})+(I_z^{-}-I_z^{X}).
	\end{align}
	As shown in \eqref{eqS39} and \eqref{eqS40}, the first term $I_{PT}^{X} - I_{PT}$ in \eqref{eqS51} is small and negative.
	Thus, the increase in $I_{PT}$ comes from the second term $I_{PT}^{-} - I_{PT}^{X}$, which is given by \eqref{eqS52}.
	To compare $w$ and $z$ in this term, we compute the fraction of $I_{w}$ in the increase in $I_{\rm coh}$.
	Across the 12 experimental conditions, we find
	\begin{equation}
		\label{eqS53}
		\frac{I_w^{-}-I_w^{X}}{I_{\rm coh}^{-}-I_{\rm coh}^{X}}
		=92.4\text{--}108.5\%,
	\end{equation}
	where the fraction exceeds $100\%$ when $I_{z}^{-} < I_{z}^{X}$.
	Thus, the increase in $I_{\rm coh}$ comes almost entirely from $I_{w}$.
	
	We now derive the condition under which selecting the odd-parity sector increases $I_{w}$, i.e., $I_{w}^{-} > I_{w}^{X}$.
	From \eqref{eq27} of the main text, the block $B_{w}$ of $\rho_{PT}^{X}$ is given by $B_{w} = p_{-}B_{w}^{-} + p_{+}B_{w}^{+}$, where $B_{w}^{\pm}$ are the corresponding blocks of $\rho_{PT}^{\pm}$.
	Since $I_{w}$ is the relative entropy between $B_{w}$ and its diagonal part, it is convex in $B_{w}$, such that~\cite{PhysRevLett.113.140401_2}
	\begin{equation}
		\label{eqS54}
		I_{w}^{X} \leq p_{-}I_{w}^{-} + p_{+}I_{w}^{+},
	\end{equation}
	where $I_{w}^{+}$ denotes $I_{w}$ of $\rho_{PT}^{+}$.
	Using $p_{-} + p_{+} = 1$, we obtain
	\begin{equation}
		\label{eqS55}
		I_{w}^{-} - I_{w}^{X} \geq p_{+}\left(I_{w}^{-} - I_{w}^{+}\right).
	\end{equation}
	Thus, if $p_{+} > 0$ and $I_{w}^{-} > I_{w}^{+}$, we have $I_{w}^{-} > I_{w}^{X}$, even though $a$ and $d$ also change.
	On the hardware, we find $p_{+} > 0$ and $I_{w}^{-} > I_{w}^{+}$ in all 12 conditions.
	
	We next examine whether this increase in $I_{w}$ comes from $\abs{w}$ itself.
	For fixed populations $a$ and $d$, increasing $\abs{w}$ increases the separation between the two eigenvalues of $B_{w}$ in \eqref{eqS46} while preserving their sum.
	Consequently, $s(B_{w})$ decreases while $s(\mathrm{diag}(a,d))$ remains unchanged, yielding a larger $I_{w}$.
	On the hardware, $\abs{w}$ increases in all 12 conditions.
	On average, it increases from $\abs{w} = 0.053$ in $\rho_{PT}$ to $0.074$ in $\rho_{PT}^{-}$, whereas $\abs{z}$ remains near $0.01$ in both states.
	However, selecting the odd-parity sector also changes $a$ and $d$, and this change alone slightly decreases $I_{w}$ in all 12 conditions.
	Nevertheless, the mean $I_{w}^{-}$ is larger than the mean $I_{w}^{X}$ in all 12 conditions.
	Thus, we also find on the hardware that the increase in $I_{w}$ comes from the increase in $\abs{w}$.
	Therefore, among the two coherences, S-QSE mainly increases $\abs{w}$.
	
	\subsection{Bell coherence and teleportation}
	
	We now examine why the increase in $\abs{w}$ is relevant to teleportation.
	To do this, we describe the noiseless TW protocol as a quantum channel $\mathcal{N}_{Q\to T}$ from the input qubit $Q$ to the output qubit $T$.
	Since $Q$ initially forms the Bell state $\ket{\Phi^{+}}_{PQ}$ with $P$, the final state of $P$ and $T$ is the Choi state of $\mathcal{N}_{Q\to T}$, such that
	\begin{equation}
		\label{eqS56}
		\rho_{PT}^{(0)} = (\mathcal{I}_P\otimes\mathcal{N}_{Q\to T})\left(\outerproduct{\Phi^{+}}{\Phi^{+}}_{PQ}\right) = \frac{1}{2}\sum_{i,j=0}^{1}\outerproduct{i}{j}_{P}\otimes\mathcal{N}_{Q\to T}\left(\outerproduct{i}{j}_Q\right),
	\end{equation}
	where $\mathcal{I}_{P}$ is the identity channel on $P$.
	Taking the matrix elements $w$ and $z$ of $\rho_{PT}^{(0)}$, denoted by $w^{(0)}$ and $z^{(0)}$, respectively, we obtain
	\begin{equation}
		\label{eqS57}
		w^{(0)}=\frac{1}{2}\,{}_{T}\!\bra{0}\mathcal{N}_{Q\to T}\left(\outerproduct{0}{1}_Q\right)\ket{1}_{T},\qquad
		z^{(0)}=\frac{1}{2}\,{}_{T}\!\bra{1}\mathcal{N}_{Q\to T}\left(\outerproduct{0}{1}_Q\right)\ket{0}_{T}.
	\end{equation}
	Both $w^{(0)}$ and $z^{(0)}$ come from the off-diagonal term $\outerproduct{0}{1}_P\otimes\outerproduct{0}{1}_Q$ of the initial Bell state.
	In the output of the channel, $2w^{(0)}$ is the coefficient of $\outerproduct{0}{1}_T$, whereas $2z^{(0)}$ is that of $\outerproduct{1}{0}_T$.
	For perfect transfer in the same computational basis, $\mathcal{N}_{Q\to T}(\outerproduct{0}{1}_Q)=\outerproduct{0}{1}_T$, giving $w^{(0)}=1/2$ and $z^{(0)}=0$.
	Therefore, $w$ measures the transfer of the coherence of the initial Bell state, and we refer to $w$ as the Bell coherence.
	
	We next examine how much the Bell coherence contributes to $I_{PT}^{(0)}$ in the noiseless protocol.
	In our noiseless simulations, we find $|w^{(0)}| > 0.1$ and $|z^{(0)}| \lesssim 0.012$ in all 12 conditions.
	Moreover, we have $I_{w}^{(0)} > 2I_{PT}^{(0)}/3$ in all 12 conditions.
	As shown in Sec.~\ref{sec:S7.2}, $I_{w}^{(0)}$ is the contribution of $w^{(0)}$ to $I_{PT}^{(0)}$.
	Thus, most of $I_{PT}^{(0)}$ comes from the Bell coherence.
	This is the same coherence that increases under S-QSE on the hardware.
	
	We now examine why selecting the odd-parity sector increases $\abs{w}$ on the hardware.
	We denote $w$ of $\rho_{PT}$, $\rho_{PT}^{X}$, and $\rho_{PT}^{\pm}$ by $w^{\rm raw}$, $w^{X}$, and $w^{\pm}$, respectively, and similarly for $z$.
	Since the X-state projection preserves both $w$ and $z$, we have $w^{\rm raw} = w^{X}$ and $z^{\rm raw} = z^{X}$.
	Then, \eqref{eq27} of the main text gives $w^{X} = p_{-}w^{-} + p_{+}w^{+}$ and $z^{X} = p_{-}z^{-} + p_{+}z^{+}$.
	Using $p_{-} + p_{+} = 1$, we rewrite these relations as
	\begin{equation}
		\label{eqS58}
		w^{-} - w^{X} = p_{+}(w^{-} - w^{+}),\qquad z^{-} - z^{X} = p_{+}(z^{-} - z^{+}).
	\end{equation}
	Thus, if $p_{+} = 0$, we trivially have $w^{-} = w^{X}$ and $z^{-} = z^{X}$; if $p_{+} > 0$, the changes in $w$ and $z$ are proportional to $w^{-} - w^{+}$ and $z^{-} - z^{+}$, respectively, with the common factor $p_{+}$.
	In our hardware experiments, both $|z^{-}|$ and $|z^{+}|$ are of order $10^{-2}$, so $\abs{z}$ changes only slightly.
	In contrast, we find $|w^{-}| > 2|w^{+}|$ in all 12 conditions.
	Since we also have $p_{+} > 0$, \eqref{eq30} of the main text gives $|w^{\rm raw}| < |w^{-}|$ regardless of the relative phase between $w^{-}$ and $w^{+}$.
	Thus, selecting the odd-parity sector increases $\abs{w}$ from $|w^{\rm raw}|$ to $|w^{-}|$.
	This increase occurs because $|w^{+}|$ is smaller than $|w^{-}|$ and $w^{\rm raw}$ contains $w^{+}$ with the weight $p_{+}$.
	Therefore, the population in the even-parity sector suppresses the Bell coherence, and selecting the odd-parity sector removes this suppression.
	
	We have seen that selecting the odd-parity sector increases $\abs{w}$ for both signs of $\mu$.
	We then see whether this increase also enhances $\Delta I_{PT}$.
	As shown in Sec.~\ref{sec:S7.2}, this increase in $\abs{w}$ also increases $I_{w}$ for both signs of $\mu$.
	However, this does not necessarily increase $\Delta I_{PT}$; the recovery of the Bell coherence enhances $\Delta I_{PT}$ only when $I_{w}$ increases more for $\mu = -12$ than for $\mu = +12$.
	
	To examine this condition, following \eqref{eq7} of the main text, we define
	\begin{equation}
		\label{eqS59}
		\Delta I_{j} \equiv I_{j}(\mu = -12) - I_{j}(\mu = +12)
	\end{equation}
	for $j \in \{PT, {\rm diag}, {\rm coh}\}$.
	We similarly define $\Delta I_{j}^{X}$, $\Delta I_{j}^{-}$, and $\Delta I_{j}^{(0)}$ for $j \in \{PT, {\rm diag}, {\rm coh}, w, z\}$.
	In our noiseless simulations, $\Delta I_{w}^{(0)}$ accounts for most of $\Delta I_{\rm coh}^{(0)}$ at all six probe times.
	We therefore examine whether the recovery of the Bell coherence also enhances the sign asymmetry on the hardware.
	
	We first compute the total change in $\Delta I_{PT}$ under S-QSE.
	Using \eqref{eqS42}, we obtain
	\begin{equation}
		\label{eqS60}
		\Delta I_{PT}^{-} - \Delta I_{PT}
		= (\Delta I_{\rm diag}^{-} - \Delta I_{\rm diag})
		+ (\Delta I_{\rm coh}^{-} - \Delta I_{\rm coh}).
	\end{equation}
	We find that the second term gives more than half of the increase in $\Delta I_{PT}$ in SYM at $t_{0} = t_{1} = 2.0$ and $2.5$ and in FIX at $t_{1} = 2.5$ and $3.0$.\footnote{In FIX at $t_{1} = 2.0$, $\Delta I_{PT}$ also increases, but most of this increase comes from the first term. In SYM at $t_{0} = t_{1} = 1.5$, $\Delta I_{PT}$ decreases because the second term is negative and larger in magnitude than the first term.}
	Thus, at these four probe times, the off-diagonal entries largely contribute to the enhancement of the sign asymmetry.
	
	To find which off-diagonal entry is responsible for this enhancement, we separate the two effects of S-QSE,
	\begin{equation}
		\label{eqS61}
		\Delta I_{PT}^{-} - \Delta I_{PT}
		= \left(\Delta I_{PT}^{X} - \Delta I_{PT}\right)
		+ \left(\Delta I_{PT}^{-} - \Delta I_{PT}^{X}\right).
	\end{equation}
	The first term is the effect of the X-state projection, which is small at most of the probe times as discussed above.
	The second term is the effect of selecting the odd-parity sector.
	Since both $\rho_{PT}^{X}$ and $\rho_{PT}^{-}$ are X states, applying \eqref{eqS50} to the second term gives
	\begin{equation}
		\label{eqS62}
		\Delta I_{PT}^{-} - \Delta I_{PT}^{X}
		= (\Delta I_{\rm diag}^{-} - \Delta I_{\rm diag}^{X})
		+ (\Delta I_{w}^{-} - \Delta I_{w}^{X})
		+ (\Delta I_{z}^{-} - \Delta I_{z}^{X}).
	\end{equation}
	The contribution of the Bell coherence is
	\begin{equation}
		\label{eqS63}
		\Delta I_{w}^{-} - \Delta I_{w}^{X}
		= \left(I_{w}^{-} - I_{w}^{X}\right)_{\mu=-12}
		- \left(I_{w}^{-} - I_{w}^{X}\right)_{\mu=+12}.
	\end{equation}
	Thus, this contribution is positive when $I_{w}$ increases more for $\mu = -12$ than for $\mu = +12$, and negative in the opposite case.
	
	\begin{table*}[tb]
		\centering
		\begin{tabular*}{\linewidth}{@{\extracolsep{\fill}} c c c c c c}
			\hline\hline
			Protocol & $t_{1}$ & $\Delta I_{\rm diag}^{-} - \Delta I_{\rm diag}^{X}$ & $\Delta I_{w}^{-} - \Delta I_{w}^{X}$ & $\Delta I_{z}^{-} - \Delta I_{z}^{X}$ & $\Delta I_{PT}^{-} - \Delta I_{PT}^{X}$ \\
			\hline
			\multirow{3}{*}{SYM} & $1.5$ & $+4.7$ & $-11.0$ & $-1.5$ & $-7.8$ \\
			& $2.0$ & $+5.5$ & $+8.9$ & $0.0$ & $+14.4$ \\
			& $2.5$ & $+6.7$ & $+4.9$ & $+1.1$ & $+12.8$ \\
			\hline
			\multirow{3}{*}{FIX} & $2.0$ & $+8.1$ & $+2.4$ & $-1.3$ & $+9.2$ \\
			& $2.5$ & $+6.9$ & $+13.5$ & $+0.8$ & $+21.2$ \\
			& $3.0$ & $+4.8$ & $+14.0$ & $+0.8$ & $+19.7$ \\
			\hline\hline
		\end{tabular*}
		\caption{\label{tableS4}
			Changes in $\Delta I_{\rm diag}$, $\Delta I_{w}$, $\Delta I_{z}$, and $\Delta I_{PT}$ upon selecting the odd-parity sector relative to the X-state projection for the hardware experiments in SYM and FIX.
			The values denote the mean over three repetitions in units of $10^{-3}$.
			Due to rounding, the sum of the first three changes can differ from the change in $\Delta I_{PT}$ in the last digit.
		}
	\end{table*}
	
	Table~\ref{tableS4} summarizes the terms in \eqref{eqS62} obtained from our hardware experiments, averaged over the three repetitions.
	As this table shows, we have $\Delta I_{\rm diag}^{-} > \Delta I_{\rm diag}^{X}$ at all six probe times.
	Thus, selecting the odd-parity sector enhances the sign asymmetry of the classical mutual information at every probe time.
	Also, we have $\Delta I_{w}^{-} > \Delta I_{w}^{X}$ at five probe times, whereas $\Delta I_{w}^{-} < \Delta I_{w}^{X}$ in SYM at $t_{0} = t_{1} = 1.5$.
	Meanwhile, the contribution of $z$ in \eqref{eqS62} is smaller in magnitude than those of the diagonal entries and $w$ at every probe time. 
	Hence, the sum of the contributions of the diagonal entries and $z$ is positive at all six probe times.
	Therefore, selecting the odd-parity sector can decrease $\Delta I_{PT}$ only when $\Delta I_{w}$ decreases, i.e., $\Delta I_{w}^{-} < \Delta I_{w}^{X}$.
	
	At the five probe times where $\Delta I_{w}$ increases, the recovery of the Bell coherence further enhances $\Delta I_{PT}$.
	In particular, in SYM at $t_{0} = t_{1} = 2.0$ and in FIX at $t_{1} = 2.5$ and $3.0$, the contribution of $w$ is the largest among the three.
	At the other two probe times, the contribution of the diagonal entries is larger than that of $w$.
	
	In SYM at $t_{0} = t_{1} = 1.5$, we observe the only decrease in $\Delta I_{PT}$ under S-QSE.
	As shown in Figs.~\ref{figure3}b and \ref{figure4}a of the main text, S-QSE enhances $I_{PT}$ for both signs of $\mu$ even at this probe time.
	However, $I_{w}$ increases more for $\mu = +12$ than for $\mu = -12$, so that $\Delta I_{w}$ decreases.
	As shown in Table~\ref{tableS4}, this decrease is larger than the sum of the contributions of the diagonal entries and $z$.
	Consequently, $\Delta I_{PT}$ decreases even though $I_{PT}$ increases for both signs of $\mu$.
	
	Together, we find that among the three contributions in \eqref{eqS62}, only $\Delta I_{w}^{-} - \Delta I_{w}^{X}$ has the same sign as $\Delta I_{PT}^{-} - \Delta I_{PT}^{X}$ at all six probe times.
	Therefore, the recovery of the coherence transferred from the initial Bell state determines whether the sign asymmetry is enhanced or suppressed in our hardware experiments.
	
	\begingroup\raggedright
	
	\endgroup
	
\end{document}